\documentclass[11pt,letterpaper]{article}
\usepackage[T1]{fontenc}
\usepackage[utf8]{inputenc}
\usepackage{lmodern}
\usepackage{microtype}
\usepackage[margin=1in]{geometry}
\usepackage{amsmath,amssymb,amsthm,mathtools}
\usepackage{booktabs,array,multirow}
\usepackage{enumitem}
\usepackage{xcolor}
\usepackage{tikz}
\usetikzlibrary{arrows.meta,positioning,calc,decorations.pathreplacing,patterns,fit}
\usepackage[font=small,labelfont=bf]{caption}
\usepackage{float}
\floatstyle{ruled}
\newfloat{algorithm}{t}{loa}
\floatname{algorithm}{Algorithm}
\newcounter{pseudoline}
\newenvironment{algorithmic}[1][1]{%
  \small\setcounter{pseudoline}{0}%
  \begin{list}{}{\leftmargin=1.8em\labelwidth=1.3em\labelsep=.5em
    \itemsep=1.4pt\parsep=0pt\topsep=3pt\partopsep=0pt}}{\end{list}}
\newcommand{\Require}{\item[]\hspace*{-1.8em}\textbf{Input:}\enspace}
\newcommand{\Ensure}{\item[]\hspace*{-1.8em}\textbf{Output:}\enspace}
\newlength{\algoindent}
\newcommand{\State}{\stepcounter{pseudoline}\item[{\footnotesize\arabic{pseudoline}:}]\hspace*{\algoindent}\ignorespaces}
\newcommand{\Statex}{\item[]\hspace*{\algoindent}\ignorespaces}
\newcommand{\Loop}{\State\textbf{loop}\setlength{\algoindent}{1.3em}}
\newcommand{\EndLoop}{\setlength{\algoindent}{0pt}\State\textbf{end loop}}
\newcommand{\While}[1]{\State\textbf{while} #1 \textbf{do}\setlength{\algoindent}{1.3em}}
\newcommand{\EndWhile}{\setlength{\algoindent}{0pt}\State\textbf{end while}}
\newcommand{\Return}{\textbf{return}}
\newcommand{\Comment}[1]{\hfill{\color{gray}\footnotesize$\triangleright$ #1}}
\usepackage[numbers,square,comma]{natbib}
\definecolor{costly}{HTML}{762A83}   
\definecolor{cheap}{HTML}{92C5DE}    
\definecolor{line}{HTML}{2166AC}     
\definecolor{good}{HTML}{1B7837}     
\usepackage[pagebackref,colorlinks]{hyperref}
\hypersetup{linkcolor=[rgb]{0,0,0.8}}
\hypersetup{citecolor=[rgb]{0,.5,0}}
\hypersetup{urlcolor=[rgb]{.7,0,.7}}
\usepackage[capitalize,noabbrev,nameinlink]{cleveref}
\newcommand{\doi}[1]{\href{https://doi.org/#1}{doi:\nolinkurl{#1}}}   

\theoremstyle{plain}
\newtheorem{theorem}{Theorem}
\newtheorem{lemma}{Lemma}
\newtheorem{proposition}{Proposition}
\newtheorem{corollary}{Corollary}
\newtheorem{claim}{Claim}
\theoremstyle{definition}
\newtheorem{definition}{Definition}
\newtheorem{example}{Example}

\crefname{algorithm}{Algorithm}{Algorithms}
\Crefname{algorithm}{Algorithm}{Algorithms}
\crefname{appendix}{Appendix}{Appendices}
\Crefname{appendix}{Appendix}{Appendices}

\newcommand{\floor}[1]{\left\lfloor #1\right\rfloor}
\newcommand{\ceil}[1]{\left\lceil #1\right\rceil}
\newcommand{\EFone}{\textup{EF1}}
\newcommand{\EFX}{\textup{EFX}}
\newcommand{\MMS}{\textup{MMS}}
\newcommand{\dMMS}[1]{\textup{1-out-of-}\ensuremath{#1}\textup{ MMS}}
\newcommand{\ms}[2]{\mathrm{MMS}_{#1}^{#2}}   
\newcommand{\trunc}[3]{c_{#1}^{#2}(#3)}        

\newcommand{\cP}{\mathcal P}
\newcommand{\pos}[1]{\left(#1\right)_{+}}
\DeclareMathOperator{\wt}{wt}
\makeatletter\renewcommand\paragraph{\@startsection{paragraph}{4}{\z@}{1.3ex \@plus .5ex \@minus .2ex}{-.8em}{\normalfont\normalsize\bfseries}}\makeatother
\setlist{topsep=3pt,itemsep=2pt,parsep=1pt}
\allowdisplaybreaks[2]
\newcommand{\step}[1]{\par\smallskip\noindent\emph{#1}\enspace}

\title{\bfseries EF1 and Ordinal MMS for Additive Chores}
\author{Hadi Hosseini\\Penn State University\\\href{mailto:hadi@psu.edu}{\texttt{hadi@psu.edu}}}
\date{}
\begin{document}
\maketitle

\begin{abstract}
\noindent
We study the allocation of indivisible chores to agents. The goal is to simultaneously guarantee envy-freeness up to one chore (EF1) and an ordinal relaxation of the maximin share (MMS). For chores, an EF1 allocation may violate even 1-out-of-2 MMS. We show that for $n\ge2$ agents with additive costs, an allocation that is both EF1 and 1-out-of-$\lfloor 5n/8\rfloor$ MMS always exists and can be computed in polynomial time. For personalized bivalued costs, we improve the guarantee to 1-out-of-$\lfloor 4n/5\rfloor$ MMS. We also show that envy comparisons have a price of their own. Even on instances that admit an exact MMS allocation, requiring a single EF1 comparison between two prescribed agents lowers the best possible guarantee to 1-out-of-$(n-\Theta(\log n))$ MMS.

\medskip\noindent
\textbf{Disclosure:} These results were generated by various versions of GPT Astra and Claude Opus. This manuscript is almost entirely AI generated. We will upload a human readable version in some time.
\end{abstract}

\section{Introduction}\label{sec:intro}

There are several plausible fairness notions when distributing indivisible chores. \emph{Comparison-based} notions, such as \emph{envy-freeness}~\citep{foley}, compare an agent's bundle with the bundles of others. \emph{Threshold-based} notions, such as the \emph{maximin share} (\MMS)~\citep{budish}, limit the cost of each bundle.
Both types of notions have been relaxed, since exact guarantees may be impossible. Under \emph{envy-freeness up to one chore} (\EFone), any envy disappears after removing one chore from the envious agent's own bundle~\citep{lmms,budish,aciw}. An \EFone\ allocation always exists and can be computed in polynomial time~\citep{aciw,bsv}. The \MMS\ of an agent is the least cost she can guarantee by dividing the chores into $n$ bundles, one per agent, and receiving a most costly one. An \MMS\ allocation may not exist, even for three agents with additive costs~\citep{arsw,fst}. The \emph{ordinal} relaxation \dMMS{d} uses $d\le n$ bundles instead~\citep{hss}, and a larger $d$ gives a stronger guarantee. For additive chores, the best possible $d$ is $n-\Theta(\log n)$~\citep{hs}.

Satisfying several notions at once is attracting growing attention~\citep[e.g.,][]{arathi,ar,hp,lwz}. Human perceptions of fairness need not follow a single axiom~\citep{fair}, and a simultaneous guarantee lets agents judge an allocation by different notions. It also calls for new algorithms and techniques.

For goods, \EFone\ has been combined with both multiplicative~\citep{amn,arathi,ff} and ordinal~\citep{ar,hp} relaxations of \MMS. A main reason is that \EFone\ itself comes with a good share guarantee: every complete \EFone\ allocation of goods is \dMMS{(2n-1)}~\citep{hp}.

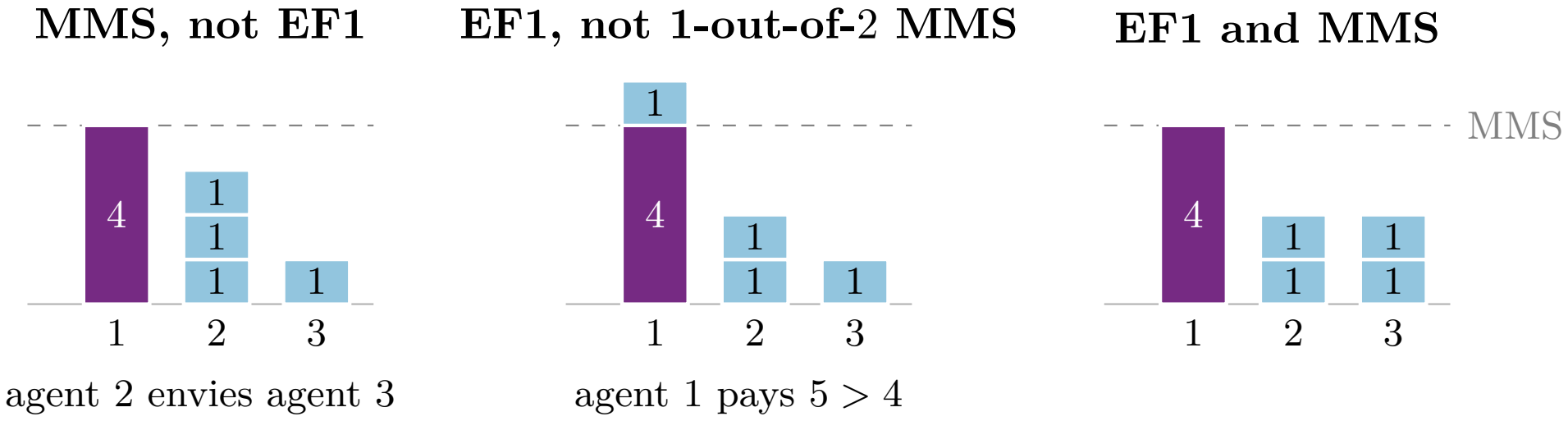
\begin{figure}[t]
\centering
\begin{tikzpicture}[x=.62cm,y=.36cm,font=\footnotesize]
\newcommand{\bigch}[2]{\draw[fill=costly,draw=white,line width=.8pt] (#1,#2) rectangle ++(.86,4);\node[white] at (#1+.43,#2+2) {4};}
\newcommand{\unitch}[2]{\draw[fill=cheap,draw=white,line width=.8pt] (#1,#2) rectangle ++(.86,1);\node at (#1+.43,#2+.5) {1};}
\foreach \s/\ttl/\sub in {0/{\MMS, not \EFone}/{agent 2 envies agent 3},7/{\EFone, not \dMMS{2}}/{agent 1 pays $5>4$},14/{\EFone\ and \MMS}/{}}{
 \begin{scope}[xshift=\s*.62cm]
 \draw[gray!60] (-.3,0)--(4.2,0);
 \draw[dashed,gray] (-.3,4)--(4.2,4);
 \foreach \i in {1,2,3}{\node[below] at (\i*1.3-.87+.43,0) {\i};}
 \node[font=\small\bfseries] at (1.95,6.2) {\ttl};
 \node[font=\footnotesize] at (1.95,-2.1) {\sub};
 \end{scope}}
\bigch{.43}{0}\unitch{1.73}{0}\unitch{1.73}{1}\unitch{1.73}{2}\unitch{3.03}{0}
\begin{scope}[xshift=7*.62cm]\bigch{.43}{0}\unitch{.43}{4}\unitch{1.73}{0}\unitch{1.73}{1}\unitch{3.03}{0}\end{scope}
\begin{scope}[xshift=14*.62cm]\bigch{.43}{0}\unitch{1.73}{0}\unitch{1.73}{1}\unitch{3.03}{0}\unitch{3.03}{1}\node[gray,right] at (4.2,4) {\MMS};\end{scope}
\end{tikzpicture}
\caption{Three allocations of the chores in \cref{ex:intro}. Columns are agents and blocks are chores.}\label{fig:intro}
\end{figure}

For chores, this is not the case. An \EFone\ allocation may violate even \dMMS{2}, and an \MMS\ allocation may violate \EFone~\citep[Propositions~B.2 and~B.3]{hss}. 
\begin{example}\label{ex:intro}
Three agents agree on the costs of five chores, namely $4,1,1,1,1$. Since one chore costs $4$, the partitions with costs $(4,2,2)$ and $(4,4)$ show that both the \MMS\ and the \dMMS{2} of every agent are $4$. Consider the three allocations in \cref{fig:intro}. In the first, every agent meets her \MMS, yet agent~2 envies agent~3 even after removing a unit chore. The second is \EFone, yet agent~1 pays $5$ and exceeds even her \dMMS{2}. The third satisfies both \EFone\ and \MMS.
\end{example}

This raises a new technical challenge. For goods, a partial \EFone\ allocation can be completed without lowering any agent's value~\citep{arathi}. For chores, every additional chore may push an agent above her share. So both requirements must guide the construction from the start. This leads to our main question.
\begin{center}
\emph{What is the largest $d$ such that an allocation that is both \EFone\ and \dMMS{d} always exists?}
\end{center}

\subsection{Our Contributions}\label{sec:contrib}

\paragraph{Additive costs.} For additive costs, we give a polynomial-time algorithm that achieves \EFone\ and \dMMS{\floor{5n/8}} simultaneously (\cref{thm:add}). It leaves one chore of each bundle for last. This chore must fit within the recipient's share, and its removal must settle all her envy comparisons. \Cref{tab:compare} compares our results with related guarantees.

\begin{table}[t]
\centering\small
\caption{Ordinal \MMS\ combined with envy notions. For chores a larger $d$ is better, and $d=n$ is exact \MMS. For goods a smaller $d$ is better. \EFX\ strengthens \EFone\ to the removal of any item. Here $m$ is the number of items and $\varphi=(1+\sqrt5)/2$.}\label{tab:compare}
\setlength{\tabcolsep}{5pt}
\begin{tabular}{@{}lllll@{}}
\toprule
Setting & Envy & $d$ & Result & Reference\\\midrule
\multicolumn{5}{@{}l}{\emph{Chores}}\\
Additive & \EFone & $\floor{5n/8}$ & polynomial time & \textbf{\cref{thm:add}}\\
Personalized bivalued & \EFone & $\floor{4n/5}$ & polynomial time & \textbf{\cref{thm:biv}}\\
Personalized bivalued, $m\le2n$ & \EFX & $n$ & polynomial time & \textbf{\cref{thm:small}}\\
Restricted additive & \EFX & $n$ & existence & \citet{lwz}\\
Unified domain & none & $n$ & impossible for $n\ge3$ & \textbf{\cref{thm:unified}}\\\midrule
\multicolumn{5}{@{}l}{\emph{Goods}}\\
Additive, ordered & \EFX & $\ceil{3n/2}$ & existence & \citet{ar}\\
Additive & \EFone & $\floor{\varphi n}$ & existence & \citet{hp}\\
Bivalued & \EFX & $\ceil{(7n-1)/6}$ & existence & \citet{hp}\\
\bottomrule
\end{tabular}
\end{table}

\paragraph{Personalized bivalued costs.} If each agent has only two costs, which may differ across agents, we improve the guarantee to \dMMS{\floor{4n/5}} (\cref{thm:biv}). For $m\le2n$ chores, we even obtain \EFX\ and exact \MMS\ together (\cref{thm:small}). Exact \MMS\ allocations always exist for this class~\citep{zhang} and for \emph{restricted additive} costs, where each agent pays either zero or a common price for a chore~\citep{lwz}. We show that this fails in a \emph{unified domain} containing both classes, even if all costs are almost equal (\cref{thm:unified}).

\paragraph{The price of one comparison.} How much of the loss in $d$ is due to envy comparisons alone? We consider instances that admit an exact \MMS\ allocation, and require \EFone\ only for one agent toward one other agent, both fixed in advance. Even then, the worst-case loss in $d$ is $\Theta(\log n)$ (\cref{thm:one}). In particular, exact \MMS\ allocations may exist while \EFone\ and \dMMS{(n-\floor{\beta\log n})} are incompatible, for some constant $\beta>0$ and all large $n$ (\cref{cor:full}).

\subsection{Related Work}\label{sec:related}

\paragraph{Maximin shares for chores.} \citet{arsw} show that \MMS\ allocations can fail to exist and that computing the share is NP-hard. \citet{fst} give an example with three agents and nine chores. For multiplicative approximations, \citet{hl} obtain a factor of $11/9$, improved to $13/11$ by \citet{hsh}.

For ordinal approximations, \citet{hss} give a polynomial-time algorithm for $d=\floor{2n/3}$ and prove existence for $d=\floor{3n/4}$. \citet{ghs} improve the existence bound to $\floor{9n/11}$. \citet{lottery} obtain $d=n-o(n)$ ex post together with ex-ante proportionality. \citet{hs} give a polynomial-time algorithm for $d=n-O(\log n)$ and a matching asymptotic lower bound on the loss. These guarantees leave open the question of \EFone.

\paragraph{Envy-freeness up to one or any chore.} \citet{bsv} compute \EFone\ allocations using top-trading envy cycles. We use a related rotation throughout. \citet{kms} obtain \EFX\ for $m\le2n$ chores. We show that the matching maintained in their proof also attains exact \MMS\ for personalized bivalued costs. \citet{balance} study envy when bundle sizes differ by at most one.

\paragraph{Combining fairness guarantees.} \citet{scd} study the implications among \EFone, \EFX, and \MMS\ for chores. \citet{hkpv} ask that each agent satisfy either \EFX\ or \MMS. We require every agent to satisfy both an envy condition and a share bound. This distinction matters when agents judge fairness in different ways~\citep{fair}.

For additive goods, \citet{arathi} combine $2/3$-\MMS\ with \EFX\ for partial allocations and with \EFone\ for complete allocations. \citet{ar} combine ordinal \MMS\ with envy guarantees under restrictions on the rankings. \citet{hp} obtain \EFone\ with $d=\floor{\varphi n}$ for unrestricted additive goods, where $\varphi=(1+\sqrt5)/2$. They also obtain \EFX\ with $d=\ceil{(7n-1)/6}$ for bivalued goods.

\paragraph{Two costs.} \citet{eps} combine \EFone\ and Pareto optimality for a common pair of positive costs. They also obtain exact \MMS\ when each agent $i$ has costs $1$ and an integer $p_i>1$. \citet{zhang} establishes exact \MMS\ for all personalized bivalued costs. For restricted additive costs, \citet{lwz} obtain \EFX\ and exact \MMS\ together.

\section{Preliminaries}\label{sec:prelim}

\paragraph{Problem instance.} For a positive integer $r$, write $[r]=\{1,\dots,r\}$. Let $N=[n]$ be the set of agents and $M$ the set of $m$ indivisible chores. Agent $i$ incurs a nonnegative cost $c_i(g)$ for chore $g$. Costs are \emph{additive}, so $c_i(S)=\sum_{g\in S}c_i(g)$ for every $S\subseteq M$. Costs are \emph{personalized bivalued} if, in addition, each agent $i$ has two costs $0\le a_i\le b_i$ such that $c_i(g)\in\{a_i,b_i\}$ for every chore $g$. In words, each agent divides the chores into two classes and pays the same cost for all chores in a class. A chore is \emph{high} for $i$ if $c_i(g)=b_i>a_i$ and \emph{low} otherwise. Both the two costs and the set of high chores may differ across agents.

We assume binary-encoded rational costs for the algorithms. We break ties by fixed orders. All logarithms are to base two, and $(x)_+=\max\{x,0\}$.

\paragraph{Allocation.} For $1\le d\le n$, let $\Pi_d(M)$ be the set of partitions of $M$ into $d$ possibly empty bundles. An \emph{allocation} $A=(A_1,\dots,A_n)\in\Pi_n(M)$ gives $A_i$ to agent $i$. A \emph{partial allocation} partitions a subset of $M$.

\begin{definition}[\EFone\ and \EFX]\label{def:ef1}
An allocation $A$ is \emph{envy-free up to one chore} (\EFone) if for every pair of agents $i,j\in N$ with $A_i\ne\emptyset$ there is a chore $g\in A_i$ such that
\[
 c_i(A_i\setminus\{g\})\ \le\ c_i(A_j).
\]
It is \emph{envy-free up to any chore} (\EFX) if this inequality holds for all $i,j\in N$ and \emph{every} $g\in A_i$.
\end{definition}

For additive costs, removing a most costly chore minimizes the remaining cost. In our proofs, it suffices to exhibit any removal that settles the comparison.

\begin{definition}[1-out-of-$d$ \MMS]\label{def:mms}
For an integer $1\le d\le n$, the \emph{1-out-of-$d$ maximin share} of agent $i$ is
\[
 \ms{i}{d}(M)\ =\ \min_{(B_1,\dots,B_d)\in\Pi_d(M)}\ \max_{1\le j\le d}\ c_i(B_j).
\]
An allocation $A$ is \emph{1-out-of-$d$ \MMS} if $c_i(A_i)\le\ms{i}{d}(M)$ for every agent $i\in N$. For $d=n$ we simply speak of \MMS.
\end{definition}

We omit $M$ when it is clear. Splitting a part cannot increase the maximum cost. Hence $\ms{i}{d}$ is nonincreasing in $d$. Both the average cost $c_i(M)/d$ and the cost of any single chore are lower bounds on $\ms{i}{d}$.

\section{Additive Costs}\label{sec:add}

In this section we prove our main result for additive costs.

\begin{theorem}\label{thm:add}
For $n\ge2$ agents with additive costs, an allocation that is \EFone\ and \dMMS{\floor{5n/8}} exists and can be computed in polynomial time.
\end{theorem}

The key is to choose one chore in each bundle last. What if we run out of suitable last chores? The failed attempt identifies a large group of agents who agree that more than $n$ chores are expensive. We use this information to start afresh. The expensive chores make good reference bundles for envy comparisons. The difficulty is deciding which of them to assign alone and which to pair with another chore.

We first prove a weaker version. It introduces a matching for the last chores and a way to restart if the algorithm stalls. \Cref{sec:hard} explains the additional steps needed for $\floor{5n/8}$.

\begin{proposition}\label{prop:warm}
For $n\ge2$ agents with additive costs, an allocation that is \EFone\ and \dMMS{\floor{3n/5}} exists and can be computed in polynomial time.
\end{proposition}

Why do we need the identities of the chores? A standard reduction for \MMS\ sorts each agent's costs, allocates ranks, and then assigns the original chores~\citep{hl}. This preserves the share guarantee. For \EFone, even the bundle sizes matter. For $n\ge3$, no rule based only on the sorted lists can choose bundle sizes that always allow both \EFone\ and \dMMS{2} (\cref{prop:sorted}).

\subsection{A Short Proof for \texorpdfstring{$\floor{3n/5}$}{3n/5}}\label{sec:short35}

Set $d=\floor{3n/5}$ and $\theta=2/5$. Thus $d\le(1-\theta)n$. We will also use the normalization below with $\theta=3/8$.

\paragraph{Normalization.} We want a common cost bound of $1$. Computing $\ms{i}{d}$ is NP-hard, already for $d=2$ by \textsc{Partition}. Instead, we scale by a computable lower bound. For a threshold $p$, define
\[
 N_i(p)=|\{g\in M:c_i(g)>p\}|\qquad\text{and}\qquad\overline N_i(p)=|\{g\in M:c_i(g)\ge p\}|.
\]

\begin{lemma}[Normalization]\label{lem:scale}
Fix a rational $\theta\in(\frac13,\frac12)$ and $1\le d\le n$. If $c_i(M)>0$, we can compute $0<\lambda_i\le\ms{i}{d}$ in polynomial time such that the costs $c_i/\lambda_i$, again denoted by $c_i$, satisfy
\begin{align}
 &c_i(M)\le d,\qquad c_i(g)\le1\ \text{ for all }g\in M,\label{eq:n1}\\
 &N_i(\theta)+N_i(1-\theta)\le2d,\qquad \overline N_i(p)+N_i(1-p)\le2d\ \text{ for } \theta<p\le\tfrac12.\label{eq:n3}
\end{align}
\end{lemma}
\begin{proof}[Proof idea]
Scale first by the true share. The chores fit into $d$ bins of capacity $1$. Since $p>1/3$, each bin contains at most two chores of cost at least $p$. A chore of cost above $1-p$ rules out a second such chore. This proves \eqref{eq:n3}, including the strict count at $\theta$. We compute the smallest scale satisfying these inequalities and \eqref{eq:n1} by checking a polynomial list of breakpoints (\cref{app:norm}).
\end{proof}

Scaling preserves \EFone. A bundle of scaled cost at most $1$ meets the original share bound. An agent with $c_i(M)=0$ can take all chores. If $m\le n$, give each agent at most one chore. Henceforth assume $m>n$ and normalized costs.

\paragraph{Prefixes and last chores.} We leave one chore in each bundle undecided. Call the rest of the bundle its \emph{prefix}. Adding a cheapest pending chore to a prefix is a \emph{pick}. The last chore must fit with the prefix under the cost bound of $1$. For \EFone, we can remove that chore. Thus it suffices to keep the prefix no costlier to its owner than any other final bundle.

\paragraph{State of the algorithm.} Each agent starts \emph{active} with an empty prefix. On receiving her last chore, she becomes \emph{complete} and leaves with her bundle. Let $k$ be the number of active agents, $V$ the set of pending chores, and $e=|V|-k$ the \emph{surplus}. Initially, $k=n$ and $V=M$.

For each active agent $i$, let $b_i$ be the minimum cost of an active prefix and $x_i$ the minimum cost of a pending chore, both measured by $i$. Let $\pi_i$ be the maximum of $\theta$ and the costs of all prefixes she has held. Each agent starts \emph{low}. We change her status to \emph{high} when $x_i>\theta$ and no earlier step of \cref{alg:basic} applies. She then stays high.
\begin{itemize}
\item In the \emph{matching graph}, a low agent accepts a pending chore if it fits with her current prefix under the bound of $1$. A high agent accepts $g$ if $c_i(g)\le1-\pi_i$. An agent \emph{rejects} every other pending chore.
\item In the \emph{pointing graph}, a low agent points to the holder of a cheapest prefix. A high agent points to every agent whose prefix costs her at most $\pi_i$, including herself. To \emph{rotate} a directed cycle, give each agent on it the prefix she points to~\citep{bsv}. We allow self-loops.
\end{itemize}

Why track the most expensive prefix a high agent has held? Every prefix she points to fits with every chore she accepts. Thus she can rotate without giving up any of her options for a last chore.

We maintain the following condition, called \emph{proper Hall}. For each agent, the chores she rejects can be matched to distinct agents who accept them. Let $\Gamma(S)$ be the agents who accept some chore in $S$. A set $S$ of pending chores is \emph{proper} if some active agent rejects all of $S$. A nonempty proper set is \emph{tight} if $|\Gamma(S)|=|S|$ and a \emph{proper deficiency} if $|\Gamma(S)|<|S|$. Proper Hall gives three useful facts (\cref{lem:match}).
\begin{enumerate}[label=(F\arabic*)]
\item\label{f1} A tight set $S$ can be matched perfectly to $\Gamma(S)$. After removing $S$ and $\Gamma(S)$, proper Hall still holds.
\item\label{f2} Suppose that there is no tight set. Delete at most one chore, and any edges at a single agent $i$. If $i$ now rejects fewer chores than there are agents, proper Hall still holds.
\item\label{f3} With $k$ active agents, every set of at most $k$ pending chores can be matched to distinct agents.
\end{enumerate}
At zero surplus, \ref{f3} supplies all last chores. We can also complete all neighbors of a tight set together. Otherwise we try to grow a prefix. If this fails, we return a \emph{sink component} $H$ of the pointing graph, a strongly connected component with no outgoing arc. We keep the set $R$ of all pending chores and previously assigned last chores.

\begin{algorithm}[t]
\caption{Growing prefixes}\label{alg:basic}
\begin{algorithmic}[1]
\Require Normalized additive costs with $m>n$.
\Ensure An \EFone\ allocation in which every agent pays at most $1$, or a pair $(H,R)$ of agents and chores.
\State All agents are active and low, with empty prefixes. $V\gets M$, $e\gets m-n$.
\Loop\ execute the first applicable step, then repeat
\State \textbf{if} $e=0$ \textbf{then} match $V$ to the active agents in the matching graph and \textbf{return} the allocation.
\State \textbf{if} $S$ is tight \textbf{then} match $S$ to $\Gamma(S)$. Remove $S$ from $V$ and complete the matched agents.
\State \textbf{if} a low agent $i$ has $x_i>\theta$ \textbf{then} she becomes high.
\State \textbf{if} a cycle of the pointing graph contains a low agent $i$ \textbf{then} rotate the prefixes along it.
\Statex \hspace{1.6em} Agent $i$ adds a cheapest pending chore to her prefix. Remove it from $V$ and set $e\gets e-1$.
\State \textbf{else} \Return\ a sink component $H$ and $R=V\cup\{\text{last chores assigned so far}\}$.
\EndLoop
\end{algorithmic}
\end{algorithm}
\begin{lemma}\label{lem:basic}
At all times, the matching graph satisfies proper Hall, and every active agent $i$ satisfies
\begin{equation}\label{eq:b1}
 c_i(\text{prefix of }i)\le b_i+x_i,\qquad \pi_i\le b_i+\theta,\qquad \pi_i\le\tfrac35 .
\end{equation}
For each active $i$, every previously assigned last chore costs more than $1-\pi_i$, and every completed bundle costs more than $\frac35$. If \cref{alg:basic} returns an allocation, it is \EFone\ and every agent pays at most $1$.
\end{lemma}
\begin{proof}
Initially each agent accepts every chore, and the inequalities hold. Assume the claims hold before a step. For an active agent $i$, subtract the $t=n-k$ completed bundles from the bound $c_i(M)\le3n/5$. The $k$ prefixes and $k+e$ pending chores give
\begin{equation}\label{eq:b2}
 k\,b_i+(k+e)\,x_i\ \le\ \tfrac35k .
\end{equation}

\step{Completion.} Each agent $i$ who stays active rejects every chore of the tight set. Each such chore costs her more than $1-\pi_i\ge\frac35-b_i$. Its recipient's prefix costs her at least $b_i$. Thus each new bundle costs her more than $\frac35$. Proper Hall persists by \ref{f1}.

\step{A low agent becomes high.} She now rejects chores of cost more than $1-\pi_i\ge\frac35-b_i$. If there were $k$ such chores, then together with the $k$ prefixes and the $t$ complete bundles they would cost her more than $\frac35n$. So she rejects fewer than $k$ chores, and \ref{f2} applies.

\step{A low agent adds a chore.} Let $b=b_i$ and let $x=x_i\le\theta$ be the cost of the added chore. Her new prefix costs $b+x$, which is at most $b+\theta$, and at most $\frac35$ by \eqref{eq:b2}. If she rejected $k$ of the remaining chores, her total cost would be more than
\[
 \tfrac35t+kb+x+k(1-b-x)\ =\ \tfrac35t+k-(k-1)x\ >\ \tfrac35n .
\]
Thus \ref{f2} applies. Every other low agent on the cycle receives a cheapest prefix. Each high agent $j$ on the cycle receives a prefix of cost at most $\pi_j\le b_j+\theta<b_j+x_j$. Neither change loses an edge. The minima $b_j$ and $x_j$ never decrease, so \eqref{eq:b1} persists. Since $\pi_j$ never decreases, earlier last chores still cost more than $1-\pi_j$.

\step{Output.} At zero surplus, \ref{f3} gives a perfect matching. Whenever agent $i$ completes, her last chore fits with her prefix by the acceptance rule. She removes this chore for \EFone. Her prefix costs at most $\frac35$, less than any earlier bundle. Each other bundle completed now or later contains a currently active prefix and a currently pending chore. Its cost is at least $b_i+x_i$, which suffices by \eqref{eq:b1}.
\end{proof}

Each step completes an agent, changes a status, consumes a pending chore, or terminates. The graph operations take polynomial time by \cref{lem:match}. We say the algorithm \emph{stalls} if it returns $(H,R)$. Every vertex has an outgoing arc, so each agent in $H$ lies on a cycle. All must be high. We call the chores of $R$ \emph{anchors}.

\begin{figure}[t]
\centering
\begin{tikzpicture}[font=\footnotesize,x=1cm,y=.58cm]
\begin{scope}
\draw[fill=cheap,draw=white] (0,0) rectangle (.9,.7);\draw[fill=cheap,draw=white] (0,.7) rectangle (.9,1.5);\draw[fill=cheap,draw=white] (0,1.5) rectangle (.9,2.0);
\draw[fill=costly,draw=white] (0,2.0) rectangle (.9,4.2);
\draw[dashed,gray] (-.35,4.7)--(1.35,4.7) node[right,black] {threshold $1$};
\node[white] at (.45,3.1) {last};
\draw[decorate,decoration={brace,mirror,amplitude=4pt}] (1.05,0)--(1.05,1.95) node[midway,right=5pt,align=left] {prefix for the\\envy comparison};
\draw[decorate,decoration={brace,mirror,amplitude=4pt}] (1.05,2.05)--(1.05,4.2) node[midway,right=5pt,align=left] {last chore removed\\in comparisons};
\end{scope}
\begin{scope}[xshift=6.3cm,yshift=.75cm]
\draw[fill=gray!30,draw=white] (0,0) rectangle (1.6,.95);\node at (.8,.475) {$t$ bundles};
\draw[fill=cheap,draw=white] (1.6,0) rectangle (3.4,.95);\node at (2.5,.475) {$h$ prefixes};
\draw[fill=line!75,draw=white] (3.4,0) rectangle (5.6,.95);\node[white] at (4.5,.475) {$k-h$ prefixes};
\draw[fill=costly,draw=white] (5.6,0) rectangle (9.1,.95);\node[white] at (7.35,.475) {$k+e$ pending chores};
\node[above,align=center] at (.8,1.0) {complete:\\$>\frac35$ each};
\node[above,align=center] at (4.5,1.0) {held outside $H$:\\$>\frac25$ each};
\node[above,align=center] at (7.35,1.0) {all expensive:\\$>\frac25$ each};
\draw[thick] (9.4,-.6)--(9.4,1.3);
\draw[<->] (0,-.35)--(9.4,-.35) node[midway,below] {total cost of agent $i\in H$: at most $3n/5$};
\end{scope}
\end{tikzpicture}
\caption{The prefix certifies \EFone\ (left). At a stall, an agent in the sink component $H$ sees the costs on the right. Here $h=|H|$, $k$ agents are active, $t=n-k$ are complete, and $e$ is the surplus. The widths are schematic.}\label{fig:anatomy}
\end{figure}
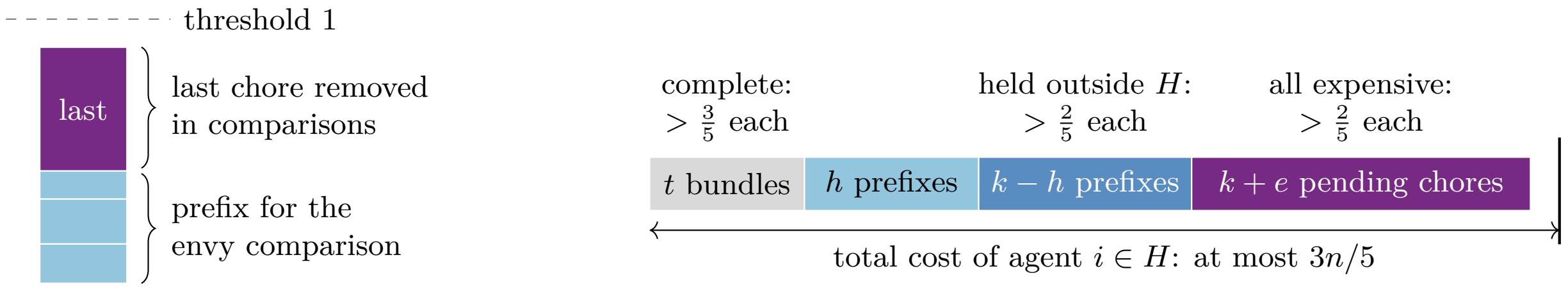

\begin{lemma}[Stalled runs]\label{lem:basicstall}
Suppose that \cref{alg:basic} stalls with $k$ active agents, $t=n-k$ complete agents and surplus $e\ge1$. Then $|R|=n+e$, $t+e\le\frac n5$, and every agent in $H$ finds all chores of $R$ more expensive than $\theta$. Moreover, $w=\min\{|H|,\floor{\frac{n-e}2}\}$ satisfies
\[
 w\ge1,\qquad w\ge\tfrac n5-e,\qquad c_i(M\setminus R)\le w\theta\ \text{ for all }i\in H .
\]
\end{lemma}
\begin{proof}
There are $k+e$ pending chores and $t$ last chores, so $|R|=n+e$. Let $h=|H|$ and $i\in H$. Since $i$ is high, every pending chore costs her more than $\theta$. By \cref{lem:basic}, every last chore costs her more than $1-\pi_i\ge\theta$.

\step{The size of $H$.} Since $H$ is a sink, every active prefix outside $H$ costs $i$ more than $\pi_i\ge\theta$. \Cref{fig:anatomy} (right) shows the resulting total. It implies $\theta(k-h)+\theta(k+e)<\frac35k$, that is,
\begin{equation}\label{eq:b3}
 h>\tfrac k2+e .
\end{equation}

\step{Some agent in $H$ never held a prefix above $\theta$.} Suppose otherwise. For each $j\in H$, let $g_j$ be the chore she added when her prefix first reached $\pi_j$. Only a pick can increase the maximum, so these chores exist and are distinct. Choose the earliest such pick, by agent $i$. Just before it, let $b'$ be her minimum prefix cost and $x'=c_i(g_i)\le\theta$. Then $\pi_i=b'+x'$. All $g_j$ were still pending, so each costs $i$ at least $x'$.

Each current prefix extends a prefix from that moment. If it contains $\ell$ of the designated chores, it costs $i$ at least $b'+\ell x'$. A completed bundle containing $\ell\ge1$ of them also has a last chore of cost above $1-\pi_i$. It therefore costs more than
$1-x'+\ell x'\ge\frac35+\ell x'$.
Every other completed bundle costs more than $\frac35$. Summing gives at least $\frac35t+kb'+hx'\ge\frac35t+h\pi_i$ for all prefixes and completed bundles. Adding the pending chores and using \eqref{eq:b3}, the total exceeds
\[
 \tfrac35t+\tfrac25h+\tfrac25(k+e)\ >\ \tfrac35t+\tfrac35k\ =\ \tfrac35n ,
\]
a contradiction. So there is an agent $j\in H$ with $\pi_j=\theta$. All $n+e$ chores of $R$ cost her more than $\theta$, and the $t$ last chores cost her more than $1-\theta$. By \eqref{eq:n3}, $(n+e)+t\le2d\le\frac65n$, so $t+e\le\frac n5$.

\step{The other chores are cheap.} Let $i\in H$ and $K=M\setminus R$. The anchors cost her more than $\theta(n+e)$. So $c_i(K)<\frac35n-\frac25(n+e)=\theta(\frac n2-e)\le\theta\floor{\frac{n-e}2}$, since $e\ge1$. It remains to show $c_i(K)\le\theta h$. Let $a=\pi_i-\theta$. By \eqref{eq:b1}, $0\le a\le b_i$. The last chores cost $i$ more than $\frac35-a$, so
\[
 c_i(K)\ \le\ \tfrac35n-\left(\tfrac35-a\right)t-\theta(k+e)\ =\ \tfrac k5-\theta e+at .
\]
The prefixes outside $H$ cost $i$ more than $\theta+a$, and those in $H$ at least $b_i\ge a$. So $(\theta+a)(k-h)+ah\le\frac k5-\theta e$, which gives $\theta h\ge\theta k-\frac k5+\theta e+ak=\frac k5+\theta e+ak$. Since $k\ge\frac45n\ge t$, this is at least the bound on $c_i(K)$.

\step{The size of $w$.} From $e\le\frac n5$ we get $n\ge5$ and $\frac{n-e}2\ge2$. If $w=h$, then $w>\frac k2\ge\frac25n$. Otherwise $w+e\ge\frac{n-e-1}2+e\ge\frac n2$.
\end{proof}

\paragraph{Using the anchors.} We discard the assignment and keep $(H,R)$. The anchors serve two purposes. They account for much of each agent's total cost in $H$, leaving relatively little work outside $R$. They also give a lower bound on the cost of any bundle containing one. We exploit both facts by choosing $w$ agents, called \emph{workers}, to build new prefixes outside $R$.

\begin{lemma}[Short prefixes]\label{lem:shortmain}
Let $\theta\in\{\frac38,\frac25\}$ and $d=\floor{(1-\theta)n}$. Assume \eqref{eq:n1} and \eqref{eq:n3} for these parameters. Let $R$ be a set of $n+e$ chores with $e\ge1$, and let $w$ be an integer with $\max\{1,(1-2\theta)n-e\}\le w\le\frac{n-e}2$. Suppose that at least $w$ agents $i$ satisfy
\[
 c_i(g)>\theta\ \text{ for all }g\in R\qquad\text{and}\qquad c_i(M\setminus R)\le w\theta .
\]
Then we can compute in polynomial time an \EFone\ allocation in which every agent pays at most $1$.
\end{lemma}

\begin{proof}[Proof idea]
Even if the total cost outside $R$ is small, we may be unable to split those chores into $w$ cheap bundles. We therefore leave $w$ of them for the final matching.

Each potential worker caps her prefix at the smaller of $1/2$ and the cost of her cheapest anchor. She accepts a chore outside $R$ if it fits with this cap. We move proper deficiencies into $R$, update $w$ and $e$, and choose $w$ workers. We pad with zero-cost chores if needed.

As we grow the prefixes, rotations keep each worker within her cap. Her prefix also costs at most a cheapest worker prefix plus a cheapest remaining chore outside $R$. This handles comparisons with workers who receive no anchor.

Next, $w+e$ nonworkers each reserve a cheapest available chore. This leaves $n$ \emph{late} chores. We match one to each agent, using \eqref{eq:n3} to ensure that expensive reservations have partners that fit. Removing the partner leaves the reserved chore. Every bundle contains a late chore that was available at the time of reservation. Finally, a reservation of cost at most $\theta$ can be added to a cheapest bundle, whose cost to the reserving agent $i$ is at most $c_i(M)/n\le1-\theta$. See \cref{app:short} for the matching and swap arguments.
\end{proof}

\begin{proof}[Proof of \cref{prop:warm}]
Handle zero total costs and $m\le n$ as above. Otherwise normalize and run \cref{alg:basic}. If it returns an allocation, apply \cref{lem:basic}. If it stalls, \cref{lem:basicstall} supplies the hypotheses of \cref{lem:shortmain}. In either case, agent $i$ pays at most $\lambda_i\le\ms{i}{d}$ in the original costs.
\end{proof}

\subsection{From \texorpdfstring{$\floor{3n/5}$ to $\floor{5n/8}$}{3n/5 to 5n/8}}\label{sec:hard}

Why does the short proof stop at $3/5$? Take $d=\floor{(1-\theta)n}$. The count behind \eqref{eq:b3} gives $|H|>(3-1/\theta)k$. Applying the earliest-pick argument only to agents who have held a prefix above $\theta$ bounds their number by $(1/\theta-2)k$. At $\theta=2/5$, the two coefficients equal $1/2$. Thus some agent in $H$ has never crossed $\theta$. At $\theta=3/8$, the coefficients are $1/3$ and $2/3$, so the argument breaks down. We make three changes.

\paragraph{Let high agents pick.} A high agent may now add a chore if enough options for last chores remain. A refused pick tells us that many pending chores are costly to her. At a stall, either the short-prefix argument applies with truncated costs, or the sink component $H_0$ contains more than $0.746\,n$ agents (\cref{lem:grow}). In the latter case, the bound on the cost outside the anchors may call for more than $n/2$ workers.

\paragraph{Set chores aside.} Suppose too few workers accept a set of chores. We move these chores into a set $C$ and seek other recipients. Each move can reduce the pool of potential workers. It also removes chores that are costly to the remaining candidates, reducing the number of workers we need. \Cref{lem:overlap,lem:survive} show that enough candidates survive.

\paragraph{Choose singletons and pairs together.} A maximum matching from $C$ to agents in $H_0$ leaves, say, $a$ chores unmatched. Let $D\subseteq C$ consist of the chores reachable from these unmatched chores by alternating paths. Workers cannot take chores of $D$. Some may have to be assigned alone.

We try each number $b\in\{0,\dots,a\}$ of singletons. In trial $b$, the other nonworkers choose a cheapest available chore in turn. We then seek partners among the remaining \emph{late} chores. We must cover the choosers outside $H_0$ and the late chores in $C\setminus D$. Let $z_b$ be the largest number of late chores in $D$ that a matching meeting these requirements can leave uncovered.

We need exactly $b$ uncovered chores of $D$. Take the largest $b$ with $z_b\ge b$, which exists since $z_0\ge0$. If $b=a$, the original matching supplies the other bound. Otherwise $z_{b+1}\le b$. Moving from trial $b+1$ to $b$ can change many first choices, but the late sets differ by at most one chore in each direction. This lets us transfer a matching and obtain exactly $b$ singletons. \Cref{app:grow,app:hard1,app:hard2} give the proof.

\section{Personalized Bivalued Costs}\label{sec:biv}

For bivalued costs, the number of high chores largely determines what an agent can afford. We use this observation to prove the following theorem.

\begin{theorem}\label{thm:biv}
For $n\ge2$ agents with personalized bivalued costs, an allocation that is \EFone\ and \dMMS{\floor{4n/5}} exists and can be computed in polynomial time.
\end{theorem}

We first try to give everyone nearly the same number of chores. This can fail in two ways. The bundle sizes may force someone to exceed her share, or an assignment minimizing the number of high chores received may violate \EFone. Both failures identify a set of chores that many agents find expensive. We use this set to decide whose bundles should be smaller. The notation in this section is independent of \cref{sec:add}. The detailed proofs appear in \cref{app:biv,app:small}.

\paragraph{Simplifying assumptions.} Set $d=\floor{4n/5}$. If $n=2$ or $m\le2n$, \cref{thm:small} gives \EFX\ and exact \MMS. An agent with zero total cost can take all chores. Hence assume $n\ge3$, $m>2n$, and positive total costs. By perturbing and rescaling, we may take the low cost to be $1$ and agent $i$'s high cost to be $p_i>1$ (\cref{app:perturb}). Let $H_i$ count her high chores and let $\mu_i=\ms{i}{d}$. A dynamic program computes $\mu_i$ in polynomial time by tracking the numbers of parts, high chores, and low chores.

\subsection{Quotas and Balanced Allocations}\label{sec:quota}

Let $K=\ceil{m/n}\ge3$. We first look for a \emph{balanced} allocation, in which every bundle has $K-1$ or $K$ chores. How many high chores can agent $i$ afford in a bundle of $K$ chores? We define her \emph{quota} as
\[
 q_i=\max\{j\in\{0,\dots,K\}:K+(p_i-1)j\le\mu_i\}.
\]
It is well defined, since some part of every $d$-partition has at least $\ceil{m/d}\ge K$ chores. A bundle of at most $K$ chores, of which at most $q_i$ are high, costs agent $i$ at most $\mu_i$. The next lemma is the reason for the constant $4/5$.

\begin{lemma}[High counts]\label{lem:quota}
If $q_i<K$, then $H_i<(q_i+1)d$. If $q_i\ge4$ or $q_i=K$, then $H_i\le nq_i$.
\end{lemma}
\begin{proof}[Proof idea]
Write $q=q_i$. If $q=K$, then $H_i\le m\le nK$. Otherwise every part of an optimal $d$-partition costs less than $K+(q+1)(p_i-1)$. For $K\ge5$, we have $m>n(K-1)\ge dK$. Summing the strict bound over all parts and using $c_i(M)=m+(p_i-1)H_i$ gives $H_i<(q+1)d$. For $q\ge4$, this is at most $nq$ since $d\le4n/5$. For $K=3,4$, we count how many low chores fit alongside each possible number of high chores (\cref{app:quota}).
\end{proof}

We allow one exception for agents who can afford any pair but no high chore in a triple. If $m<4d-n$, then $K=3$ and a balanced allocation has $3n-m$ pairs. Among agents with $q_i=0$, $p_i<2$, and $\mu_i\ge2p_i$, select as many as possible up to $3n-m$. Call the selected set $Z$. Otherwise put $Z=\emptyset$. In a balanced allocation, each $i\in Z$ must receive a pair. Her \emph{effective quota} is $\hat q_i=2$. For all other agents set $\hat q_i=q_i$.

A chore is \emph{eligible} for $i$ if it is low for her or $\hat q_i>0$. The \emph{eligibility graph} joins each chore to the agents for whom it is eligible. Here a proper deficiency is a set $S$ of chores with fewer than $|S|$ neighbors and at least one agent outside its neighborhood.

\begin{definition}\label{def:balopt}
Fix a set of chores to allocate and constraints on bundle sizes. For an allocation $A$ of this set, let $h_i$ count the chores in $A_i$ that are high for $i$. Among allocations satisfying the size constraints and $h_i\le\hat q_i$ for all $i$, an \emph{optimal} allocation minimizes $\sum_i h_i$ and, subject to this, minimizes $\sum_i h_i^2$.
\end{definition}

A minimum-cost flow finds an optimal balanced allocation or certifies infeasibility (\cref{app:cut}). The quotas ensure that each agent meets her share. The second objective favors spreading high chores among the agents. This will let us turn an envy violation into a useful counting bound.

\subsection{Two Failures with the Same Certificate}\label{sec:cert}

If the quotas preclude a balanced allocation, a minimum cut identifies a set $U$ of chores. Every agent with unused capacity in the cut finds all of $U$ high (\cref{lem:cut}). What if an optimal balanced allocation exists but violates \EFone? We find a similar set by following exchanges of low chores.

\begin{figure}[t]
\centering
\begin{tikzpicture}[font=\small,>=Stealth,agent/.style={draw=line,circle,minimum size=7.5mm,fill=line!6}]
\node[agent] (w) at (0,0) {$w$};
\node[agent] (v) at (3,0) {$v_1$};
\node[agent] (u) at (6,0) {$v_2$};
\node[agent] (i) at (9,0) {$i$};
\foreach \a/\b in {w/v,v/u,u/i}
  \draw[->,line,thick] (\a) -- node[above,black]{\footnotesize low for both} (\b);
\draw[->,costly,thick,dashed] (i.south) -- ++(0,-.4) -| (w.south);
\node[below] at (4.5,-.8) {\footnotesize one chore that is high for both endpoints};
\node[left=2mm of w] {$h_w+1$};
\node[right=2mm of i] {$h_i-1$};
\end{tikzpicture}
\caption{The exchange for \cref{lem:paths}(b). Every agent gives one chore and receives one. Only $w$ and $i$ change their numbers of high chores. If $h_w\le h_i-2$, the sum of squares decreases. So the quota of $w$ must be binding.}\label{fig:paths}
\end{figure}
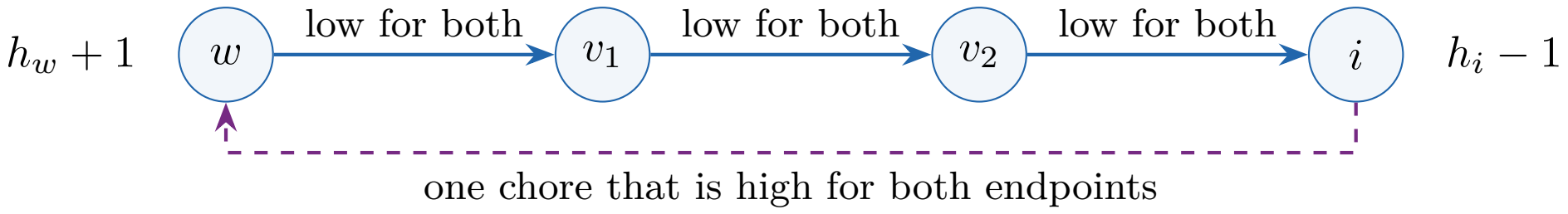

\begin{lemma}[Exchange paths]\label{lem:paths}
Let $A$ be optimal for a fixed set of chores and prescribed bundle sizes that differ by at most one. Draw an arc $v\to w$ if $A_v$ contains a chore that is low for both $v$ and $w$. Suppose that $i$ violates \EFone\ toward $j$, and let $S$ be the set of agents who can reach $i$, including $i$. Then $j\in S$, $h_j\le h_i-2$, and the following hold.
\begin{enumerate}[label=\textup{(\alph*)}]
\item Every chore held outside $S$ is high for all agents in $S$. If an agent in $S$ holds a chore that is high for herself, it is high for all agents in $S$.
\item Every $w\in S$ with $h_w\le h_i-2$ has $h_w=\hat q_w$.
\end{enumerate}
\end{lemma}
\begin{proof}[Proof idea]
Since bundle sizes differ by at most one, the violation implies that $j$ holds a chore that is low for $i$. If it were high for $j$, swapping it for a high chore of $i$ would reduce the total high count. Thus $j$ points to $i$. More generally, a path to $i$ lets us pass low chores forward and send one high chore back (\cref{fig:paths}). This either reduces the total high count or moves one unit from a larger count to a smaller one. In the latter case the sum of squares drops whenever the counts differ by at least two. See \cref{app:paths}.
\end{proof}

Both failures give the same kind of certificate. We call the integer $a$ below its \emph{level}.

\begin{lemma}[Level]\label{lem:level}
Suppose that the eligible chores have no proper deficiency. In polynomial time we either find an \EFone\ and \dMMS{d} allocation, or an integer $a\in\{1,2,3\}$, a set $U$ of chores, and a partition $N=N^+\cup N^-$ with $N^-\ne\emptyset$ such that
\begin{equation}\label{eq:level}
 an+|N^+|+1\ \le\ |U|\ <\ (a+1)d,
\end{equation}
and every agent $i\in N^-$ has $\hat q_i=q_i=a$ and finds all chores of $U$ high.
\end{lemma}
\begin{proof}[Proof idea]
For a deficient cut, take the minimum quota $a$ among agents with unused capacity. For an envy violation, take $a=\min_{j\in S}h_j$ in \cref{lem:paths}. In this case $U$ consists of the chores held outside $S$ and the chores in $S$ that are high for their owners. The agents attaining the relevant minimum form $N^-$. Counting contributions to $U$ gives the lower bound in \eqref{eq:level}. A zero minimum would give a proper deficiency. \Cref{lem:quota} gives the upper bound and rules out $a\ge4$ (\cref{app:level}).
\end{proof}

\subsection{From the Certificate to an Allocation}\label{sec:choose}

There are more than $an$ chores in $U$. Someone must take at least $a+1$ of them. We start by giving each agent in $N^+$ exactly $a+1$ chores from $U$ and each agent in $N^-$ exactly $a$. We call these bundles \emph{bases}.

An agent in $N^+$ with a small quota needs some low chores in her base. We request these by a matching. If the matching fails, or if the resulting optimal bases violate \EFone, we obtain a new certificate. Either $a$ decreases, or $a$ stays fixed and $|N^+|$ decreases. Within $3n$ rounds we obtain \EFone\ bases that respect the shares (\cref{lem:bases}).

Why is the difference of one chore useful? Agent $i\in N^-$ pays $ap_i$ for her base. She values every base in $N^+$ at $(a+1)p_i$. Removing one high chore from her own base leaves a gap of $2p_i$. She can therefore add up to $\floor{2p_i}$ low chores without violating those comparisons. We must still check her share and her comparisons within $N^-$. 
\begin{itemize}
\item \emph{Levels two and three.} Keep the bases of $N^+$ fixed. We give all remaining chores to $N^-$. After handling deficient sets, we match batches of low chores, at most one per remaining agent in each batch. \Cref{lem:slots,lem:mixed} show that the chores fit.
\item \emph{Level one.} Even agents who start with a pair may need more chores (\cref{ex:more}). A schedule assigns unit loads to a least-loaded bin to decide how many to give each agent. Picking rounds and matchings determine which chores they receive (\cref{lem:one}).
\item \emph{Ineligible chores.} If the eligibility graph has a proper deficiency, we handle it before looking for a balanced allocation. We assign the chores of a minimal deficient set to its neighbors and one additional agent. We repeat this step until no deficiency remains, then use a similar schedule (\cref{lem:freeze}).
\end{itemize}

\begin{algorithm}[t]
\caption{Personalized bivalued costs}\label{alg:biv}
\begin{algorithmic}[1]
\Require Personalized bivalued costs, $n\ge2$.
\Ensure An allocation that is \EFone\ and \dMMS{\floor{4n/5}}.
\State If $n=2$ or $m\le2n$, \Return\ the allocation of \cref{thm:small}.
\State If $c_i(M)=0$ for some $i$, \Return\ the allocation giving $M$ to $i$.
\State Normalize the costs and compute the shares, quotas, and effective quotas.
\State If the eligible chores have a proper deficiency, \Return\ the allocation of \cref{lem:freeze}.
\State Compute an optimal balanced allocation. If it exists and is \EFone, \Return\ it.
\State Compute a level by \cref{lem:level} and bases by \cref{lem:bases}.
\State If the final level is $1$, \Return\ the completion of \cref{lem:one}. Otherwise \Return\ that of \cref{lem:mixed}.
\end{algorithmic}
\end{algorithm}

\begin{proof}[Proof of \cref{thm:biv}]
The first two steps of \cref{alg:biv} settle the exceptional cases. A proper deficiency is handled by \cref{lem:freeze}. Otherwise, any optimal balanced allocation that is \EFone\ meets both guarantees. If this test fails, \cref{lem:level,lem:bases} give the bases. For $a=2,3$, apply \cref{lem:mixed}. For $a=1$, each $i\in N^-$ has quota one, finds all assigned chores high, and satisfies $n<|U|\le H_i<2d$ by \eqref{eq:level} and \cref{lem:quota}. The conditions on $N^+$ follow from \cref{lem:bases}. Thus \cref{lem:one} applies. Each step takes polynomial time.
\end{proof}

\section{The Price of One Comparison}\label{sec:loss}

How much of the loss in $d$ can be attributed to envy comparisons alone? We restrict attention to instances that admit an exact \MMS\ allocation. Fix two distinct agents $h$ and $y$ in advance. We ask only that $h$ satisfy \EFone\ toward $y$. Thus $A_h=\emptyset$ or
\begin{equation}\label{eq:onecomp}
 c_h(A_h\setminus\{g\})\le c_h(A_y)\qquad\text{for some }g\in A_h .
\end{equation}
The \emph{ordinal loss} is $n-d$, where $d$ is the largest integer such that every such instance has a \dMMS{d} allocation that satisfies this comparison.

\begin{theorem}\label{thm:one}
On instances with $n$ agents and additive costs that admit an \MMS\ allocation, the worst-case ordinal loss under one prescribed \EFone\ comparison is $\Theta(\log n)$. The lower bound holds even if all costs are positive rationals and all agents rank the chores in the same strict order.
\end{theorem}

\begin{corollary}\label{cor:full}
There is a constant $\beta>0$ such that, for all sufficiently large $n$, some instance with additive costs admits an \MMS\ allocation but no allocation that is both \EFone\ and \dMMS{(n-\floor{\beta\log n})}.
\end{corollary}

The proof uses the bounds of \citet{hs} and a property of their lower-bound construction. For all pairwise comparisons together, the gap between $\floor{5n/8}$ and $n-\Omega(\log n)$ remains open.

\paragraph{Upper bound.} Leave $h$ empty. For some constant $C>0$ and all sufficiently large $n$, \citet[Theorem~4]{hs} give the other $n-1$ agents a \dMMS{d} allocation with
\[
 d=\max\{1,n-1-\ceil{C\log(n-1)}\}.
\]
Each remaining agent's share depends only on her costs, $M$, and $d$. Restoring $h$ changes none of these. The ordinal loss is therefore $O(\log n)$.

\paragraph{Lower bound.} We remove agents from an instance with no allocation meeting the prescribed shares. The remaining agents must leave many chores unassigned. We then add $h$ and $y$. We want $h$ to take many chores that $y$ cannot afford. The difficulty is that $h$ must still meet her exact share. We use a single costly chore to raise her share and force it into someone else's bundle.

Let $\alpha>0$ be the constant in \cref{lem:start}, set $\beta=\alpha/20$, and write $k=\floor{\beta\log n}$. Take $n$ large enough that $k\ge3$ and the lemma applies to $s=n+16k-2$ agents. In the construction of \citet[Theorem~3]{hs}, each of the $s$ agents can partition the original chores $M$ into $q=s-\floor{\alpha\log s}$ parts of cost at most $1$ each. Yet no allocation to the $s$ agents gives everyone cost at most $1$.

\begin{figure}[t]
\centering
\begin{tikzpicture}[font=\footnotesize,>=Stealth,bx/.style={minimum width=36mm,minimum height=10mm,align=center}]
\node[bx,draw=line,fill=line!5] (s) at (0,0) {Instance of \citet{hs}\\with $s=n+16k-2$ agents};
\node[bx,draw=line,fill=line!5] (r) at (5.5,.7) {Keep $n-2$ ordinary\\agents};
\node[bx,draw=costly,fill=costly!8,dashed] (d) at (5.5,-.8) {Remove $16k$ agents};
\node[bx,draw=good,fill=good!8] (h) at (11,.7) {Add agents $h,y$\\and chores $z,p$};
\draw[->,line,thick] (s.east) -- ++(.45,0) |- (r.west);
\draw[->,costly,thick] (s.east) -- ++(.45,0) |- (d.west);
\draw[->,line,thick] (r.east) -- (h.west);
\draw[->,good,thick,dashed] (h.south) |- (d.east);
\node[anchor=north,align=center] at (11,-.95) {if $h$ and $y$ held little of $M$,\\the removed agents could take it};
\end{tikzpicture}
\caption{The reduction for the lower bound. The dashed arrow shows the contradiction in \cref{lem:absorb}.}\label{fig:lower}
\end{figure}
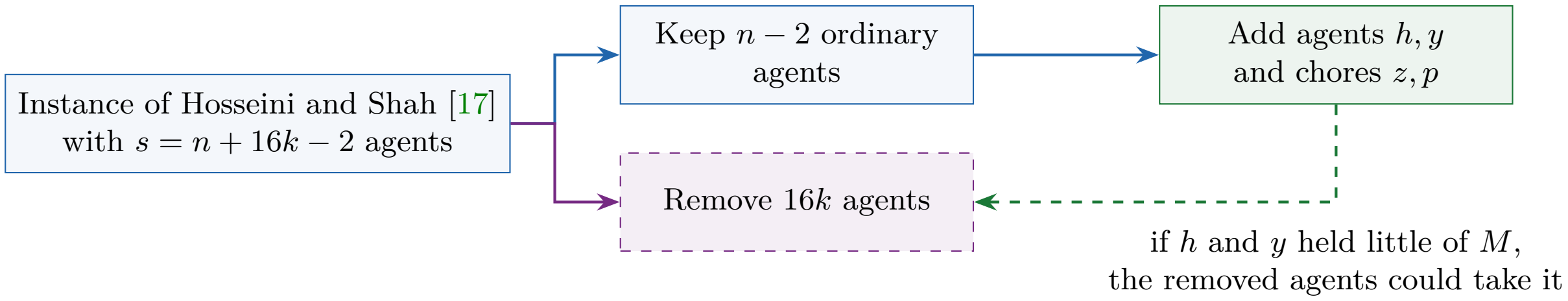

Let $w(g)=\max_i c_i(g)$ over the original $s$ agents and extend $w$ additively. We use the fact that $w(g)\le3c_i(g)$ for every $i$ and $g$ (\cref{lem:start}). Remove $16k$ agents and call the remaining $n-2$ agents \emph{ordinary}. We add $h$ and $y$ in their place (\cref{fig:lower}).

\begin{lemma}\label{lem:absorb}
Suppose that the ordinary agents receive disjoint sets of chores of $M$, each of cost at most $1$ to its owner. Then the remaining chores of $M$ have $w$-cost more than $8k$.
\end{lemma}
\begin{proof}
Each chore has $w$-cost at most $1$. Pack the remaining chores in order, starting a new part whenever the next chore would raise the current cost above $1$. Two consecutive parts together cost more than $1$. Thus $16k+1$ parts would cost more than $8k$. If the cost were at most $8k$, we could give at most one part to each removed agent. All $s$ agents would then pay at most $1$, a contradiction.
\end{proof}

\paragraph{The new instance.} Leave one ordinary agent $j$ empty. Assign disjoint subsets of $M$ to the others, each of cost at most $1$ to its owner. Minimize the $w$-cost of the leftover set $Q$ over both $j$ and these assignments. Write $L=w(Q)>8k$. Fix $g_0\in Q$ and set $T=L-w(g_0)$. We add two chores $z$ and $p$ with the costs in \cref{tab:costs}.
\begin{table}[t]
\centering\small
\caption{Costs in the new instance for the lower bound in \cref{thm:one}.}\label{tab:costs}
\begin{tabular}{@{}lccc@{}}
\toprule
 & $z$ & $p$ & $g\in M$\\\midrule
ordinary agent $i$ & $1$ & $1$ & $c_i(g)$\\
agent $h$ & $T$ & $3$ & $w(g)$\\
agent $y$ & $3$ & $1$ & $w(g)$\\
\bottomrule
\end{tabular}
\end{table}

\begin{proof}[Proof idea for the lower bound in \cref{thm:one}]
The role of $z$ is to set all relevant shares. Chore $p$ prevents $y$ from taking $z$. We give the details in \cref{app:lower}.
\begin{enumerate}[label=(\arabic*)]
\item For $n-k\le d\le n$, each agent's share equals her cost of $z$. Indeed, $q+2\le n-k$. Each ordinary agent uses her own $q$-partition and two singletons. Agents $h$ and $y$ may use any original agent's partition, since each part has $w$-cost at most $3$.
\item An exact \MMS\ allocation exists. Agent $j$ takes $z$, agent $y$ takes $p$ and $g_0$, agent $h$ takes $Q\setminus\{g_0\}$ at cost $T$, and the other ordinary agents keep their sets.
\item In every \dMMS{(n-k)} allocation, the owner of $z$ has no other chore. Agent $y$ cannot be this owner. Otherwise the choice of $L$ implies that $h$ pays more than $T$.
\item Thus $c_h(A_y)\le6$, while \cref{lem:absorb} forces $w(A_h\cap M)>8k-3$. Removing one chore reduces this last quantity by at most $1$. Hence \eqref{eq:onecomp} fails.\qedhere
\end{enumerate}
\end{proof}

In fact, in every \dMMS{(n-k)} allocation of this instance, even after removing up to $k$ chores from her bundle, $h$ pays more than $k$ times her cost of $A_y$. \Cref{cor:full} follows since full \EFone\ includes the prescribed comparison.

\section{Discussion}\label{sec:concl}

We have shown that comparison-based and threshold-based guarantees can be combined for indivisible chores. Several directions remain open. For additive costs, can we achieve \EFone\ together with $d=\floor{2n/3}$? This would match the first polynomial-time guarantee without \EFone~\citep{hss}. The estimates behind $\frac58$ are tight at one end of the parameter range (\cref{lem:overlap}), so a new way of charging rejected chores seems necessary. Is full \EFone\ more expensive than a single comparison? The upper bound in \cref{thm:one} leaves one agent without chores. This settles her own comparisons but may violate \EFone\ for the other agents. Finally, do \EFone\ and exact \MMS\ allocations always exist for personalized bivalued costs? Our quotas do not answer this question. For $d=n$, an agent of quota zero may have $n$ high chores, and \cref{lem:quota} fails (\cref{ex:quotafail}).

\begingroup\small\setlength{\bibsep}{4pt plus 1pt minus 1pt}
\bibliographystyle{plainnat}
\bibliography{References}
\endgroup

\clearpage
\appendix

\section*{Guide to the Appendix}
\begin{center}\small
\begin{tabular}{@{}lll@{}}
\toprule
Appendix & Content & Used in\\\midrule
\ref{app:match} & Matching tools (\cref{lem:match}) & \cref{sec:add,sec:biv}\\
\ref{app:addproofs} & Normalization, short prefixes, sorted lists & \cref{sec:add}\\
\ref{app:grow} & Proof of \cref{thm:add}, part 1: growing prefixes & \cref{sec:hard}\\
\ref{app:hard1} & Proof of \cref{thm:add}, part 2: setting chores aside & \cref{sec:hard}\\
\ref{app:hard2} & Proof of \cref{thm:add}, part 3: singletons and pairs & \cref{sec:hard}\\
\ref{app:biv} & Omitted proofs for personalized bivalued costs & \cref{sec:biv}\\
\ref{app:small} & \EFX\ and \MMS\ for $m\le2n$ chores & \cref{sec:biv}\\
\ref{app:comparison} & Omitted proofs for the lower bound & \cref{sec:loss}\\
\ref{app:unified} & No exact \MMS\ in the unified domain & \cref{sec:contrib}\\
\bottomrule
\end{tabular}
\end{center}
\Cref{prop:warm} uses \cref{app:match,app:addproofs}. For \cref{thm:add}, read \cref{app:grow,app:hard1,app:hard2} in order.

\section{Matching Tools}\label{app:match}

In a bipartite graph of chores and agents, an agent \emph{accepts} her neighbors and \emph{rejects} the other chores. Write $\Gamma(S)$ for the agents who accept some chore of $S$. A set $S$ of chores is \emph{proper} if some agent rejects all of $S$. We require $|\Gamma(S)|\ge|S|$ only for proper sets, since there may be more chores than agents. We call this condition \emph{proper Hall}. A proper set that violates it is a \emph{proper deficiency}. A nonempty proper set attaining equality is \emph{tight}. Part (a) below gives the formulation in \cref{sec:short35}. Parts (b), (c) and (e) give \ref{f1}, \ref{f2} and \ref{f3}, respectively.

\begin{lemma}[Matching tools]\label{lem:match}
Consider a bipartite graph between chores and agents.
\begin{enumerate}[label=\textup{(\alph*)}]
\item Proper Hall holds if and only if, for every agent $i$, the chores rejected by $i$ can be matched to distinct agents. If proper Hall fails, let $S$ be an inclusion-minimal proper deficiency. Then $|\Gamma(S)|=|S|-1$, and for every $g\in S$ the set $S\setminus\{g\}$ can be matched perfectly to $\Gamma(S)$.
\item Let proper Hall hold and let $S$ be tight. Then $S$ can be matched perfectly to $\Gamma(S)$. After removing $S$ and $\Gamma(S)$, proper Hall still holds.
\item Let proper Hall hold and let there be no tight set. Delete at most one chore, and any edges at a single agent $i$. If $i$ now rejects fewer chores than there are agents, proper Hall still holds.
\item Let proper Hall hold and let every agent reject at most $u$ chores. For every integer $w\ge 2u$ that is at most the number of agents, we can keep exactly $w$ agents so that proper Hall still holds.
\item Let proper Hall hold with $k$ agents. Any at most $k$ chores can be matched to distinct agents.
\end{enumerate}
All objects can be found in polynomial time.
\end{lemma}

We use Hall's theorem, the inequality
\[
 |\Gamma(S\cup T)|+|\Gamma(S\cap T)|\le|\Gamma(S)|+|\Gamma(T)|,
\]
and standard algorithms for matching and minimum-cost flow~\citep{amo}.

\begin{proof}[Proof of \cref{lem:match}]
\emph{(a)} The proper sets are precisely the subsets of the rejection sets of individual agents. Apply Hall's theorem to each rejection set. If no matching covers one such set, delete a chore whenever the remaining set still has no covering matching. At termination, every strict subset is matchable. Thus the surviving set $S$ itself violates Hall's inequality. For any minimal proper deficiency $S$ and any $g\in S$, every subset of $S\setminus\{g\}$ satisfies Hall's inequality by minimality. Hence $S\setminus\{g\}$ can be matched into $\Gamma(S)$ and $|S|-1\le|\Gamma(S)|<|S|$.

\emph{(b)} All subsets of a tight set $S$ are proper, so $S$ can be matched into $\Gamma(S)$, and this matching is perfect. Let $T$ be a set of remaining chores that is proper among the remaining agents. Then $S\cup T$ is proper. Removing $\Gamma(S)$ leaves $|\Gamma(S\cup T)|-|S|\ge|S\cup T|-|S|=|T|$ neighbors of $T$.

\emph{(c)} Let $k$ be the number of agents and $T$ be a nonempty set of remaining chores. If $T$ was proper before, it was not tight, so it had at least $|T|+1$ neighbors and lost at most one. If $T$ had all $k$ agents as neighbors and is now proper, then $i$ rejects all of $T$. So $|T|\le k-1$, and $T$ still has $k-1$ neighbors.

\emph{(d)} Suppose that more than $w$ agents are left. A tight set is rejected by some agent, so it has at most $u$ chores. The union of two tight sets has at most $2u\le w$ neighbors, so it is proper. By submodularity and proper Hall it is tight. Hence the union of all tight sets is empty or tight, and it has at most $u$ neighbors. Delete an agent outside this neighborhood. A nonempty set that loses a neighbor and is proper afterwards was proper before, because it still misses a remaining agent. It was not tight, so it still satisfies Hall's inequality. A suitable agent is found by testing proper Hall after each possible deletion.

\emph{(e)} Among at most $k$ chores, a proper set satisfies Hall's inequality by assumption. A set that reaches all $k$ agents satisfies it because it has at most $k$ chores.

\emph{Finding tight sets.} Assume proper Hall. Fix an agent $i$ and restrict the graph to the chores she rejects and all agents. Match all these chores. Direct matched edges toward chores and other edges toward agents. Let $S$ consist of chores from which no unmatched agent is reachable. Each neighbor of $S$ is matched to a chore in $S$, since otherwise a path could leave $S$ and reach an unmatched agent. Thus $S$ is empty or tight. Conversely, every tight set in this graph uses all its neighbors in the matching. No directed path from it can reach an unmatched agent, so it lies in $S$. Repeating the search for each $i$ finds a tight set whenever one exists.
\end{proof}

\section{Omitted Proofs from Section \ref{sec:short35}}\label{app:addproofs}

We complete the proof of \cref{prop:warm} and show why the identities of the chores matter.

\subsection{Normalization: Proof of \texorpdfstring{\cref{lem:scale}}{the normalization lemma}}\label{app:norm}

For $\floor{5n/8}$ we need a few more inequalities. We prove both versions at once.

\begin{lemma}\label{lem:scale2}
For $\theta=\frac38$, the number $\lambda_i$ in \cref{lem:scale} can be chosen such that, in addition,
\begin{equation}\label{eq:n2}
 N_i(\tfrac13)\le2d,\qquad N_i(\tfrac12)\le d,\qquad 2N_i(\tfrac5{16})+N_i(\tfrac38)\le6d .
\end{equation}
\end{lemma}
\begin{proof}[Proof of \cref{lem:scale,lem:scale2}]
First scale by $\ms{i}{d}$. The chores now fit into $d$ bins of cost at most $1$ each. This gives \eqref{eq:n1}. We show the other inequalities for each bin separately.
\begin{itemize}
\item Let $\theta<p\le\frac12$. If a bin contains a chore of cost more than $1-p$, it contains no other chore of cost at least $p$. So it contributes $2$ to $\overline N_i(p)+N_i(1-p)$. Otherwise it contains at most two chores of cost at least $p$, since $3p>1$. The first part of \eqref{eq:n3} follows in the same way with $p=\theta$ and strict inequality.
\item A bin contains at most two chores of cost more than $\frac13$, and at most one of cost more than~$\frac12$.
\item If a bin contains no chore of cost more than $\frac38$, it contains at most three chores of cost more than $\frac5{16}$, since $4\cdot\frac5{16}>1$. It contributes at most $2\cdot3=6$ to the last sum. If it contains a chore of cost more than $\frac38$, it contains at most two chores of cost more than $\frac5{16}$, since $\frac38+2\cdot\frac5{16}=1$. It contributes at most $2\cdot2+2=6$.
\end{itemize}

We now compute the least feasible scale without knowing $\ms{i}{d}$. Write $r_1\ge\cdots\ge r_m$ for the original costs. For a trial divisor $\lambda>0$, evaluate the counts on costs $r_j/\lambda$. The fixed-threshold inequalities change only at $c_i(M)/d$ and at
\[
 r_j/t,\qquad t\in\{1,\tfrac12,\theta,1-\theta,\tfrac13,\tfrac5{16}\}.
\]
Here $c_i(M)$ denotes the original total cost. Since the counts at fixed thresholds use strict inequalities, equality at a breakpoint gives the count just to its right.

It remains to test the second inequality in \eqref{eq:n3}. Assume the first holds. Then $\overline N_i(p)\le N_i(\theta)\le2d$ for $p>\theta$. Thus a violation occurs precisely when there are indices $a,b\in\{1,\ldots,m\}$ with $a+b=2d+1$ and a $p$ satisfying
\[
 \max\{\theta,1-r_b/\lambda\}<p\le\min\{\tfrac12,r_a/\lambda\}.
\]
Such a $p$ exists exactly when $\lambda<\min\{r_a/\theta,2r_b,r_a+r_b\}$. Hence these additional tests also accept equality at their breakpoints. All conditions become weaker as $\lambda$ increases. Testing the positive breakpoints in order yields the minimum $\lambda_i$ in polynomial time. It lies in $(0,\ms{i}{d}]$ by \eqref{eq:n1} and the bin argument.
\end{proof}

\subsection{Short Prefixes: Proof of \texorpdfstring{\cref{lem:shortmain}}{the short-prefix lemma}}\label{app:short}

We prove a slightly more general statement, which we need for \cref{thm:add}. For a set $K$ of chores and a cap $\kappa\ge0$, define the \emph{truncated cost}
\[
 \trunc{i}{\kappa}{K}=\sum_{g\in K}\min\{c_i(g),\kappa\}.
\]

\begin{lemma}[Short prefixes, general version]\label{lem:short}
Let $\theta\in\{\frac38,\frac25\}$ and $d=\floor{(1-\theta)n}$. Assume \eqref{eq:n1} and \eqref{eq:n3} for all agents. Let $R$ consist of $n+e$ chores, where $e\ge1$. Set $K=M\setminus R$ and $\theta_i=\min\{\tfrac12,\min_{g\in R}c_i(g)\}$. Let $w$ be an integer with $\max\{1,(1-2\theta)n-e\}\le w\le\frac{n-e}2$. Suppose that at least $w$ agents $i$ satisfy
\[
 c_i(g)>\theta\ \text{ for all } g\in R\qquad\text{and}\qquad \trunc{i}{\theta_i}{K}\le w\theta_i.
\]
Let $Q$ be the set of these agents. Then \cref{alg:short} computes in polynomial time an \EFone\ allocation in which every agent pays at most $1$.
\end{lemma}

\begin{algorithm}[t]
\caption{Short prefixes}\label{alg:short}
\begin{algorithmic}[1]
\Require The set $R$, the number $w$, and the set $Q$ of agents who satisfy the conditions of \cref{lem:short}.
\Ensure An \EFone\ allocation in which every agent pays at most $1$.
\State Let $K=M\setminus R$ and $\theta_i=\min\{\frac12,\min_{g\in R}c_i(g)\}$. Agent $i\in Q$ accepts $g\in K$ if $c_i(g)\le1-\theta_i$.
\State \textbf{While} a proper deficiency $S$ exists, move $S$ from $K$ to $R$, remove $\Gamma(S)$ from $Q$, and set $w\gets w-|S|$.
\State Keep $w$ workers from $Q$ by \cref{lem:match}(d). Pad $K$ with zero-cost chores if needed so $|K|\ge w$. Set $D\gets K$ and start with empty prefixes.
\State \textbf{While} $|D|>w$, each worker points to a worker with a cheapest prefix. Rotate a cycle. One worker on it takes her cheapest chore from $D$ and adds it to her prefix.
\State Set $e\gets |R|-n$. In turn, $w+e$ nonworkers each \emph{reserve} a cheapest available chore of $D\cup R$. The $n$ unreserved chores are \emph{late}.
\State Match the late chores of $D$ to distinct workers using acceptance edges. Give each remaining worker $i$ a late anchor of cost at most $1-\theta_i$.
\State In reverse order of reservation, pair each reserved chore that costs its owner more than $\theta$ with a late anchor that fits. Give each other nonworker one late anchor.
\State For each remaining reserved chore, its owner takes a cheapest bundle in exchange for her own and adds the chore to it.
\State Remove the chores of cost zero that were added, and \textbf{return}.
\end{algorithmic}
\end{algorithm}

\Cref{lem:shortmain} is a special case. Indeed, $\theta_i\ge\theta$, so $c_i(K)\le w\theta$ implies $\trunc{i}{\theta_i}{K}\le c_i(K)\le w\theta_i$.

\begin{proof}
We follow the steps of \cref{alg:short}. Note that $2d-n\le(1-2\theta)n\le\frac n4$.

\step{Line 2. Enlarging the anchor set.} Suppose $i\in Q$ rejects a chore of $K$. It costs her more than $1-\theta_i\ge\theta_i$. Note that $\theta<\theta_i\le\frac12$. So the chore counts twice in $\overline N_i(\theta_i)+N_i(1-\theta_i)$, and each of the $n+e$ anchors counts at least once. By \eqref{eq:n3}, agent $i$ rejects at most $\frac{2d-n-e}2\le\frac12((1-2\theta)n-e)$ chores of $K$. Let $S$ be a proper deficiency and $s=|S|\ge1$. Some agent of $Q$ rejects all of $S$, so $2s\le(1-2\theta)n-e\le w$. The new parameters are $e+s$ and $w-s$. They satisfy the size bounds, and $w-s>0$. At least $w-s$ agents of $Q$ remain, since $|\Gamma(S)|<s$. For each of them the new anchors cost more than $\theta_i$, and the truncated cost of $K$ drops by exactly $s\theta_i$. So all conditions still hold with the same $\theta_i$.

\step{Line 3. Choosing the workers.} Every agent of $Q$ now rejects at most $w/2$ chores of $K$. So \cref{lem:match}(d) applies. The added chores cost zero and are accepted by all workers.

\step{Line 4. Growing prefixes.} Here $K$ is fixed and $D$ contains the unassigned chores of $K$. Fix a worker $i$. Let $b$ be the least cost of a worker's prefix, $x$ the least cost of a chore in $D$, and $\varrho$ the cost of her own prefix. We claim that $\varrho\le\min\{\theta_i,b+x\}$ at all times. This holds for empty prefixes. Suppose a worker adds a chore. Just before, at least $w+1$ chores remain in $D$, and $b\le\varrho\le\theta_i$. Truncating any prefix of cost at least $b$ leaves cost at least $b$. Indeed, either no chore is truncated or one contributes $\theta_i\ge b$. Summing over prefixes and unassigned chores gives
\[
 wb+(w+1)\min\{\theta_i,x\}\ \le\ \trunc{i}{\theta_i}{K}\ \le\ w\theta_i .
\]
Hence $x<\theta_i$ and $b+x\le\theta_i$. If $i$ adds a chore, her new cost is $b+x$. The other agents on the cycle do not get worse, and $b$ and $x$ never decrease.

\step{Lines 5 and 6. Completing the workers' bundles.} There are $n-w\ge w+e$ nonworkers, so the reservations are possible. They leave $w+n+e-(w+e)=n$ late chores. At most $w$ of them are in $D$, and \cref{lem:match}(e) matches them to distinct workers. Each other worker needs a late anchor of cost at most $1-\theta_i$. By \eqref{eq:n3} she rejects at most $2d-n-e<(1-2\theta)n$ anchors. At least $n-w+1>\frac n2$ late anchors are available even to the last such worker. So every worker pays at most $1$. She removes her last chore and pays $\varrho\le\theta_i$, which is at most the cost of any bundle that contains an anchor. A bundle of another worker whose last chore is in $D$ costs her at least $b+x\ge\varrho$.

\step{Line 7. Expensive reservations.} There are $n-w$ late anchors for $n-w$ nonworkers. Suppose $i$ reserved a chore of cost $v>\theta$ when $n+j$ chores were available. Here $j\ge1$ and all $n+j$ chores cost her at least $v$. If $v>\frac12$, they would contribute at least $2(n+j)>2d$ to \eqref{eq:n3} at $p=\frac12$. Thus $v\le\frac12$ and \eqref{eq:n3} at $p=v$ gives $N_i(1-v)\le2d-n-j\le(1-2\theta)n-j$. At most $j-1$ agents reserved after $i$. When we pair the expensive reservations in reverse order, at least $n-w-j+1>\frac n2-j$ late anchors remain for $i$. One of them fits. Once the other nonworkers receive their late anchors, every bundle contains a chore that was available when $i$ reserved. It costs her at least $v$, so she can remove her late anchor in every comparison.

\step{Line 8. Cheap reservations.} The partial allocation is now \EFone. Before her turn, the owner $i$ of a remaining reserved chore $r$ holds a single chore, even if she was displaced by an earlier swap. She takes a cheapest bundle, of cost at most $c_i(M)/n\le1-\theta$, and adds $r$ of cost at most $\theta$. So she pays at most $1$, and she can remove $r$ in every comparison. If the swap displaces another agent, that agent receives a singleton of cost at most $1$. All other agents see the same bundles as before, one of which has grown. So \EFone\ is preserved.

\step{Line 9.} Removing chores of cost zero does not change the cost of any bundle. If an agent removed such a chore in a comparison, her remaining bundle is empty or she can remove any remaining chore. Each loop removes a chore from consideration, and the matchings and rotations take polynomial time.
\end{proof}

\subsection{Bundle Sizes Depend on the Identities of the Chores}\label{app:sorted}

\begin{proposition}\label{prop:sorted}
Let $n\ge3$ and $2\le d\le n$. No rule that determines the multiset of bundle sizes from the individually sorted cost lists guarantees an allocation that is \EFone\ and \dMMS{d}. This holds even for personalized bivalued costs, and on instances that admit an \EFone\ and \MMS\ allocation.
\end{proposition}

Each agent has one expensive chore. When all agents agree on it, the share bound forces a singleton. When the expensive chores are distinct, \EFone\ rules out singletons. \Cref{fig:orders} illustrates the two instances for $n=3$.

\begin{figure}[t]
\centering
\begin{tikzpicture}[x=.4cm,y=.4cm,font=\footnotesize]
\foreach \x/\t/\r in {0/{Common expensive chore}/{\dMMS{2} requires a singleton},16/{Distinct expensive chores}/{\EFone\ forbids a singleton}}{
 \begin{scope}[xshift=\x*0.4cm]
 \node[font=\small\bfseries] at (5,.55) {\t};
 \foreach \i in {1,...,3}{
 \node[left] at (0.45,-\i) {Agent \i};
 \foreach \j in {1,...,9}{
 \pgfmathtruncatemacro{\expensive}{(\x==0 && \j==1)||(\x>0 && \j==\i)}
 \ifnum\expensive=1
 \fill[costly] (\j-.46,-\i-.46) rectangle (\j+.46,-\i+.46);
 \node[white] at (\j,-\i) {12};
 \else
 \fill[cheap!35] (\j-.46,-\i-.46) rectangle (\j+.46,-\i+.46);
 \node at (\j,-\i) {1};
 \fi}}
 \node[good] at (5,-4.35) {\r};
 \end{scope}}
\end{tikzpicture}
\caption{Three agents and nine chores. Columns are chores. Every agent has the same sorted cost list in both instances, but the feasible bundle sizes differ.}\label{fig:orders}
\end{figure}

\begin{proof}[Proof of \cref{prop:sorted}]
Take $m=3n$ chores. Each agent has one high chore of cost $4n$, and all her other costs are $1$. For every $d$ with $2\le d\le n$ we have $\ms{i}{d}=4n$, since the $3n-1$ low chores fit in one part.

\emph{Instance 1. A common high chore.} The agent who receives it cannot receive anything else in a \dMMS{d} allocation. So there is a bundle of size one. Giving the high chore to one agent and balancing the $3n-1$ low chores among the others is \EFone\ and \MMS.

\emph{Instance 2. Distinct high chores.} Give agent $i$ the high chore of agent $i+1$ (cyclically) and two of the remaining $2n$ chores. Every agent pays $3$, and every bundle costs her at least $3$. So the allocation is envy-free and \MMS.

Suppose some \EFone\ allocation of Instance~2 has a singleton $\{g\}$. Every other agent who finds $g$ low can hold at most two chores. Otherwise removing one leaves cost at least $2$. At most one other agent $j$ finds $g$ high. If she exists, choose a third agent, possible since $n\ge3$. That agent has at most two chores. Both her bundle and $A_j$ consist entirely of chores that are low for $j$. Comparing with her gives $|A_j|\le3$. Thus at most $1+2(n-2)+3=2n<3n$ chores can be assigned, a contradiction.

The sorted lists agree in both instances, but the possible size multisets are disjoint.
\end{proof}

\section{Proof of Theorem \ref{thm:add}, Part 1: Growing Prefixes}\label{app:grow}

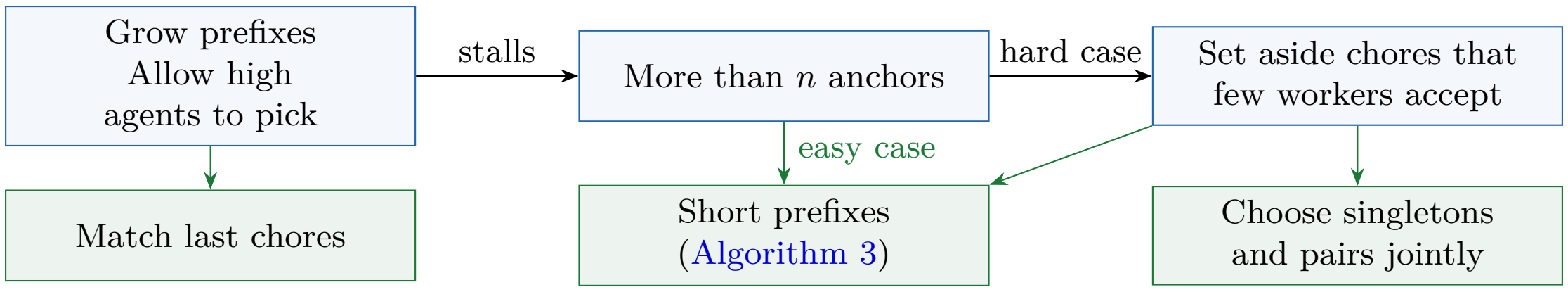
\begin{figure}[t]
\centering
\begin{tikzpicture}[font=\footnotesize,>=Stealth,
box/.style={draw=line,fill=line!5,align=center,minimum height=8.5mm,text width=36mm},
done/.style={box,draw=good,fill=good!8}]
\node[box] (a) at (0,0) {Grow prefixes\\Allow high agents to pick};
\node[box] (b) at (5.4,0) {More than $n$ anchors};
\node[box] (c) at (10.8,0) {Set aside chores that\\few workers accept};
\node[done] (x) at (0,-1.5) {Match last chores};
\node[done] (y) at (5.4,-1.5) {Short prefixes\\(\cref{alg:short})};
\node[done] (z) at (10.8,-1.5) {Choose singletons\\and pairs jointly};
\draw[->] (a)--node[above]{stalls}(b);
\draw[->] (b)--node[above]{hard case}(c);
\draw[->,good] (a)--(x);
\draw[->,good] (b)--node[right]{easy case}(y);
\draw[->,good] (c)--(z);
\draw[->,good] (c.south west)--(y.north east);
\end{tikzpicture}
\caption{The algorithm for $d=\floor{5n/8}$. Each box in the bottom row completes the allocation.}\label{fig:route}
\end{figure}

We prove \cref{thm:add} in this appendix and the next two. Throughout, $\theta=\frac38$, $d=\floor{5n/8}$, and costs are normalized by \cref{lem:scale,lem:scale2}. \Cref{fig:route} summarizes the algorithm. We first extend \cref{alg:basic} and characterize its stalled runs.

\subsection{The Extended Algorithm}\label{sec:growalg}

\Cref{alg:grow} keeps the two graphs of \cref{alg:basic}. Write $k$ for the number of active agents, $t=n-k$ for the number of complete agents, and $V$ for the $k+e$ pending chores. A \emph{pick} rotates a cycle to give the picking agent a cheapest active prefix. She adds her cheapest chore from $V$ to this prefix, removing it from $V$ and decreasing $e$ by one. A high agent may now pick. We must check that enough last chores remain acceptable to her.

Let $\varrho_i$ be the cost of the prefix of $i$. As before, $b_i$ is the least cost of an active prefix, $x_i$ is the least cost of a pending chore, and $\pi_i$ is the maximum of $\theta$ and the costs of all prefixes that $i$ has held. We call $\pi_i$ the \emph{peak price} of $i$. She is \emph{fresh} if $\pi_i=\theta$ and \emph{marked} if $\pi_i>\theta$. The \emph{record} of a marked agent is her most recent pick that attained $\pi_i$. It exists, since rotations never increase a peak price.

\paragraph{Who may pick.} For a high agent $i$, define the following count \emph{before} her proposed pick.
\begin{equation}\label{eq:Ri}
 R_i=|\{g\in V: c_i(g)>1-b_i-x_i\}|
\end{equation}
We call $i$ \emph{allowed} to pick in line~10 if $b_i+2x_i\le1$ and
\begin{equation}\label{eq:allow}
 R_i\le
 \begin{cases}
 5k/8 &\text{if $i$ is fresh and $b_i\ge\frac18$},\\
 k/2 &\text{if exactly one of the two holds},\\
 n/2-t &\text{if $i$ is marked and $b_i<\frac18$}.
 \end{cases}
\end{equation}

Call the applicable right-hand side her \emph{allowance}. The first test ensures that her chosen chore is excluded from $R_i$. We will show that $b_i+x_i$ becomes her peak price. Thus $R_i$ counts precisely her rejections after the pick. Line~9 has a separate justification in \cref{lem:record}.

\paragraph{The local procedure.}\phantomsection\label{app:local} If a sink component $H$ contains at most half the active agents, we complete its members locally. They accept any pending chore that fits on their current prefix. Outsiders keep their acceptance rules and do not pick. While a member of $H$ remains active, finish by a perfect matching if $e=0$. Otherwise, match a tight set if one exists. Both matchings use the full current graph. If neither step applies, each active member of $H$ points to a cheapest prefix among the active members of $H$. Rotate a cycle and let one agent on it take her cheapest pending chore, decreasing $e$ by one.

\begin{algorithm}[t]
\caption{Growing prefixes, extended version}\label{alg:grow}
\begin{algorithmic}[1]
\Require Normalized costs with $m>n$.
\Ensure An \EFone\ allocation in which every agent pays at most $1$, or a pair $(H_0,R_0)$ with the history of the run.
\State All agents are active and low with empty prefixes. $V\gets M$, $e\gets m-n$.
\Loop\ perform the first applicable action, then restart the loop
\State \textbf{if} $e=0$ \textbf{then} match $V$ to the active agents in the matching graph and \textbf{return}.
\State \textbf{if} there is a tight set $S$ \textbf{then} match $S$ to $\Gamma(S)$. These agents are complete.
\State \textbf{if} a low agent $i$ has $x_i>\theta$ \textbf{then} she becomes high.
\State \textbf{if} a pointing cycle contains a low agent \textbf{then} she picks.
\State For lines~8--11, choose a sink component $H$ of the pointing graph. \Comment{all its agents are high}
\State \textbf{if} $|H|\le k/2$ \textbf{then} run the local procedure on $H$. \Comment{completes $H$ or finishes}
\State \textbf{if} all agents of $H$ are marked \textbf{then} the agent of $H$ with the oldest record picks.
\State \textbf{if} some agent of $H$ is allowed to pick \textbf{then} she picks.
\State \textbf{else} \Return\ $H_0=H$, $R_0=V\cup\{\text{all last chores so far}\}$. \Comment{the run \emph{stalls}}
\EndLoop
\end{algorithmic}
\end{algorithm}

\begin{lemma}[Growth]\label{lem:grow}
\Cref{alg:grow} runs in polynomial time. If it returns an allocation, it is \EFone\ and every agent pays at most $1$. If it returns a pair $(H_0,R_0)$, write $e_0$ for the final surplus. Then $|R_0|=n+e_0$ with $1\le e_0\le\frac n4$, and $c_i(g)>\theta$ for all $i\in H_0$ and $g\in R_0$. Put $w_0=\floor{(n-e_0)/2}$ and $\theta_i=\min\{\frac12,\min_{g\in R_0}c_i(g)\}$. One of the following holds.
\begin{enumerate}[label=\textup{(\roman*)}]
\item At least $w_0$ agents $i\in H_0$ satisfy $\trunc{i}{\theta_i}{M\setminus R_0}\le w_0\theta_i$.
\item Condition \textup{(i)} fails, fewer than $\frac n4$ agents were complete when the run stalled, and $|H_0|>0.746\,n$.
\end{enumerate}
\end{lemma}

Cases (i) and (ii) are the easy and hard cases of \cref{sec:hard}. We first justify all steps of the algorithm. We then use the reasons for refusing picks to bound $|H_0|$.

\subsection{Invariants}

Recall that $c_i(M)\le d\le\frac58n$. The quantities $b_i$, $x_i$ and $\pi_i$ never decrease. For the first two, this follows because prefixes only grow or leave and the set of pending chores only shrinks.

We prove \cref{lem:fresh,lem:inv,lem:local,lem:record} by a joint induction on the iterations of \cref{alg:grow}. At the start of an iteration we assume the invariants and all claims about earlier picks. We may then apply \cref{lem:fresh,lem:local,lem:record} to the current state to justify the next action. In particular, no claim about a pick is used to justify that same pick.

\begin{lemma}[Fresh agents]\label{lem:fresh}
Suppose that $H$ in line~7 contains a fresh agent. Then every agent of $H$ finds all $k+e$ pending chores and all $t$ last chores more expensive than $\theta$, and $k\ge\frac34n+e$.
\end{lemma}
\begin{proof}
Each $i\in H$ is high. The pending chores therefore cost her more than $\theta$. By the invariant \eqref{eq:i1} at the start of this iteration, she rejected all earlier last chores at prices at most $\pi_i\le\frac58$. Thus each costs her more than $1-\pi_i\ge\theta$. For a fresh agent, each costs more than $1-\theta$. Applying \eqref{eq:n3} to this agent gives $n+e+t\le2d\le\frac54n$.
\end{proof}

For each active agent $i$ we track a cost increment $u_i$ and a count $\ell_i$. If $i$ has never picked as a high agent, we call her \emph{clean} and put $u_i=\ell_i=0$. Otherwise $\theta+u_i$ is the cost of the chore in her most recent high pick, and $\ell_i$ counts all completions since her first high pick.

\begin{lemma}[Invariants]\label{lem:inv}
The following hold at all times outside local calls. The matching graph satisfies proper Hall. For every active agent $i$,
\begin{align}
 &0\le u_i\le\tfrac18,\qquad \theta+u_i\le\pi_i\le\min\{\tfrac58-u_i,\ b_i+\theta+u_i\},\qquad \varrho_i\le b_i+x_i .\label{eq:i1}
\end{align}
Every last chore so far costs her more than $1-\pi_i\ge\theta+u_i$. Every complete bundle costs her more than $\frac58-u_i$, and more than $\frac58$ if it was completed before her first high pick. Moreover,
\begin{equation}\label{eq:i3}
 \ell_i\le k,\qquad\text{or}\qquad \ell_i\le\tfrac53k,\quad b_i\ge\tfrac18,\quad \pi_i\ge\tfrac12+u_i,\quad u_i\le\tfrac1{16}.
\end{equation}
Every complete agent pays at most $1$. If the run finishes without stalling, she satisfies \EFone\ in the resulting allocation.
\end{lemma}

We derive a bound from the invariants at the start of an iteration. Fix a high agent $i$ and omit her index. Put
\begin{equation}\label{eq:param}
 s=x-\theta,\qquad v=\tfrac14-b,\qquad a=\tfrac58-\pi,\qquad \Sigma=\sum_{g\in V}(c_i(g)-x).
\end{equation}
Then $0\le u\le s$, since $x$ does not decrease. Let $\Pi$ be the total cost of the $k$ active prefixes. The pending chores cost $(k+e)x+\Sigma\ge(k+e)\theta+ks+\Sigma$, and the complete bundles cost at least $\frac58t-\ell u$. Subtracting both from $\frac58n$ gives the \emph{budget inequality}
\begin{equation}\label{eq:i4}
 \Pi+\theta e+ks+\Sigma\ \le\ \tfrac k4+\ell u .
\end{equation}
Since $\Pi\ge kb$, $u\le s$ and \eqref{eq:i3}, it implies $b\le\frac14+\frac23\cdot\frac1{16}<\theta$, and even $b\le\frac14$ if $\ell\le k$. The next observation removes the term $\ell u$ in the cases that matter most.

\begin{claim}\label{cl:half}
Let $\Pi$ be any number that satisfies \eqref{eq:i4} and $\Pi\ge\frac k2(b+\pi)$. Then $\ell\le k$, and $\Pi+\theta e+\Sigma\le\frac k4$.
\end{claim}
\begin{proof}
If $\ell>k$, then \eqref{eq:i3} gives $\Pi\ge\frac k2(\frac18+\frac12)=\frac5{16}k$. But \eqref{eq:i4} gives $\Pi\le\frac k4+\frac23ku\le\frac7{24}k$. So $\ell\le k$, and $\ell u\le ks$.
\end{proof}

\begin{proof}[Proof of \cref{lem:inv}]
Initially all agents accept all chores, every prefix is empty, and all counters vanish. We verify the inductive step, deferring line~8 to \cref{lem:local}.

\step{Lines 4 to 6.} For a low agent, $u_i=\ell_i=0$. Thus the argument of \cref{lem:basic} for a change of status or a low pick applies with $\frac58$ and $\frac38$ in place of $\frac35$ and $\frac25$. Any high agent $j$ on the same cycle receives a prefix of cost at most $\pi_j\le b_j+\theta+u_j\le b_j+x_j$ and retains all her edges. When a tight set is matched, every remaining agent $i$ rejects its chores. Each resulting bundle costs her more than $b_i+1-\pi_i\ge\frac58-u_i$. As $u_i$ and $\pi_i$ never decrease, the earlier lower bounds persist.

\step{High picks.} We claim that every high pick satisfies $b_i+2x_i\le1$ and $R_i<k$. For line~10 this is part of the rule. Note that $\frac n2-t=k-\frac n2\le\frac k2$. For line~9, \cref{lem:record} gives both inequalities and shows that $i$ is clean. Since $b_i<\theta\le\pi_i$, agent $i$ points to a cheapest prefix, and this arc lies on a cycle in $H$. The new prefix costs $b_i+x_i\ge b_i+\theta+u_i\ge\pi_i$. So it is her new peak price, and the pick is her new record. The new value $u_i=x_i-\theta$ satisfies $u_i\le\frac18$ and $b_i+x_i\le1-x_i=\frac58-u_i$. This gives \eqref{eq:i1}, and proper Hall persists by \cref{lem:match}(c). The other agents on the cycle are high. They receive prefixes of cost at most $\pi_j\le b_j+\theta+u_j\le b_j+x_j$ and lose no edges.

\step{The counter $\ell_i$.} A clean agent has $\ell_i=0$. Otherwise consider the last high pick of $i$, and let $k'$ and $t'$ be the numbers of active and complete agents at that time. Use $R_i$ at that pick. Since then her peak price has stayed fixed. As long as $i$ remains active, every new last chore is among those $R_i$ rejections. In particular, $k'-k\le R_i$.
\begin{itemize}
\item If $R_i\le\frac{k'}2$ and this was her first high pick, then $k\ge\frac{k'}2\ge\ell_i$.
\item If $b_i\ge\frac18$ at the pick, then $\pi_i\ge\frac18+\theta+u_i$, and $2x_i\le\frac78$ gives $u_i\le\frac1{16}$. If she was fresh, then $R_i\le\frac58k'$ gives $k\ge\frac38k'$ and $\ell_i\le\frac58k'\le\frac53k$. If she had picked high before, then line~10 was used by \cref{lem:record}. Hence $R_i\le k'/2$ and a fresh agent was present, so $k'\ge\frac34n$ by \cref{lem:fresh}. Hence $k\ge\frac{k'}2\ge\frac38n$ and $\ell_i\le n-k\le\frac53k$.
\item Otherwise, outside the first two cases, $i$ was marked with $b_i<\frac18$ and picked in line~10. Thus $R_i\le\frac n2-t'$. So at most $\frac n2$ agents are complete now, and $\ell_i\le\frac n2\le k$.
\end{itemize}

\step{Complete agents.} The matching in line~3 exists by \cref{lem:match}(e). Whenever $i$ completes her bundle, her last chore fits on top of her prefix. For a low agent this is the definition, and for a high agent it follows from $\varrho_i\le\pi_i$. For \EFone\ she removes it and pays $\varrho_i\le\frac58-u_i$. Every earlier bundle costs her more. Every bundle completed at the same time or later contains a currently active prefix and a currently pending chore, and costs her at least $b_i+x_i\ge\varrho_i$.
\end{proof}

\begin{lemma}[Local calls]\label{lem:local}
A local call on a sink component $H$ with $h=|H|\le\frac k2$ finishes the allocation or completes all members of $H$. Each member pays at most $1$ and satisfies \EFone\ if the run finishes without stalling. The invariants of \cref{lem:inv} persist for all other agents.
\end{lemma}
\begin{proof}
\step{Idea.} Each member of $H$ finds the outsiders' prefixes expensive. The outsiders outnumber or equal the members of $H$, so at most $\frac12$ per member remains for the group. This bounds the cost of a member's prefix and forces each rejected chore to cost more than $\frac12$.

\step{The budget of the group.} Fix $i\in H$ and use the values at the start of the call. Each of the $k-h\ge\frac k2$ prefixes outside $H$ costs $i$ more than $\pi_i$. So $\ell_i\le k$ by \cref{cl:half}. After earlier completions, at most $\frac58k+\ell_i u_i$ remains. Charge each outsider for her prefix and one pending chore, which costs at least $\theta+u_i$. The group has at most
\begin{equation}\label{eq:localbudget}
 \tfrac58k+ku_i-(k-h)(\pi_i+\theta+u_i)\ \le\ \tfrac58k-\tfrac34(k-h)\ =\ \tfrac58h-\tfrac18(k-h)\ \le\ \tfrac h2 .
\end{equation}
Here we used $\pi_i\ge\theta+u_i$ and $k\le2(k-h)$. The bound holds for \emph{any} choice of distinct pending chores for outsiders. At a later step, use the actual last chores of completed outsiders and any distinct pending chores for the remaining outsiders.

\step{Prices during the call.} Suppose $i$ is one of $h'$ remaining members. Let $b$ be her least cost of a remaining prefix in $H$ and $x$ her least cost of a pending chore. Suppose every bundle already completed in $H$ costs her at least $\frac12$. Reserving one pending chore per active outsider as above gives $h'b+(h'+e)x\le\frac{h'}2$. In particular, $b+x\le\frac12$. Agent $i$ holds a prefix of cost at most $b+x$ by \eqref{eq:i1} at entry and by the cheapest-prefix rotations thereafter. Thus she rejects only chores costing more than $\frac12$. If a tight set is matched and $i$ stays active, she rejects all its chores. Each newly completed bundle therefore costs her more than $\frac12$, proving the induction.

\step{Proper Hall.} At entry, the members of $H$ only gain edges. This preserves proper Hall, as does matching any tight set by \cref{lem:match}(b). After a rotation, only the agent adding a chore can lose edges. Suppose she now rejects at least as many chores as there are active agents. Reserve one rejected chore per active outsider. The remaining $h'$ rejected chores alone cost more than $h'/2$, exceeding the remaining group budget. Hence \cref{lem:match}(c) applies and the final matching at $e=0$ exists by part~(e).

\step{\EFone.} A member $i$ removes her last chore, leaving cost at most $b+x\le\frac12$. Bundles completed before the call cost her more than $\frac58-u_i\ge\frac12$, and earlier bundles of $H$ cost at least $\frac12$. Other bundles completed in $H$ cost at least $b+x$. Each outsider's prefix at entry costs her more than $\pi_i$ and will eventually be combined with a chore costing at least $\theta+u_i$. These lower bounds persist even if active outsiders rotate prefixes after the call. Outsiders keep their prefixes and acceptance rules during the call. Hence the arguments for completions and $\ell_i$ in \cref{lem:inv} apply unchanged to them. Each step completes an agent or removes a pending chore, so the call terminates.
\end{proof}

\subsection{Records and Refused Picks}\label{sec:twoest}

The next lemma generalizes the second step in the proof of \cref{lem:basicstall}.

\begin{lemma}[Marked agents]\label{lem:marks}
Consider the set $H$ in line~7. Let $\mathcal S\subseteq H$ be a set of $m'\ge1$ marked agents, and let $i$ be the agent with the oldest record in $\mathcal S$. Then, in the notation \eqref{eq:param} for $i$, inequality \eqref{eq:i4} also holds for $\Pi=(k-m')b+m'\pi$, that is,
\begin{equation}\label{eq:marks}
 (k-m')b+m'\pi+\theta e+ks+\Sigma\ \le\ \tfrac k4+\ell u .
\end{equation}
\end{lemma}
\begin{proof}
Let $b'$ and $x'$ be the least costs of a prefix and of a pending chore for $i$ at her record. Thus $\pi=b'+x'$ has not changed since then. If $i$ is clean, $x'\le\theta$. Otherwise her record is her most recent high pick and $x'=\theta+u$. The $m'$ chores that were added in the records of $\mathcal S$ are distinct, and they were all pending at that time. So each of these \emph{recorded} chores costs $i$ at least $x'$.

A bundle that was completed later and contains $j\ge1$ recorded chores costs her more than $b'+jx'+(1-\pi)=(1-x')+jx'$. The term $1-x'$ covers the charge in \eqref{eq:i4}. It is at least $\frac58$ for a clean agent. Otherwise the bundle was completed after her first high pick, so its charge is only $\frac58-u$. Hence we may add $jx'$. Suppose that $q\le m'$ active prefixes contain recorded chores. Each of them also contains a prefix from the time of the record. So the active prefixes and the added amounts are at least $(k-q)b+qb'+m'x'\ge(k-m')b+m'\pi$, since $b'\le b$.
\end{proof}

Write $\pos{z}=\max\{z,0\}$. A refused pick tells us either that the cheapest pending chore is expensive or that many pending chores cost even more. The next bound covers both possibilities.

\begin{lemma}[Refused picks]\label{lem:refused}
Fix a high agent $i$ and $\Lambda\ge0$. Suppose $b+2x>1$ or more than $\Lambda$ pending chores cost $i$ more than $1-b-x$. Then
\begin{equation}\label{eq:refused}
 \Sigma\ge\Lambda\pos{v-2s},\qquad ks+\Sigma\ge\min\{\Lambda,\tfrac k2\}\,v .
\end{equation}
\end{lemma}
\begin{proof}
Both bounds are immediate for $v\le0$. If $0<v<2s$, then $ks>\frac k2v$. Otherwise $v\ge2s$ and $b+2x=1-v+2s\le1$. More than $\Lambda$ pending chores then cost more than $1-b-x=x+(v-2s)$. This proves the first inequality. For the second, set $L=\min\{\Lambda,\tfrac k2\}$ and use $ks+\Sigma\ge2Ls+L(v-2s)=Lv$.
\end{proof}

\begin{lemma}\label{lem:record}
Suppose that $|H|>\frac k2$ in line~7, all agents of $H$ are marked, and $i$ is the one with the oldest record. Then $i$ is clean, $b_i+2x_i\le1$ and $R_i\le\frac k2$.
\end{lemma}
\begin{proof}
We work at the current iteration of the joint induction. Let $h=|H|$. By \cref{lem:marks} with $\mathcal S=H$, \cref{cl:half} applies to $\Pi=(k-h)b+h\pi$. So
\begin{equation}\label{eq:allmarked}
 (k-h)b+h\pi+\theta e\le\tfrac k4 .
\end{equation}

\step{A clean agent can pick.} Let $i$ be clean and suppose that one of the two inequalities fails. Then $ks+\Sigma\ge\frac k2v$ by \cref{lem:refused}, and $u=0$. So \eqref{eq:marks} gives $(k-h)b+h\pi\le\frac k4-\frac k2(\frac14-b)=\frac k8+\frac k2b$. But the left side is more than $\frac k2(b+\theta)=\frac k2b+\frac3{16}k$, a contradiction.

\step{The agent is clean.} Suppose not. Then her record is her last high pick. As in \cref{lem:inv}, each subsequent last chore is one of the $R_i$ rejections at this pick. Let $k'$, $t'$ and $e'$ describe the state just before it. By \eqref{eq:allmarked}, $\pi<\frac12$. So all last chores cost $i$ more than $\frac12$. By \eqref{eq:n2} there are at most $d$ of them, and $k\ge n-d\ge\frac38n$.

Suppose that the record was made in line~10. All $h$ recorded chores were pending at that high pick and therefore cost $i$ more than $\theta$. So do the $t$ last chores and the $k+e$ pending chores. Together these are $h+n+e$ chores. From $\pi<\frac12$ we get $b_i<\frac18$ at the record. If $i$ was marked before it, then $R_i\le\frac n2-t'$ gives $k\ge\frac n2$. But $h+n+e\le2d$ by \eqref{eq:n3}, so $k<2h\le\frac n2$. If $i$ was fresh before it, then $R_i\le\frac{k'}2$ gives $k\ge\frac{k'}2=\frac{n-t'}2$. But the first $t'$ last chores cost her more than $1-\theta$, so $h+n+e+t'\le2d$ and $k<2h\le\frac n2-2t'$. Both cases are impossible.

So the record was made in line~9, and by induction $i$ was clean at that time. Then \eqref{eq:allmarked} held with more than $\frac{k'}2$ marked agents, so $\theta e'\le\frac{k'}4-\frac{k'}2\theta=\frac{k'}{16}$ and $e'\le\frac n6$. The other $h-1$ agents of $H$ have later records. Every pick uses one unit of surplus. So $h\le e'\le\frac n6$, which contradicts $h>\frac k2\ge\frac3{16}n$.
\end{proof}

\subsection{Stalled Runs}\label{sec:block}

At a stall, $H=H_0$ contains a fresh agent, and no member is allowed to pick. By \cref{lem:fresh}, $k\ge\frac34n+e$. Write $h=|H|$ and $e=e_0$. For $i\in H$ use her parameters in \eqref{eq:param} and put
\[
 T=\tfrac tn<\tfrac14,\quad y=\tfrac hn,\quad J=1-T-y,\quad G_i=(1-T)s+\tfrac\Sigma n,\quad \zeta_i=\tfrac1n\sum_{g\in R_0}(c_i(g)-\theta).
\]
Thus $Jn$ counts active agents outside $H$. The pending chores cost $i$ exactly $(k+e)\theta+nG_i+es$, while $\zeta_i n$ is the excess cost of all anchors over $\theta$ per chore. Since $\ell\le t<k$, we have $v\ge0$. Each of the $k-h$ prefixes outside $H$ costs $i$ more than $\pi$, so $\Pi\ge kb+(k-h)(\pi-b)$. Note that $\pi-b=\frac38+v-a$, and that last chores cost more than $1-\pi=\theta+a$. So \eqref{eq:i4} gives
\begin{equation}\label{eq:halt}
 J\left(\tfrac38+v-a\right)\le(1-T)v-G_i+Tu,\qquad \zeta_i\ge Ta+G_i .
\end{equation}
For a set of $m'$ marked agents, \eqref{eq:marks} gives the first inequality with $\frac{m'}n$ in place of $J$ for the agent with the oldest record.

\begin{figure}[t]
\centering
\begin{tikzpicture}[font=\footnotesize,x=1.12cm,y=1cm]
\draw[fill=gray!35,draw=white] (0,0) rectangle (3.2,.7);
\draw[fill=cheap,draw=white] (3.2,0) rectangle (5.6,.7);
\draw[fill=line!75,draw=white] (5.6,0) rectangle (8.0,.7);
\draw[fill=costly,draw=white] (8.0,0) rectangle (13.2,.7);
\node at (1.6,.35) {$t$ bundles};\node at (4.4,.35) {$h$ prefixes};\node[white] at (6.8,.35) {$k-h$ prefixes};\node[white] at (10.6,.35) {$k+e$ pending chores};
\node[above,align=center] at (1.6,.75) {complete\\$>\frac58-u$ each};
\node[above,align=center] at (4.4,.75) {held in $H$\\$\ge b$ each};
\node[above,align=center] at (6.8,.75) {held outside $H$\\$>\pi$ each};
\node[above,align=center] at (10.6,.75) {pending\\$(k+e)x+\Sigma$ in total};
\draw[thick] (13.75,-.45)--(13.75,1.0);
\draw[<->] (0,-.3)--(13.75,-.3) node[midway,below] {budget $5n/8$ of agent $i\in H$};
\end{tikzpicture}
\caption{Costs at a stall for $i\in H$. A refused pick forces $x$ or $\Sigma$ to be large. The remaining budget limits the number of prefixes outside $H$.}\label{fig:account}
\end{figure}
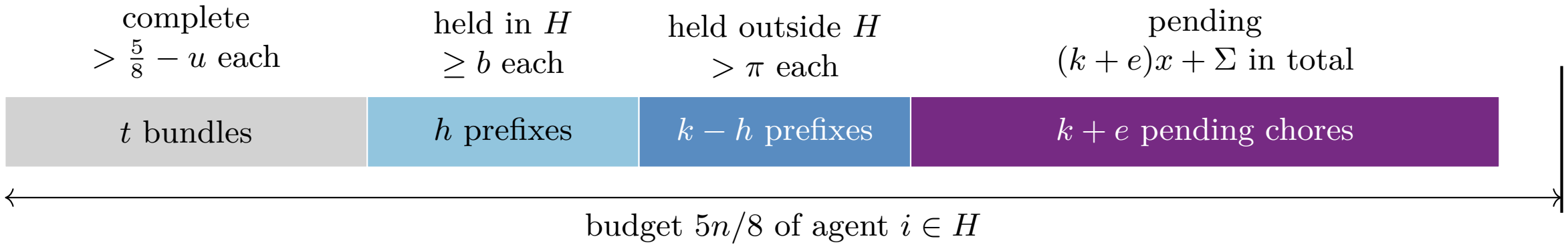

\Cref{fig:account} shows this accounting.

\begin{lemma}[Stalled runs]\label{lem:stall}
Let the run stall. Then $|H|\ge\frac n2$ and $w_0\ge\max\{1,\frac n4-e\}$. If condition \textup{(i)} of \cref{lem:grow} fails, then with $\delta=\frac14-T$
\begin{equation}\label{eq:J}
 J\ <\ \frac{2(1-T)\delta}{\frac54+5\delta}\ \le\ \tfrac65\delta\qquad\text{and}\qquad y>0.746 .
\end{equation}
\end{lemma}
\begin{proof}
\step{Idea.} We give an easily checked sufficient condition for an agent to count toward (i). If a fresh agent fails this test, her anchors have little excess cost over $\theta$. Her refused pick then forces $v$ to be small, leaving little room for prefixes outside $H$. If only marked agents fail the test, we use their records to bound how many fail.

\step{The size of $H$.} Fix a fresh agent $i\in H$. Then $u=0$, $a=\frac14$, and her pick was refused with an allowance of at least $\frac k2$. So $G_i\ge\frac{1-T}2v$ by \cref{lem:refused}, and \eqref{eq:halt} gives
\begin{equation}\label{eq:freshhalt}
 J\left(\tfrac18+v\right)\le(1-T)v-G_i\le\tfrac{1-T}2v .
\end{equation}
Since $v\le\frac14$, this yields $J\le\frac{1-T}3$ and $y\ge\frac23(1-T)\ge\frac12$. The bound $n+e\le2d$ excludes $n\in\{2,3,4,6\}$. So $n\ge5$, and $w_0\ge\frac{n-e-1}2\ge\frac n4-e$ and $w_0\ge1$.

\step{Bad agents.} For fresh $i$ set $\kappa_i=\min\{\frac12,x_i\}$. For marked $i$ set $\kappa_i=\theta+u_i$. In either case $\theta+u_i\le\kappa_i\le\theta_i$, by the lower bounds on pending and last chores. Call $i$ \emph{bad} if $c_i(M\setminus R_0)>w_0\kappa_i$. Every other agent in $H$ counts toward (i), since truncation only decreases cost. We claim that a bad agent satisfies
\begin{equation}\label{eq:bad}
 \zeta_i+\tfrac38u_i<\tfrac1{16} .
\end{equation}
Indeed, $\frac58n\ge c_i(M)>\theta(n+e)+n\zeta_i+w_0(\theta+u_i)$. It suffices to show
\[
 \theta(w_0+e)+w_0u_i\ge\tfrac\theta2n+\tfrac38nu_i.
\]
For $e\ge2$, use $w_0\ge(n-e-1)/2$ and $\theta(e-1)\ge u_i(e+1)$, since $u_i\le\frac18$. For $e=1$, use $w_0+1\ge n/2$ and $w_0\ge3n/8$, valid for $n=5$ and all $n\ge7$.

\step{Case 1. Some fresh agent $i$ is bad.} By \eqref{eq:bad} and \eqref{eq:halt}, $(1-T)s\le\zeta_i<\frac1{16}$, so $s<\frac18$ and $\kappa_i=\theta+s$. The pending chores cost at least $k\theta+nG_i+e(\theta+s)$, the last chores at least $\frac58t$, and the other chores more than $w_0(\theta+s)$. Since $w_0+e\ge\frac n2$, the budget gives
\begin{equation}\label{eq:badfresh}
 G_i+\tfrac s2<\tfrac\delta4 .
\end{equation}
With $G_i\ge\frac{1-T}2v$ we get $v<\frac\delta{2(1-T)}\le\frac18$. So $b>\frac18$, and the allowance of $i$ was $\frac58k$. Now \cref{lem:refused} gives $G_i\ge(1-T)\left(s+\frac58\pos{v-2s}\right)$. If $v=0$, then $J=0$ by \eqref{eq:freshhalt}. Let $v>0$ and $r=\min\{\frac sv,\frac12\}$. Then $G_i\ge(1-T)(\frac58-\frac r4)v$ and $s\ge rv$. Inserting this into \eqref{eq:freshhalt} and \eqref{eq:badfresh} gives
\[
 J\le\frac{(1-T)(\frac38+\frac r4)v}{\frac18+v},\qquad
 v<\frac{\delta/4}{\frac58(1-T)+(\frac12-\frac{1-T}4)r}.
\]
Substitute the upper bound for $v$ in the bound for $J$, which increases with $v$. After using $1-T=\frac34+\delta$ this gives
\[
 J<\frac{2\delta(4\delta+3)(2r+3)}{15+84\delta+(10-8\delta)r}.
\]
The fraction increases with $r$, since $2(15+84\delta)-3(10-8\delta)=192\delta>0$. Taking $r=\frac12$ gives the first bound in \eqref{eq:J}. The bound also holds when $v=0$. The ratio $2(1-T)/(5/4+5\delta)$ decreases in $\delta$ and equals $\frac65$ at $\delta=0$. Finally,
\[
 y=1-T-J>\frac{(\frac34+\delta)(\frac54+3\delta)}{\frac54+5\delta}>0.746,
\]
where the last step is equivalent to $3\delta^2-0.23\delta+0.005>0$. The discriminant of this quadratic is negative.

\step{Case 2. All bad agents are marked.} We prove (i). If no agent in $H$ is bad, use $y\ge\frac12$ and $w_0<\frac n2$. Otherwise write $\xi n$ for the number of bad agents and choose $i$ with the oldest record among them. Put $r=\frac12-T$. Her allowance was at least $rn$. By \eqref{eq:refused}, $(1-2T)s+\frac\Sigma n\ge rv$. Since $\pi\le b+\theta+u\le b+\theta+s$, we have $a+s\ge v$. Now \eqref{eq:bad} and \eqref{eq:halt} give
\[
 \tfrac1{16}>\zeta_i\ge T(a+s)+(1-2T)s+\tfrac\Sigma n\ge\tfrac v2.
\]
Thus $v<\frac18$, so $b>\frac18$. Her allowance was therefore $\frac k2$ and $G_i\ge\frac{1-T}2v$. Adding \eqref{eq:halt} for $J$ and its record version for $\xi$ gives
\[
 (J+\xi)\left(\tfrac38+v-a\right)\le(1-T)v+2Tu .
\]
We claim that the right side is less than $r(\frac38+v-a)$, that is, $\frac v2+2Tu+ra<\frac38r$. By \eqref{eq:bad}, $\frac{1-T}2v<\frac1{16}-Ta-\frac38u$. So the left side is less than
\[
 \frac{1/16}{1-T}+\left(r-\frac T{1-T}\right)a+\left(2T-\frac3{8(1-T)}\right)u .
\]
The coefficient of $u$ is at most $0$ for $T\le\frac14$. The rest is linear in $a\in[0,\frac14]$. At $a=0$ it is less than $\frac38r$, since $r(1-T)\ge\frac3{16}>\frac16$. At $a=\frac14$ it is at most $\frac38r$, since $\frac12-2T\le(\frac12-T)(1-T)$. So $J+\xi<r$ and $y-\xi>1-T-r=\frac12$. More than $n/2$ members of $H$ thus count toward (i).
\end{proof}

\begin{proof}[Proof of \cref{lem:grow}]
There are at most $m$ picks, $n$ completions and $n$ changes from low to high, and every step takes polynomial time. If the algorithm returns an allocation, use \cref{lem:inv,lem:local}. If it stalls, use \cref{lem:fresh,lem:stall}.
\end{proof}

\section{Proof of Theorem \ref{thm:add}, Part 2: Setting Chores Aside}\label{app:hard1}

We now consider case \textup{(ii)} of \cref{lem:grow}. This appendix and the next prove the following proposition.

\begin{proposition}\label{prop:hard}
If \cref{alg:grow} stalls in case \textup{(ii)} of \cref{lem:grow}, we can compute in polynomial time an \EFone\ allocation in which every agent pays at most $1$.
\end{proposition}

We set aside chores that too few workers accept. Either \cref{alg:remove} completes the allocation or enough workers remain for the matching in \cref{app:hard2}. We prove this in \cref{lem:survive}.

\subsection{Overview}\label{sec:overview1}

\paragraph{The algorithm.} A worker receives a prefix and a last chore. Before building any prefixes, we bound the cost of candidate $i$'s prefix by $P_i$. She accepts a last chore $g$ if $c_i(g)\le 1-P_i$. Some agents of $H_0$, called \emph{reserves}, will take pairs instead. They accept only original anchors of cost at most $1-\theta$. In this \emph{worker graph}, a set of chores is proper if some candidate rejects the entire set. We count both candidates and reserves as neighbors.

Suppose a proper set $S$ has fewer than $|S|$ neighbors. We move it to a set $C$ and seek partners for its chores. Pairing a chore with a single cheap choice can be easier than adding it to a prefix. For each $i\in H_0$, let $U_i$ be the larger of $\theta$ and her $(n+1)$st largest cost, except that $U_i=\theta$ for initial reserves. In the \emph{auxiliary graph}, $i$ accepts each $g\in C$ with $c_i(g)\le 1-U_i$. We maintain a maximum matching $\Phi$ in this graph. We remove the matched agents from the worker graph.

\begin{algorithm}[t]
\caption{Setting chores aside}\label{alg:remove}
\begin{algorithmic}[1]
\Require The block $(H_0,R_0)$ of a stalled run and its history.
\Ensure An \EFone\ allocation in which every agent pays at most $1$, or a worker graph with proper Hall and the matching $\Phi$.
\State Set $C\gets\emptyset$ and $\Phi\gets\emptyset$. Split $H_0$ into candidates and reserves as in \cref{sec:setup}.
\Loop
\State If the short-prefix test in \cref{sec:setup} succeeds, \Return\ the allocation of \cref{alg:short}.
\State Compute the number $w$ of workers and the bounds $P_i$. Form the worker graph on $M\setminus C$.
\State If no proper deficiency omits a candidate, \Return\ the graph and $\Phi$.
\State Choose an inclusion-minimal proper deficiency $S$. Match all of $\Gamma(S)$ into $S$.
\State Move $S$ to $C$. Add these edges to $\Phi$ and augment to maximum size. Remove all newly matched agents from the worker graph.
\EndLoop
\end{algorithmic}
\end{algorithm}

\paragraph{Why enough workers remain.} Write $\tau_i=\frac1n\sum_{g\in M}\pos{c_i(g)-\theta}$ for the excess over $\theta$ per agent. Set $R=R_0\cup C$ and $e=|R|-n$. If every chore of $R$ costs $i$ more than $\theta$, then $\trunc{i}{\theta}{M\setminus R}=c_i(M)-n\tau_i-(n+e)\theta$. Since $c_i(M)\le\frac58n$, we obtain
\begin{equation}\label{eq:demand}
 \trunc{i}{\theta}{M\setminus R}\ \le\ \theta\,(\omega_i n-e),\qquad \omega_i=\tfrac83\left(\tfrac14-\tau_i\right).
\end{equation}
We call $\omega_i$ the \emph{demand} of $i$. A group of $w$ workers meets her truncated cost bound whenever $w+e\ge\omega_i n$. Each removal can reduce the number of candidates. Yet every candidate who remains rejected all the removed chores. These chores account for part of $\tau_i$ and hence limit her demand. To quantify this tradeoff, \cref{lem:overlap} also uses the location of the rejected chores at the stall. We make agents with very small excess reserves, since their demand could be too high.

\subsection{Setup}\label{sec:setup}

We discard the assignment of the stalled run but keep its history. By \cref{lem:stall} we may assume \eqref{eq:J}. So, with $\delta=\frac14-T$,
\begin{equation}\label{eq:setup}
 0\le T<\tfrac14,\qquad y=\tfrac{|H_0|}n>0.746,\qquad J=1-T-y<\tfrac{2(1-T)\delta}{\frac54+5\delta}\le\tfrac65\delta .
\end{equation}
Here $Tn$ is the number of last chores assigned before the stall. For $i\in H_0$ we use the parameters $s,v,a,u$ of \cref{lem:inv} and \eqref{eq:param} at the stall, and we write $v_i$ when the agent matters. The pick of $i$ was refused with an allowance of at least $\frac n2-t=(\frac12-T)n$. \Cref{tab:notation} collects the notation of this appendix.

\begin{table}[t]
\centering\small
\caption{Notation for the hard case. All quantities marked with $\ast$ are fractions of $n$.}\label{tab:notation}
\begin{tabular}{@{}ll@{}}
\toprule
Symbol & Meaning\\\midrule
$T$, $y$, $J$ $\ast$ & last chores before the stall, size of $H_0$, active agents outside $H_0$ at the stall\\
$\delta$ & $\frac14-T$\\
$\tau_i$ & excess per agent $\frac1n\sum_{g\in M}\pos{c_i(g)-\theta}$\\
$\omega_i$ $\ast$ & demand $\frac83(\frac14-\tau_i)$ of agent $i$, see \eqref{eq:demand}\\
$U_i$ & $\max\{\theta,\text{$(n+1)$st largest cost of $i$}\}$, and $U_i=\theta$ for initial reserves\\
$C$, $\Phi$ & chores set aside, and a maximum matching of $C$ to $H_0$ at prices at most $1-U_i$\\
$\mathcal H$, $Z$ & current candidates and current reserves (unmatched by $\Phi$)\\
$\alpha,\gamma$ $\ast$ & matched and unmatched chores of $C$: $\alpha n=|\Phi|$, $\gamma n=|C|-|\Phi|$\\
$r$, $\ell$ $\ast$ & $|Z|/n$ and $|C\setminus R_0|/n$\\
$R$, $K$, $e$ & $R=R_0\cup C$, $K=M\setminus R$, $e=|R|-n=e_0+\ell n$\\
$w$, $W$ & number of workers, $W=w/n$\\
$W_0$, $f$ $\ast$ & $W_0=\frac23(1-T)$ and $f=\max\{\frac12,\frac54-y\}$\\
$P_i$ & upper bound on the cost of a prefix of $i$\\
\bottomrule
\end{tabular}
\end{table}

\paragraph{Order statistics.} Before the adjustment for reserves, $U_i\le\frac12$ by \eqref{eq:n2}. The $n$ costliest chores give $\tau_i\ge U_i-\theta$. Since $c_i(M)\ge n\theta+n\tau_i$ for $i\in H_0$, we also have $\tau_i\le\frac14$.

\paragraph{Strong agents.} Call $i$ \emph{strong} if $\tau_i\ge\frac1{16}$, that is, if $\omega_i\le\frac12$. Otherwise $i$ is \emph{weak}. Let $w_0=\floor{(n-e_0)/2}$. Since $w_0+e_0\ge\frac n2$, every strong agent satisfies the condition of \cref{lem:short} for $R_0$ and $w_0$, by \eqref{eq:demand}. (It holds at $\theta$ and hence at $\theta_i\ge\theta$.) Case \textup{(ii)} of \cref{lem:grow} thus implies that \emph{fewer than $w_0\le n/2$ agents of $H_0$ are strong}.

\paragraph{Reserves.} The initial reserves are the agents $i\in H_0$ with $\tau_i<T/4$. For them we permanently set $U_i=\theta$. All other agents of $H_0$ are candidates. So every candidate has $\omega_i\le\frac83\cdot\frac{1-T}4=W_0=\frac12+\frac23\delta$. 

\paragraph{State.} Write $\mathcal H$ and $Z$ for the candidates and reserves currently unmatched by $\Phi$. Set $r=|Z|/n$, $\alpha=|\Phi|/n$ and $\gamma=(|C|-|\Phi|)/n$. Let $K=M\setminus R$ and $\ell=|C\setminus R_0|/n$, so $e=e_0+\ell n$. Write $f=\max\{\tfrac12,\tfrac54-y\}$. This choice will leave enough anchors for the final matching in \cref{sec:joint}.

\paragraph{The number of workers.} At each iteration of \cref{alg:remove}, let $w'=\min\{|\mathcal H|,\floor{(n-e)/2}\}$. The test in line~3 succeeds if at least $w'$ candidates satisfy $\trunc{i}{\theta}{K}\le w'\theta$. By \eqref{eq:demand}, $\omega_i n-e\le w'$ is sufficient for this. The condition at $\theta$ implies the condition at $\theta_i\ge\theta$, so \cref{lem:short} applies with $R$ and $w'$. If the test fails, set $W=w/n$, where
\begin{equation}\label{eq:w}
 w=\max\left\{\min\{|\mathcal H|,\floor{fn}\},\ \ceil{n\max_{i\in\mathcal H}\omega_i}-e\right\}.
\end{equation}
By \eqref{eq:demand}, $\trunc{i}{\theta}{K}\le w\theta$ for every candidate.

\paragraph{The worker graph.} For a candidate $i$ let
\[
 X_0=\begin{cases}\frac5{16}&\text{if }W_0+\gamma\le\frac58,\\\frac13&\text{otherwise,}\end{cases}
 \qquad
 X_i=\min\left\{X_0,\ \tfrac14+v_i\pos{\tfrac1{2(1-W-\gamma)}-1}\right\}.
\]
In \cref{lem:prefix} we will see that $X_i$ bounds the cheapest chore available during the growth of prefixes, and that
\begin{equation}\label{eq:P}
 P_i=\max\left\{U_i,\ 2X_i-\frac{(X_i-\frac14)n-X_i\gamma n+n\tau_i+(\theta-X_i)e}{w}\right\}
\end{equation}
bounds the cost of the final prefix of $i$. In the worker graph a candidate $i$ accepts a chore $g\in M\setminus C$ if $c_i(g)\le1-P_i$. A reserve accepts $g$ if $g\in R_0\setminus C$ and $c_i(g)\le1-U_i=\frac58$. As in \cref{sec:overview1}, proper sets omit a candidate.

\paragraph{What a removal does.} Choose an inclusion-minimal proper deficiency $S$. By the proof of \cref{lem:match}(a), $|\Gamma(S)|=|S|-1$ and $S\setminus\{g\}$ can be matched to $\Gamma(S)$ for any $g\in S$. Every such edge is allowed in the auxiliary graph since $P_i\ge U_i$ for candidates. Add this matching to the old $\Phi$. Its agents were unmatched, so this covers all neighbors of $S$ without losing any previously matched agent. Augment if possible. Augmentation preserves coverage of these agents. The size increases by $|S|-1$ or $|S|$, since deleting the new chores from any matching leaves a matching on the old $C$.
\begin{itemize}
\item If $|\Phi|$ grows by $|S|-1$, every remaining candidate finds \emph{every} chore of $S$ more expensive than $1-U_i$. Otherwise she could take one such chore, $\Gamma(S)$ could take the others, and we could retain the old matching. This would increase its size by $|S|$. We declare one chore of $S$ \emph{hard} and the others \emph{soft}.
\item If $|\Phi|$ grows by $|S|$, we declare all chores of $S$ soft.
\end{itemize}
So $C$ contains exactly $\gamma n$ hard and $\alpha n$ soft chores. Every remaining candidate rejected all of $S$ in the worker graph. Every remaining reserve finds all chores of $S\cap R_0$ more expensive than $\frac58$. The hard and soft labels record when a chore was added. They need not describe its final matching status.

\subsection{What the Stall Says About One Agent}

We first turn the accounting of \cref{sec:twoest} into lower bounds on the excess of an agent.

\begin{lemma}[Excess at the stall]\label{lem:excess}
Let $i\in H_0$, and let $v,a,u$ be her parameters at the stall.
\begin{enumerate}[label=\textup{(\alph*)}]
\item $v\ge0$, $a\ge\max\{u,v-u\}\ge\frac v2$, and $v\ge\frac{J}{4-8J}$.
\item Remove any $Dn$ chores. The remaining chores of $R_0$ have total excess over $\theta$ at least $\pos{\frac12-D}vn$. If $v\le\frac18$, it is at least $\pos{\psi(D)}vn$ with $\psi(D)=\frac12-D+\frac12\min\{T,D\}$.
\item Suppose that $qn$ chores of $M\setminus R_0$ cost $i$ at least $X$, where $X\ge\frac14$. Then $q(X-\frac14+v)+\frac{3e_0}{8n}\le\frac v2$.
\item Let $v\le\frac18$, $\rho>0$ and $0\le \nu\le\frac38$. Suppose that at least $\nu n$ chores that were not last chores before the stall cost $i$ at least $\theta+\rho$. Then
\begin{equation}\label{eq:charge}
 v\ \ge\ \frac{\frac J8+\nu\rho}{\frac12-J+\nu} .
\end{equation}
\end{enumerate}
\end{lemma}
\begin{proof}
\step{Idea.} A refused pick forces a lower bound on the total excess of pending chores (\cref{lem:refused}). We first bound the excess that survives a deletion. We then account separately for costly chores in prefixes and among pending chores.

Let $s$, $\Sigma$ and $G=(1-T)s+\frac\Sigma n$ be as in \cref{sec:twoest,sec:block}. By \eqref{eq:refused} with $\Lambda=(\frac12-T)n$ and $u\le s$,
\begin{equation}\label{eq:key}
 G-Tu\ \ge\ (1-2T)s+\tfrac\Sigma n\ \ge\ \left(\tfrac12-T\right)v,\qquad\text{so}\qquad (1-T)v-G+Tu\le\tfrac v2 .
\end{equation}

\step{(a)} We have seen $v\ge0$, $a\ge u$ and $a\ge v-u$. Now \eqref{eq:halt}, \eqref{eq:key} and $a\le\frac14$ give $J(\frac18+v)\le\frac v2$.

\step{(b)} We bound the excess of each chore from below and truncate it at $v$. If $s\ge\frac v2$, every chore of $R_0$ has excess at least $\frac v2$, since last chores have excess more than $a\ge\frac v2$. The truncated total is at least $\frac v2n$, and each removal reduces it by at most $v$. If $s<\frac v2$, the $Tn$ last chores and more than $(\frac12-T)n$ pending chores have excess at least $v-s$. The other chores have excess at least $s$. Again the total is at least $\frac n2(v-s)+\frac n2s$.

Let $v\le\frac18$. Then $b\ge\frac18$, and the allowance was at least $\frac k2=\frac{1-T}2n$. If $s<\frac v2$, every anchor has excess at least $s$, and at least $\frac{1+T}2n$ have excess at least $v-s$. After the removal of $Dn\le\frac{1+T}2n$ chores, at least $\left((\frac{1+T}2-D)v+(D-T)s\right)n$ remains. Minimizing over $0\le s\le\frac v2$ gives $\psi(D)vn$. For larger $D$ we have $\psi(D)\le0$. If $s\ge\frac v2$, the direct bound $\pos{1-D}\frac v2\ge\psi(D)v$ suffices.

\step{(c)} At the stall the chores of $M\setminus R_0$ were in active prefixes or in the prefixes of complete bundles. We refine the accounting. Let $b=\frac14-v$. An active prefix with $j\ge1$ of the selected chores costs at least $jX\ge b+j(X-b)$. For each complete bundle charge $\frac58-u$, a valid lower bound by \cref{lem:inv}. Its last chore alone costs more than $1-\pi\ge\frac58-u-b$. Thus a complete bundle with $j\ge1$ selected chores costs at least $\frac58-u+j(X-b)$. The pending chores cost at least $\theta(k+e_0)+ks+\Sigma$. Comparing with the budget gives
\[
 q(X-b)+\tfrac{\theta e_0}n\le(1-T)v-G+Tu\le\tfrac v2 .
\]

\step{(d)} Let $qn$ be the number of specified chores in prefixes, including those of completed bundles. The others are pending. We repeat the accounting of (c) with $X=\theta+\rho$, but now charge $\theta$ instead of $b$ to each of the $Jn$ active prefixes outside $H_0$. This is allowed, since they cost more than $\pi\ge\theta$, and an outside prefix with $j\ge1$ specified chores costs at least $\theta+j\rho$. All other extra charges are at least $\rho$ per chore as well. Since $\theta-b=\frac18+v$, we get
\[
 J\left(\tfrac18+v\right)+q\rho\ \le\ (1-T)v-G+Tu .
\]
At least $\pos{\nu-q}n$ specified chores were pending. We claim
\begin{equation}\label{eq:pendingextra}
 G-Tu\ \ge\ \tfrac{1-2T}2v+\pos{\nu-q}(\rho-v).
\end{equation}
If $s\le\frac v2$, truncate the pending excesses at $v$. As in (b), at least $\frac{1-T}2n$ of them are at least $v-s$ and the rest are at least $s$, so $G\ge\frac{1-T}2v$ even after truncation. (The $e_0$ surplus chores contribute at least $e_0s$, which is not part of $nG$.) Restoring the excess above $v$ adds at least $\pos{\nu-q}\pos{\rho-v}$, and $u\le s\le\frac v2$. If $s>\frac v2$, then with $\nu'=\pos{\nu-q}$ we have $G-Tu\ge(1-2T-\nu')s+\nu'\rho$, and $1-2T-\nu'\ge0$. This is at least $\frac{1-2T}2v+\nu'(\rho-v)$.

Finally $q\rho+\pos{\nu-q}(\rho-v)\ge \nu(\rho-v)$. So $J(\frac18+v)\le\frac v2-\nu(\rho-v)$, which is \eqref{eq:charge}.
\end{proof}

Part (d) lets us charge for expensive chores whether they were pending or in a prefix at the stall.

\begin{lemma}[Reserves]\label{lem:reserve}
The initial reserve fraction is at most $T/(\frac32+T)\le\frac17$. Let $r'n>0$ initial reserves have a common set of $\chi n$ chores of $R_0$ that cost each of them more than $\frac58$. Then $\chi<T$ and $r'\le\frac89(T-\chi)$. Consequently, if $r>0$ and $\chi=|C\cap R_0|/n$ at some iteration, then $r+\chi<T$ and $y-r-\chi>W_0$.
\end{lemma}
\begin{proof}
\step{Idea.} We apply the accounting for marked agents to the reserve with the oldest record. By definition, her excess is less than $T/4$. This leaves room for few other reserves, and for even fewer if they agree on many expensive chores.

A fresh agent of $H_0$ finds every last chore more expensive than $\frac58$, so $\tau_i\ge\frac T4$. Hence all reserves were marked at the stall, and $T>0$ if there are any. Take a nonempty group of $r'n$ initial reserves, and let $i$ be the one with the oldest record. By \eqref{eq:halt} for marked agents and \eqref{eq:key},
\begin{equation}\label{eq:res1}
 r'\left(\tfrac38+v-a\right)\le(1-T)v-G+Tu\le\tfrac v2 .
\end{equation}
\Cref{lem:excess}(b) with $D=0$ gives $v\le2\tau_i<\frac T2\le\frac18$. So $b\ge\frac18$, the allowance of $i$ was $\frac k2$, and $G\ge\frac{1-T}2v$ by \cref{lem:refused}. Also $\tau_i\ge Ta+G$ by \eqref{eq:halt}.

\step{The initial fraction.} From $Ta+\frac{1-T}2v<\frac T4$ we get $a<\frac14-\frac{(1-T)v}{2T}$. Insert this into \eqref{eq:res1}. The resulting bound on $r'$ increases with $\frac v2<\frac T4$, and
\[
 r'\le\frac{v/2}{\frac18+\left(2+\frac{1-T}T\right)\frac v2}\le\frac{T/4}{\frac38+\frac T4}=\frac T{\frac32+T}\le\frac17 .
\]

\step{Common expensive chores.} Each of the $\chi n$ chores has excess more than $\frac14$, so $\frac\chi4\le\tau_i<\frac T4$. Suppose $\eta n$ of them were pending at the stall. As in the proof of \eqref{eq:pendingextra},
\[
 G-Tu\ge\tfrac{1-2T}2v+\eta\left(\tfrac14-v\right).
\]
Truncating the pending excesses at $v$ gives a total of at least $(1-T)nv/2$, by the proof of \cref{lem:excess}(d). Thus the other pending chores contribute to $\tau_i$ at least $\frac{1-T}2v-\eta v$. The $(T-\chi+\eta)n$ last chores that are not among the common chores have excess more than $a$. Altogether
\[
 \tfrac T4>\tau_i\ge\tfrac\chi4+(T-\chi)a+\tfrac{1-T}2v-\eta(v-a).
\]
Combining the last two displays with \eqref{eq:res1} gives
\begin{align*}
 r'\left(\tfrac38+v-a\right)&\le\tfrac v2-\eta\left(\tfrac14-v\right)\\
 &\le\frac{(T-\chi)(\frac14-a)}{1-T}+\eta\left(\frac{v-a}{1-T}-\left(\tfrac14-v\right)\right).
\end{align*}
The last bracket is negative, since $v-a\le\frac v2\le\frac1{16}$, $1-T\ge\frac34$ and $v\le\frac18$. As $(\frac14-a)/(\frac38-a)\le\frac23$, we get $r'\le\frac23\cdot\frac43(T-\chi)$.

\step{The last claim.} The remaining reserves find all chores of $C\cap R_0$ more expensive than $\frac58$. So $r+\chi\le\chi+\frac89(T-\chi)<T$. By \eqref{eq:setup}, $y-T-W_0=\frac43\delta-J>0$.
\end{proof}

\subsection{Rejected Chores Are Expensive}\label{sec:reject}

Consider an iteration of \cref{alg:remove} in which the test in line~3 fails. Assume that the following conditions hold at this iteration and at all preceding ones. We verify them by induction in \cref{lem:survive}.
\begin{equation}\label{eq:assume}
\begin{gathered}
\text{All candidates find all chores of $R$ more expensive than $\theta$,}\\
\text{some candidate is weak, and } f\le\tfrac23(1-\gamma).
\end{gathered}
\end{equation}
Fix a candidate $i$ and write $\tau=\tau_i$, $\omega=\omega_i$ and $u=U_i-\theta\in[0,\frac18]$. (This $u$ replaces the parameter at the stall.)

\step{Hard chores.} Let $\gamma'n$ chores cost $i$ more than $1-U_i$. Then
\begin{equation}\label{eq:hard}
 \gamma'\le\tfrac14,\qquad \tau\ge\tfrac{\gamma'}4+(1-2\gamma')u .
\end{equation}
At least $n+1$ chores cost at least $U_i$ if $u>0$, and at least $n+1$ chores cost more than $\theta$ otherwise. So \eqref{eq:n3} gives the first bound. Each of the specified chores has excess more than $\frac14-u$, and at least $(1-\gamma')n$ other chores have excess at least $u$. This gives the second bound. We apply it to the $\gamma n$ hard chores. For a weak candidate it gives $\gamma<\frac14$.

\step{The number of workers.} We have $W\le\min\{\frac23(1-\gamma),W_0\}$ and $W+\gamma<\frac34$. Indeed $\omega_{i'}\le\min\{W_0,\frac23(1-\gamma)\}$ for every candidate $i'$, by \eqref{eq:hard} and the definition of reserves. Rounding up in \eqref{eq:w} costs less than $1\le e$. And $f\le\frac12+\frac\delta5<W_0$ by \eqref{eq:setup}, while $f\le\frac23(1-\gamma)$ by assumption. The second bound follows from $\frac23(1-\gamma)+\gamma<\frac34$.

\step{The price of a rejection.} Let $\lambda=\frac1{12}+\frac{3(\tau-\gamma/4)}{2(1-\gamma)}$. Then
\begin{equation}\label{eq:margin}
 \tfrac58-P_i\ge\min\{\tfrac14-u,\lambda\},\qquad P_i\le1-U_i .
\end{equation}
For the first claim, drop $(\theta-X_i)e\ge0$ in \eqref{eq:P}. The rest of the numerator is $n$ times $(X_i-\frac14)(1-\gamma)+\tau-\frac\gamma4\ge0$. So we may replace $W$ by $\frac23(1-\gamma)$. This gives $\frac58-2X_i+\frac32(X_i-\frac14)+\frac{3(\tau-\gamma/4)}{2(1-\gamma)}$, which is at least $\lambda$ since $X_i\le\frac13$. For the second claim, \eqref{eq:hard} and $1-2\gamma\ge\frac23(1-\gamma)$ give $\lambda\ge u$, and $\frac14-u\ge u$.

So every chore rejected by $i$ costs her more than $\theta+\min\{\frac14-u,\lambda\}$. For fixed $\tau\le\frac14$, $\lambda$ is nonincreasing in $\gamma$. Hence the bound with the current $\gamma$ also holds for all chores that $i$ rejected in earlier iterations.

\step{Many rejections.} Here and in \cref{sec:overlap}, $s$ denotes a fraction relative to $n$, replacing the parameter in \eqref{eq:param}. Let $sn$ count the soft chores of $C$ and any set of chores that $i$ currently rejects. If $\frac14-u\le\lambda$, all $(s+\gamma)n$ chores cost more than $1-U_i$, and \eqref{eq:hard} gives $s+\gamma\le\frac14$ and $\tau\ge\frac{s+\gamma}4$. If $\lambda<\frac14-u$, then
\begin{equation}\label{eq:soft}
 \tau\ge\tfrac\gamma4+s\lambda+(1-s-2\gamma)u,\qquad s<\tfrac49(1-\gamma),\qquad s+2\gamma<1 .
\end{equation}
To see this, note that hard chores have excess at least $\frac14-u\ge\frac18$. So $s\lambda\le\tau-\frac\gamma8\le\frac23(1-\gamma)\lambda$, where the last step uses $\frac{1-\gamma}{18}\ge\frac\gamma8$. Hence $s+2\gamma\le\frac23+\frac43\gamma<1$. So at least $(1-s-\gamma)n$ chores are not counted yet and have excess at least $u$, which proves the first bound. It implies $s\lambda\le\tau-\frac\gamma4=\frac23(1-\gamma)\lambda-\frac{1-\gamma}{18}$, and $\lambda<\frac14$ gives the second bound.

\step{Rejections against demand.} In both cases
\begin{equation}\label{eq:coarse}
 s<\tfrac49,\qquad s+\omega<0.854(1-\gamma).
\end{equation}
If $\frac14-u\le\lambda$, then $\omega\le\frac23(1-s-\gamma)$ and $s\le\frac14(1-\gamma)$, so $s+\omega\le\frac34(1-\gamma)$. Otherwise let $\chi=\frac{\tau-\gamma/4}{1-\gamma}$. From $s\lambda\le\tau-\frac\gamma4$ we get $\frac s{1-\gamma}\le\frac{2\chi/3}{\frac1{18}+\chi}$, and $\frac\omega{1-\gamma}=\frac83(\frac14-\chi)$. So
\[
 \frac{s+\omega}{1-\gamma}\le\frac23+\left(\sqrt{\tfrac23}-\sqrt{\tfrac4{27}}\right)^2<0.854 ,
\]
by the inequality of arithmetic and geometric means applied to $\frac{1/27}{1/18+\chi}$ and $\frac83(\frac1{18}+\chi)$.

\subsection{How Many Candidates Can a Removal Cost?}\label{sec:overlap}

We now prove the main estimate. It improves \eqref{eq:coarse} by using the history of the stalled run. Define
\[
 Y(s)=\begin{cases}y,&s<y-f,\\ \min\{y,s+\frac12\},&s\ge y-f .\end{cases}
\]
We first treat chores that are very expensive.

\begin{lemma}\label{lem:order}
Let $i\in H_0$ be a candidate, and let $gn$ chores cost her more than $1-U_i$. Then
\begin{align}
 &g+\omega_i<y,\label{eq:o1}\\
 &g\ge y-f\ \Longrightarrow\ \tau_i>\tfrac1{16},\label{eq:o2}\\
 &\tau_i\le\tfrac1{16}\ \Longrightarrow\ f\le\tfrac23(1-g).\label{eq:o3}
\end{align}
In particular $s+\omega_i<Y(s)$ for all $0\le s\le g$.
\end{lemma}
\begin{proof}
\step{Idea.} The $gn$ expensive chores, together with the lower bound on other costs from $U_i$, force $\tau_i\ge g/4$. The only critical case is $g$ close to $\frac14$ and $y$ slightly below $\frac34$. In this case \cref{lem:excess} gives a small additional excess, and this is enough.

Write $\tau=\tau_i$, $u=U_i-\theta$ and $v=v_i$. By \eqref{eq:hard}, $g\le\frac14$ and $\tau\ge\frac g4$, with strict inequality if $g>0$. Put $\Delta=\frac14-g$ and $a_0=\frac34-y=J-\delta$, so $f=\max\{\frac12,\frac12+a_0\}$.

\step{The case $a_0\le0$.} Now $f=\frac12$ and $y\ge\frac34$. We have $g+\omega_i\le\frac23+\frac g3\le\frac34$, with strict inequality for $g<\frac14$, and also for $g=\frac14$ since $\tau>\frac g4$. This gives \eqref{eq:o1}. If $g\ge y-f\ge\frac14$, then $g=\frac14$ and $\tau>\frac1{16}$. And $\frac23(1-g)\ge\frac12=f$.

\step{A lower bound on $\tau$ for $a_0>0$.} By \eqref{eq:setup}, $\delta<J<\frac65\delta$. This gives $\delta>5a_0$ and $J>6a_0$. It also gives $\frac54+5\delta<2(\frac34+\delta)$, so $\delta<\frac1{12}$ and $T>\frac16$. And $y>0.746$ gives $a_0<0.004$. At least $\pos{g-T}n=\pos{\delta-\Delta}n$ of the specified chores were not last chores. Their excess is more than $\frac14-u\ge\frac18$. \Cref{lem:excess}(d) with $\nu=\pos{\delta-\Delta}\le\delta<J$ gives, if $v\le\frac18$,
\[
 v\ge\frac{\frac18(J+\nu)}{\frac12-J+\nu}\ge\tfrac14(J+\nu)>\tfrac14(11a_0-\Delta).
\]
Let $g>\frac16$. The contribution to $\tau$ from the remaining chores is at least
\[
 E^*:=\min\left\{\left(\tfrac12-g\right)\tfrac18,\ \psi(g)\cdot\tfrac14\pos{11a_0-\Delta}\right\}\ \ge\ \tfrac1{12}(11a_0-\Delta),
\]
by \cref{lem:excess}(b), where we used $\psi(g)\ge\frac13$ and $\frac1{32}>\frac{11}{12}a_0$. Their contribution is also at least $(1-g)u$. We take the weighted average of the two bounds with weight $\frac g{1-g}$ on the second one. The specified chores contribute more than $g(\frac14-u)$. The terms with $u$ cancel, and
\begin{equation}\label{eq:ordercharge}
 \tau-\tfrac g4\ >\ \tfrac{1-2g}{1-g}E^*\ \ge\ \tfrac1{18}(11a_0-\Delta),
\end{equation}
where the last step uses $\frac{1-2g}{1-g}\ge\frac23$ if $11a_0\ge\Delta$. If $11a_0<\Delta$, the right side is negative and the claim is trivial.

\step{Conclusion for $a_0>0$.} If \eqref{eq:o1} fails, then $\tau-\frac g4\le\frac38(a_0-\frac\Delta3)$. This forces $\Delta\le3a_0$, so $g>\frac16$. It contradicts \eqref{eq:ordercharge}, since $\frac{11}{18}>\frac38$ and $\frac1{18}<\frac18$. If \eqref{eq:o2} fails, then $\Delta\le2a_0$ and $\tau-\frac g4\le\frac\Delta4$. But \eqref{eq:ordercharge} with $11a_0\ge\frac{11}2\Delta$ gives $\tau-\frac g4>\frac\Delta4$. If \eqref{eq:o3} fails, then $\frac12+a_0>\frac12+\frac23\Delta$, so $\Delta<\frac32a_0$ and $g>\frac14-2a_0=y-f$. This contradicts \eqref{eq:o2}.

\step{The last claim.} If $Y(s)=y$, use \eqref{eq:o1}. Otherwise $g\ge s\ge y-f$ and $Y(s)=s+\frac12$, and \eqref{eq:o2} gives $\omega_i<\frac12$.
\end{proof}

\begin{lemma}[Overlap]\label{lem:overlap}
Consider a removal in \cref{alg:remove} under the assumptions of \cref{sec:reject}. Let $sn$ be the number of soft chores before the removal plus the size of the removed set. Then every candidate $i$ who remains satisfies $s+\omega_i<Y(s)$.
\end{lemma}

Suppose the inequality fails. Then $\tau_i$ is small, yet $i$ rejected all $(s+\gamma)n$ chores we count. The rejected chores contribute to $\tau_i$ by \cref{sec:reject}. The remaining original anchors contribute as well, by \cref{lem:excess}(b). At most $Tn$ of the counted chores were last chores, so the rest give a lower bound on $v_i$ by \cref{lem:excess}(d). Combining these bounds yields an impossible quadratic inequality in $s$.

\begin{proof}
Fix a remaining candidate $i$ and suppose $s+\omega_i\ge Y(s)$. Write $\tau=\tau_i$, $u=U_i-\theta$, $v=v_i$, and let $g=\gamma$ be the value \emph{before} the removal. We count all chores already in $C$ and all those about to be removed. Put $a_0=J-\delta$, so $y=\frac34-a_0$, and
\begin{equation}\label{eq:jbar}
 j=\frac{2(\frac34+\delta)\delta}{\frac54+5\delta},\qquad \bar a=j-\delta=\frac{\delta(1-12\delta)}{5+20\delta},\qquad J<j,\quad a_0<\bar a\le\tfrac\delta5 .
\end{equation}
Since $i$ is a candidate, our assumption gives
\begin{equation}\label{eq:tau0}
 \tfrac T4\le\tau\le\tau_0:=\tfrac14-\tfrac38(Y(s)-s).
\end{equation}

\step{Step 1: two branches.}
\begin{enumerate}[label=(\Roman*)]
\item If $Y(s)=y$, then $\tau_0=\frac1{16}+\frac38(s-\frac14+a_0)$, and $\tau\ge\frac T4=\frac1{16}-\frac\delta4$ gives $s\ge\frac14-\frac23\delta-a_0$.
\item If $Y(s)<y$, then $y-f\le s<y-\frac12$. So $a_0>0$, $\delta<\frac1{12}$, $\tau_0=\frac1{16}$, and $\frac14-2a_0\le s<\frac14-a_0$.
\end{enumerate}
Since $a_0<\delta/5$, both branches give $s>T$. Moreover $Y(s)>0.742$, so \eqref{eq:coarse} gives $g<\frac2{15}$. If $\frac14-u\le\lambda$, all $(s+g)n$ chores cost more than $1-U_i$, and \cref{lem:order} contradicts our assumption. So \eqref{eq:soft} applies. In particular $\frac s{1-g}<\frac49$ and $s+2g<1$.

\step{Step 2: a common lower bound on the price of rejected chores.} Let
\[
 B=\min\{W_0,\tfrac23(1-g)\},\qquad \vartheta=2B-1+g ,
\]
and choose $x\le\frac1{12}$ that bounds $X_i-\frac14$ from above at all iterations so far. We can always take $x=\frac1{12}$. We claim that every counted chore has excess more than $\min\{\frac14-u,\rho\}$, where
\begin{equation}\label{eq:rho}
 \rho=\tfrac18+\frac{\tau-\frac g4-\vartheta x}{B} .
\end{equation}
At an iteration with hard fraction $g'\le g$ we have $W\le b_0(1-g')$ with $b_0=\frac B{1-g}\in(\frac12,\frac23]$. As in the proof of \eqref{eq:margin}, the second term in \eqref{eq:P} leaves a margin of at least
\[
 \tfrac18+\frac1{b_0}\left(\frac{\tau-g'/4}{1-g'}-(2b_0-1)(X_i-\tfrac14)\right).
\]
This is nonincreasing in $g'$ and in $X_i$. At $g'=g$ and $X_i-\frac14=x$ it equals $\rho$.

If $\rho\ge\frac14-u$, \cref{lem:order} gives a contradiction again. So $\rho<\frac14-u\le\frac14$. Also $\rho>0$, since $\tau\ge\frac g4$ and $\frac{\vartheta x}B\le(2-\frac1{b_0})\frac1{12}\le\frac1{24}$.

\step{Step 3: adding up the excess.} Let $(c,V)=(\frac12,\frac18)$ if $v>\frac18$ and $(c,V)=(\frac{1+T}2,v)$ if $v\le\frac18$. By \cref{lem:excess}(b) and $s\ge T$, the uncounted chores contribute at least $\pos{c-s-g}V$ to $\tau$. By the definition of $U_i$, this contribution is also at least $(1-s-g)u$. We give the second bound weight $\frac g{1-s-g}\le1$. The hard chores contribute at least $g(\frac14-u)$ and the other counted chores at least $s\rho$. The terms with $u$ cancel. Multiplying by $B$ and inserting \eqref{eq:rho} gives
\begin{equation}\label{eq:coupled}
 B\left(1-\frac g{1-s-g}\right)\pos{c-s-g}V\ \le\ (B-s)\left(\tau_0-\tfrac g4\right)-\tfrac{sB}8+s\vartheta x .
\end{equation}
Here we used $s<B$, which follows from $s<\frac49(1-g)$ and $W_0\ge\frac12$. We lower bound the factor multiplying $BV$ by a linear function of $g$.
\begin{equation}\label{eq:tangent}
 \left(1-\frac g{1-s-g}\right)\pos{c-s-g}\ \ge\ c-s-\kappa g,\qquad
 \kappa=\begin{cases}\frac{13-9s}8&\text{if }v>\frac18,\\ \frac32&\text{if }v\le\frac18.\end{cases}
\end{equation}
Indeed $\frac{c-s-g}{1-s-g}\le\frac{c-s}{1-s}$. For $c=\frac12$ the function $\frac{c-s}{1-s}$ is concave and lies below its tangent $\frac{5-9s}8$ at $s=\frac13$. For $c=\frac{1+T}2$ it is at most $\frac12$, since $s\ge T$. If $c<s+g$, the right side of \eqref{eq:tangent} is negative, because $\kappa\ge1$.

\step{Step 4: the range away from the tight endpoint.} We treat $v>\frac18$ for all $\delta$, and $v\le\frac18$ on branch (I) for $\delta\ge\frac1{16}$. If $v>\frac18$, then $\tau\ge\frac v2>\frac1{16}$ by \cref{lem:excess}(b), so we are on branch (I) as well. Take $x=\frac1{12}$, and let $V_0=\frac18$ if $v>\frac18$ and $V_0=\frac J{4-8J}$ otherwise. By \cref{lem:excess}(a), \eqref{eq:coupled} holds with $V_0$ in place of $V$.

\emph{Reduction to $g\le T$.} Suppose $g>T$. Then $B=\frac23(1-g)$. Keep $\hat s=\frac s{1-g}$ fixed, put $\hat r=\frac g{1-g}$, and divide \eqref{eq:coupled} by $B(1-g)$. The right side becomes
\[
 \left(1-\tfrac32\hat s\right)\left(\tfrac14-\tfrac38y(1+\hat r)+\tfrac38\hat s\right)-\tfrac{\hat s}8+\tfrac{\hat s}{24},
\]
and the left side becomes $V_0\left(1-\frac{\hat r}{1-\hat s}\right)\pos{c-\hat s-(1-c)\hat r}$. As $\hat r$ decreases, the right side grows at rate $(1-\frac32\hat s)\frac38y$, and the left side grows at rate at most $V_0\left(1-\frac{\hat s(1-c)}{1-\hat s}\right)$. The first rate is larger. If $V_0\le\frac1{12}$, use $\hat s<\frac49$ and $y>0.746$. This covers $V_0=\frac J{4-8J}$, since $J<j\le\frac15$. If $V_0=\frac18$ and $c=\frac12$, divide by $1-\frac32\hat s$ and use $\frac1{8(1-\hat s)}<\frac9{40}<\frac38y$. So the inequality persists when $g$ is lowered to $T$. The new $s=\hat s(1-T)$ satisfies $T\le s<\frac49$. From now on $g\le T$ and $B=W_0$. In this reduction we keep using the affine expression for $\tau_0$ on branch (I).

\emph{Reduction to $J=j$.} Apply \eqref{eq:tangent}. If $c-s-\kappa g<0$, then \eqref{eq:coupled} says that its right side is nonnegative, and this already implies the conclusion below. Otherwise we may increase $J$ to $j$ while $s$ is fixed, as we now show. The right side grows by $\frac38(W_0-s)$ per unit of $J$. For $v\le\frac18$ the left side grows by at most $\frac{W_0(c-s)}{4(1-2j)^2}$ per unit. The bounds
\[
\renewcommand{\arraystretch}{1.35}
\begin{array}{c|ccc}
 \text{range of }\delta & [\frac1{16},\frac3{28}] & [\frac3{28},0.18] & [0.18,\frac14]\\\hline
 \frac{W_0(c-s)}{W_0-s}\le & 0.88 & 0.625 & 0.535\\
 j\le & 0.104 & 0.16 & 0.2
\end{array}
\]
show that the second rate is smaller. (In the first range $\frac{W_0(c-s)}{W_0-s}\le\frac47\left(1+\frac{5/96}{13/24-4/9}\right)$. For $\delta\ge\frac3{28}$ we have $W_0\ge c$, and the ratio is at most $c$.) Finally $\frac j{4-8j}\ge\frac7{24}\delta$, since $1-8\delta+112\delta^2>0$. Let $V_*=\frac18$ for $v>\frac18$ and $V_*=\frac7{24}\delta$ otherwise. Put $a_0=\bar a$ in the branch (I) formula for $\tau_0$. The polynomial
\begin{equation}\label{eq:farpoly}
 \cP_1(s)=(W_0-s)\left(\tau_0-\tfrac g4\right)-\tfrac{sW_0}8+\tfrac{s(2W_0-1+g)}{12}-W_0(c-s-\kappa g)V_*
\end{equation}
must therefore be nonnegative at some $s$. It is affine in $g$, so it suffices to refute this for $g=0$ and $g=\min\{\frac2{15},T\}$. As a polynomial in $s$ it has leading coefficient $-\frac38$. \Cref{tab:signs} shows that its discriminant is negative.

\step{Step 5: the range near the tight endpoint.} It remains to treat $v\le\frac18$ on branch (I) with $\delta\le\frac1{16}$ and on branch (II). Now $T\ge\frac16>\frac2{15}>g$, so $B=W_0$. Put $w_*=\frac23\delta$, so $\vartheta=2w_*+g$.

\emph{A bound on $s$.} By Step~3, $s\rho\le\tau-\frac g4=W_0(\rho-\frac18)+\vartheta x$. So $(W_0-s)\rho\ge\frac{W_0}8-\vartheta x$, and $\rho<\frac14$ gives $s<\frac{W_0}2+\frac\vartheta3=\frac14+\frac79\delta+\frac g3$. On branch (I) this is less than $0.35$. On branch (II) we have $s<\frac14$.

\emph{A bound on $v$.} We use \cref{lem:excess}(d). At least $(s+g-T)n\ge(s-T)n$ counted chores were not last chores. We take $\nu=\frac\delta3-\bar a$ on branch (I) and $\nu=\frac35\delta$ on branch (II). By Step~1, $0\le \nu\le s-T$ in both cases. From $\tau\ge\frac1{16}-\frac\delta4$, $x\le\frac1{12}$ and \eqref{eq:rho} we get
\[
 \rho\ \ge\ \tfrac18+\frac{\frac1{16}-\frac{13}{36}\delta-\frac g3}{W_0}\ \ge\ \tfrac14-\tfrac89\delta-\tfrac23g .
\]
Take $g_1=\frac1{32}$ if $g\le\frac1{32}$ and $g_1=\frac2{15}$ otherwise. Then $\rho\ge\rho_1:=\frac14-\frac89\delta-\frac23g_1>0$, so
\begin{equation}\label{eq:nearv}
 v\ \ge\ V(J):=\frac{\frac J8+\nu\rho_1}{\frac12-J+\nu} .
\end{equation}

\emph{The value of $x$.} For $g\le\frac1{32}$ we use the definition of $X_i$. Since $W\le\frac12+w_*$ and the hard fraction is at most $g$, we can take $x=v\frac{w_*+g}{\frac12-w_*-g}$. Then
\[
 \vartheta x\le\frac{(2w_*+\frac1{32})(w_*+\frac1{32})}{\frac12-w_*-\frac1{32}}\,v\le L_0v,\qquad L_0=\tfrac1{400}+\tfrac7{20}\delta .
\]
The fraction is convex in $\delta$, so the last bound need only be checked at $\delta=0$ and $\delta=\frac1{12}$. For $g>\frac1{32}$ we take $x=\frac1{12}$. We write $\vartheta x\le\beta_0+\beta_1v$ with
\[
 (\beta_0,\beta_1,g_1)=\left(0,L_0,\tfrac1{32}\right)\ \text{ if }g\le\tfrac1{32},\qquad
 (\beta_0,\beta_1,g_1)=\left(\tfrac{2w_*+g}{12},0,\tfrac2{15}\right)\ \text{ if }g>\tfrac1{32}.
\]
Now \eqref{eq:coupled} and \eqref{eq:tangent} give
\begin{equation}\label{eq:nearpoly}
 0\ \le\ (W_0-s)\left(\tau_0-\tfrac g4\right)-\tfrac{sW_0}8+s\beta_0-\left[W_0\left(c-s-\tfrac32g\right)-s\beta_1\right]v .
\end{equation}
The bracket is positive, since $c\ge\frac7{12}$, $s<0.35$, and $\beta_1=0$ or $g\le\frac1{32}$, $\beta_1<0.032$. Thus replacing $v$ by $V(J)$ in \eqref{eq:nearpoly} can only increase the right side.

\emph{Eliminating $J$.} On branch (I) increase $J$ to $j$, keeping $s$ fixed. Since $j\le0.065$, $\nu\le0.021$ and $\rho_1\le11/48$,
\[
 V'(J)=\frac{1/16+\nu(1/8+\rho_1)}{(1/2-J+\nu)^2}<0.37.
\]
The bracket in \eqref{eq:nearpoly} divided by $W_0-s$ is at most $W_0(c-s)/(W_0-s)<0.917$, using $W_0\ge1/2$, $c\le5/8$ and $s<0.35$. The product is less than $3/8$, so the right side with $v=V(J)$ does not decrease. On branch (II), $\tau_0=1/16$ is independent of $J$, so we decrease $J$ to $\delta$.

Write $J_*=j$ on branch (I) and $J_*=\delta$ on branch (II). Since $\nu\le J_*$, we have $V(J_*)\ge J_*/4+2\nu\rho_1$. The following values $V_*$ lower bound this last expression \emph{after} the substitution.
\begin{equation}\label{eq:Vstar}
\renewcommand{\arraystretch}{1.35}
\begin{array}{c|cc}
 V_* & g\le\frac1{32} & g>\frac1{32}\\\hline
 \text{branch (I)} & 0.36\,\delta & 0.32\,\delta\\
 \text{branch (II)} & 0.43\,\delta & 0.35\,\delta
\end{array}
\end{equation}
To check the table, divide $J_*/4+2\nu\rho_1-V_*$ by $\delta$. On branch (I), multiplying by $1+4\delta$ gives a concave quadratic, nonnegative at $0$ and $1/16$. On branch (II), the quotient is affine and decreasing, and positive at $1/12$.

\emph{The final check.} Let $\cP_2(s)$ be the right side of \eqref{eq:nearpoly} with $v=V_*$ and, on branch (I), $a_0=\bar a$ in $\tau_0$. For $g\le\frac1{32}$ it decreases in $g$, because $\frac14(W_0-s)>0.0375$ and $\frac32W_0V_*<0.03$. So $g=0$ is the worst case. For $g>\frac1{32}$ it is affine in $g$, and we check $g=\frac1{32}$ and $g=\frac2{15}$ with the second column of \eqref{eq:Vstar}.

On branch (II) the derivative in $s$ is at most
\[
 -\tfrac1{16}+\tfrac14\cdot\tfrac2{15}-\tfrac1{16}+0.021+\left(\tfrac59+0.032\right)\tfrac{0.43}{12}<0 .
\]
So it suffices to consider the lower endpoint $s=\frac14-2\bar a$. On branch (I) we use the discriminant, except for $g=0$ and $\delta\le\frac1{48}$. In this case let $s_0=\frac14-\frac23\delta-\bar a$ be a lower bound on $s$. The derivative $\cP_2'(s_0)$ has the sign of $87840\delta^3+171376\delta^2+47854\delta-1875$, which is negative for $\delta\le\frac1{48}$. So the maximum over $s\ge s_0$ is
\[
 \cP_2(s_0)=\frac{\delta(4\delta+3)(172080\delta^2-502808\delta-365)}{1800000(4\delta+1)}<0 .
\]
The remaining signs are in \cref{tab:signs}. This contradiction proves the lemma.
\end{proof}

\paragraph{Certifying the signs.}\label{sec:checks} For $\cP=\cP_1$, and for $\cP=\cP_2$ on branch (I), we show that the discriminant is negative. That is, we show $P(\delta)>0$ for the polynomial
\[
 P(\delta)=-(1+4\delta)^2\left(\cP'(0)^2+\tfrac32\cP(0)\right),
\]
where the prime is the derivative in $s$. For branch (II) let $P(\delta)=-(1+4\delta)\cP_2(\frac14-2\bar a)$, divided by $\delta$ in the row $g=0$. On each interval $[l,u]$ of \cref{tab:signs}, $P$ is a polynomial in $\delta$ with rational coefficients, say of degree $m'$. We write it as
\[
 P(\delta)=\sum_{j=0}^{m'}\beta_j\binom{m'}j\left(\frac{\delta-l}{u-l}\right)^j\left(\frac{u-\delta}{u-l}\right)^{m'-j}.
\]
The basis functions are nonnegative and sum to $1$. Thus positive \emph{Bernstein coefficients} $\beta_j$ certify $P>0$ on $[l,u]$. For a direct check, expand $P(l+(u-l)t)=\sum_{k=0}^{m'}p_k t^k$. Then $\beta_j=\sum_{k=0}^j p_k\binom jk/\binom{m'}k$. \Cref{tab:signs} uses exact rational arithmetic.

\begin{table}[t]
\centering\small
\renewcommand{\arraystretch}{1.3}\caption{Bernstein coefficients for the proof of \cref{lem:overlap}. The last column lists $\floor{10^6\beta_j}$ for $j=0,1,\ldots$. All entries are positive.}\label{tab:signs}
\begin{tabular}{@{}lcll@{}}
\toprule
Case & $g$ & $[l,u]$ & $\floor{10^6\beta_j}$\\\midrule
$\cP_1$, $v>\frac18$ & $0$ & $[0,\frac14]$ &22460, 28211, 32672, 33325, 20246\\
 & $\frac2{15}$ & $[0,\frac7{60}]$ &10575, 10268, 8937, 6181, 1288\\
 & $T$ & $[\frac7{60},\frac14]$ &1288, 2772, 4792, 7454, 10861, 15102, 20246\\
\midrule
$\cP_1$, $v\le\frac18$ & $0$ & $[\frac1{16},\frac14]$ &155, 1439, 3516, 6078, 8172, 7937, 2307\\
 & $\frac2{15}$ & $[\frac1{16},\frac7{60}]$ &9404, 9456, 9436, 9318, 9076, 8674, 8072\\
 & $T$ & $[\frac7{60},\frac14]$ &8072, 6480, 4763, 3134, 1893, 1444, 2307\\
\midrule
$\cP_2$, branch (I) & $0$ & $[\frac1{48},\frac1{16}]$ &445, 1045, 1749, 2562, 3487, 4526, 5677\\
 & $\frac1{32}$ & $[0,\frac1{16}]$ &1519, 1652, 1868, 2170, 2555, 3014, 3526\\
 & $\frac2{15}$ & $[0,\frac1{16}]$ &8159, 8471, 8781, 9075, 9333, 9523, 9607\\
\midrule
$\cP_2$, branch (II) & $0$ & $[0,\frac1{12}]$ &9522, 33233, 55192, 73856\\
 & $\frac1{32}$ & $[0,\frac1{12}]$ &1302, 747, 976, 1836, 3102\\
 & $\frac2{15}$ & $[0,\frac1{12}]$ &5555, 5435, 5822, 6545, 7355\\
\bottomrule
\end{tabular}
\end{table}

\subsection{The Outcome of the Removal Procedure}

\begin{lemma}[Survival]\label{lem:survive}
\Cref{alg:remove} runs in polynomial time. It finishes the allocation by \cref{lem:short}, or it ends with proper Hall in the worker graph and
\begin{align}
 &w\le|\mathcal H|,\quad 2w+e\ge n,\quad w+rn\ge\floor{fn},\quad w+|C|+rn\le n,\label{eq:sv1}\\
 &W\le\min\{\tfrac23(1-\gamma),W_0\},\quad \gamma<\tfrac14,\quad r\le\tfrac17 .\label{eq:sv2}
\end{align}
Every candidate finds all chores of $R$ more expensive than $\theta$ and satisfies $P_i\le1-U_i$. If $w<\floor{fn}$, then $w=|\mathcal H|$, $r>0$ and $T+\ell<\frac13$.
\end{lemma}
\begin{proof}
\step{Idea.} \Cref{lem:overlap} bounds the number of soft chores plus the demand of a remaining candidate. So there are always at least as many candidates as the demands require. If the test in line~3 fails, some candidate has demand more than $\frac12$. This gives the other inequalities.

We show by induction that at every iteration in which the test fails, \eqref{eq:sv1}, \eqref{eq:sv2} and \eqref{eq:assume} hold. The bound $r\le\frac17$ is \cref{lem:reserve}, since reserves never return.

\step{Many candidates.} Initially $|\mathcal H|/n=y-r>0.746-\frac17$. Consider a removal at an iteration that satisfies \eqref{eq:assume}. Apply \eqref{eq:coarse} to a candidate omitted by the removed set, and count the old soft chores and the whole removed set. This gives $s<\frac49$ before the removal. Afterwards $\alpha\le s$. So $|\mathcal H|/n=y-r-\alpha>0.746-\frac17-\frac49>0.15$. All remaining candidates rejected the removed set, so its chores cost them more than $\theta$ by \eqref{eq:margin}. By \eqref{eq:n3} this implies $n+e\le2d$, so $e\le\frac n4$ and $\ell\le\frac14$.

\step{Demand is bounded by supply.} Let $h_*=|\mathcal H|/n=y-r-\alpha$. We claim that
\begin{equation}\label{eq:supply}
 \omega_i<h_*+\ell\quad\text{for all }i\in\mathcal H,\qquad h_*>\tfrac14 .
\end{equation}
Let $r>0$ and $\chi=|C\cap R_0|/n=\alpha+\gamma-\ell$. By \cref{lem:reserve}, $h_*+\ell=y-r-\chi+\gamma>W_0\ge\omega_i$. As $\ell\le\frac14$ and $W_0>\frac12$, also $h_*>\frac14$. Let $r=0$. Then $h_*>0.746-\frac49>\frac14$. Initially $\omega_i\le\frac23<y=h_*$. After a removal, \cref{lem:overlap} and $\alpha\le s$ give $\omega_i<y-s\le y-\alpha=h_*$.

By \eqref{eq:supply}, $\omega_i n<|\mathcal H|+e-e_0\le|\mathcal H|+e-1$. So $\ceil{\omega_i n}-e\le|\mathcal H|$ and $w\le|\mathcal H|$. Also $w'\ge\max\{1,\frac n4-e\}$, so \cref{lem:short} may be applied if the test succeeds.

\step{Consequences of a failed test.} Some candidate $i$ has $\omega_i n-e>w'$. If $w'=|\mathcal H|$, this contradicts \eqref{eq:supply}. So $w'=\floor{(n-e)/2}$. Since $w'+e\ge\frac{n+e-1}2\ge\frac n2(1+\ell)$, we get
\begin{equation}\label{eq:weakrow}
 \omega_i>\tfrac12+\tfrac\ell2,\qquad\text{that is,}\qquad \tau_i<\tfrac1{16}-\tfrac3{16}\ell .
\end{equation}
So $i$ is weak. By \eqref{eq:w}, $w\ge\ceil{\omega_i n}-e>w'$, hence $2w+e\ge n$.

We claim $y-\alpha\ge f$. This is clear initially, since $f\le0.504$. After a removal, if $y-\alpha<f$, then $s\ge\alpha>y-f$ and $Y(s)\le s+\frac12$. \Cref{lem:overlap} would give $\omega_i<\frac12$, a contradiction. So $|\mathcal H|+rn=(y-\alpha)n\ge fn$. By \eqref{eq:w}, $w\ge\min\{|\mathcal H|,\floor{fn}\}$, and thus $w+rn\ge\floor{fn}$. If $w<\floor{fn}$, then $w=|\mathcal H|$ and $r>0$. In this case $\frac T4\le\tau_i<\frac1{16}-\frac3{16}\ell$ gives $\ell<\frac43\delta$ and $T+\ell<\frac13-\frac T3\le\frac13$.

The hard chores cost $i$ more than $1-U_i$ by the removal rule. The proof of \eqref{eq:hard} for these chores needs only $R_0$, and hence \cref{lem:order} is available before checking $f$. So \eqref{eq:o3} with $g=\gamma$ gives $f\le\frac23(1-\gamma)$. This proves \eqref{eq:assume}, and \cref{sec:reject} gives \eqref{eq:sv2} and $P_j\le1-U_j$ for every candidate $j$.

\step{The size constraint.} We show $W+\alpha+\gamma+r<1$. If $r>0$, then $\chi+r<T$ by \cref{lem:reserve}, and
\[
 W+\alpha+\gamma+r=W+\chi+\ell+r<\tfrac23(1-T)+T+\tfrac14<1 .
\]
If $r=0$, let $i$ be a candidate of maximum demand. Then $\omega_i>\frac12$, $f\le0.504$ and $e\ge1$ give $W\le\omega_i+0.004$. Now \eqref{eq:coarse} with $s=\alpha$ gives $W+\alpha+\gamma<0.854(1-\gamma)+0.004+\gamma<1$.

Each removal enlarges $C$, so there are at most $m$ removals. Testing Hall's condition for each candidate's rejected chores and augmenting $\Phi$ both take polynomial time.
\end{proof}
\section{Proof of Theorem \ref{thm:add}, Part 3: Singletons and Pairs}\label{app:hard2}

This appendix completes the proofs of \cref{prop:hard,thm:add}. Suppose \cref{alg:remove} returns a worker graph. We choose $w$ workers and build their prefixes. Our remaining task is to decide which nonworkers get singletons and which get pairs.

\subsection{Overview}\label{sec:overview2}

\begin{figure}[t]
\centering
\begin{tikzpicture}[font=\footnotesize,x=.95cm,y=.8cm,
 ch/.style={circle,draw=costly,fill=costly!55,minimum size=4.5mm,inner sep=0},
 ag/.style={rectangle,draw=line,fill=cheap,minimum size=4.5mm,inner sep=0}]
\foreach \i/\x in {1/0,2/1,3/2,4/3}{\node[ch] (d\i) at (\x,2) {};}
\foreach \i/\x in {1/5,2/6,3/7}{\node[ch] (s\i) at (\x,2) {};}
\foreach \i/\x in {3/2,4/3}{\node[ag] (a\i) at (\x,0) {};}
\foreach \i/\x in {1/5,2/6,3/7}{\node[ag] (b\i) at (\x,0) {};}
\foreach \i/\x in {1/9,2/10,3/11}{\node[ag] (c\i) at (\x,0) {};}
\draw[thick,good] (d3)--(a3) (d4)--(a4) (s1)--(b1) (s2)--(b2) (s3)--(b3);
\draw[gray] (d1)--(a3) (d2)--(a3) (d2)--(a4) (d3)--(a4) (s1)--(b2) (s2)--(b3) (s3)--(c1) (s2)--(c2) (s3)--(c3);
\draw[costly,dashed,thick] (d4)--(b1);\node[costly,fill=white,inner sep=1pt] at (4.0,.55) {no edge};
\draw[decorate,decoration={brace,amplitude=4pt}] (-.35,2.45)--(3.35,2.45) node[midway,above=4pt] {$D$: reached from unmatched chores};
\draw[decorate,decoration={brace,amplitude=4pt}] (4.65,2.45)--(7.35,2.45) node[midway,above=4pt] {$S$: always coverable};
\draw[decorate,decoration={brace,mirror,amplitude=4pt}] (1.65,-.45)--(3.35,-.45) node[midway,below=4pt] {$\Phi(D)$};
\draw[decorate,decoration={brace,mirror,amplitude=4pt}] (4.65,-.45)--(7.35,-.45) node[midway,below=4pt] {$\Phi(S)$};
\draw[decorate,decoration={brace,mirror,amplitude=4pt}] (8.65,-.45)--(11.35,-.45) node[midway,below=4pt,align=center] {workers and reserves};
\node[left] at (-.5,2) {chores in $C$};\node[left] at (-.5,0) {agents of $H_0$};
\end{tikzpicture}
\caption{The auxiliary matching $\Phi$ (thick edges) splits $C$ into $D$ and $S$. The two leftmost chores are unmatched. Every auxiliary edge from $D$ ends in $\Phi(D)$.}\label{fig:decomp}
\end{figure}
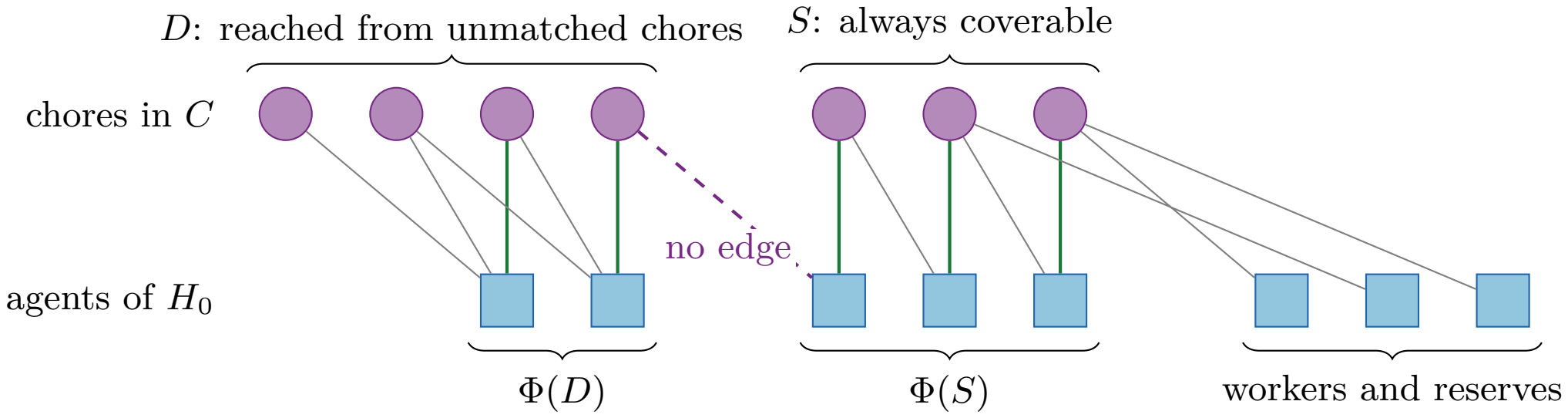

Let $a=|C|-|\Phi|=\gamma n$ be the number of unmatched chores in $C$. Some may have to be assigned alone. Let $D\subseteq C$ consist of all chores reached from the unmatched ones by alternating paths, including paths of length zero. Write $S=C\setminus D$ (\cref{fig:decomp}). We exclude $D$ from the last chores of workers and reserves. The matching $\Phi$ can cover all of $S$.

For each $b=0,1,\dots,a$, we run a \emph{trial} with $b$ singletons. The $b$ nonworkers designated to receive singletons are the \emph{nonchoosers}. The other nonworkers, the \emph{choosers}, each take a cheapest available chore in a fixed order. We size the prefixes so that exactly $n$ chores remain. Call them \emph{late}. We match choosers other than reserves to late partners. We must cover every chooser outside $H_0$ and every late chore of $S$.

\begin{figure}[t]
\centering
\begin{tikzpicture}[font=\footnotesize]
\begin{scope}[x=1.35cm,y=.78cm]
\node[font=\small\bfseries] at (2.55,2.75) {First choices in \cref{ex:trial}};
\foreach \x/\a in {1/5,2/6,3/7,4/8} {\node at (\x,2.05) {agent \a};}
\node at (0,1.2) {$b=0$}; \node at (0,.2) {$b=1$};
\foreach \x/\y in {1/1.2,2/1.2,3/1.2,1/.2,2/.2}
 {\node[draw=good,fill=good!8,minimum width=10mm] at (\x,\y) {unit};}
\node[draw=line,fill=line!8,minimum width=10mm] at (4,1.2) {ordinary};
\node[draw=costly,fill=costly!12,minimum width=10mm] at (3,.2) {$x$};
\node[gray] at (4,.2) {none};
\node at (2.3,-.75) {$f_0-\delta_0=1\ge0$,\qquad $f_1-\delta_1=0<1$};
\end{scope}
\begin{scope}[xshift=8.3cm,yshift=-.55cm,x=.72cm,y=.5cm]
\node[font=\small\bfseries] at (2.7,6.5) {The crossing (schematic)};
\draw[->] (0,0)--(5.9,0) node[right] {$b$};\draw[->] (0,0)--(0,5.7) node[above] {};
\foreach \b in {0,...,5}{\node[below] at (\b,-.05) {\b};}
\draw[gray,dashed] (0,0)--(5.4,5.4) node[right] {$b$};
\foreach \b/\v in {0/3,1/3,2/4,3/4}{\fill[good] (\b,\v) circle (2.4pt);}
\foreach \b/\v in {4/3,5/2}{\draw[costly,fill=white,thick] (\b,\v) circle (2.4pt);}
\draw[good,thick] (0,3)--(1,3)--(2,4)--(3,4);\draw[gray!70] (3,4)--(4,3)--(5,2);
\draw[->,thick] (4.35,1.3)--(3.15,3.75);\node[right] at (4.2,.9) {largest $b$ that works};
\node[good,left] at (-.1,3) {$f_b-\delta_b$};
\end{scope}
\end{tikzpicture}
\caption{Left: the two trials of \cref{ex:trial}. In trial $0$ the chore $x$ stays available as a partner. In trial $1$ agent $7$ already takes $x$ as her first choice. Right: the algorithm uses the last trial in which at least $b$ chores of $D$ can stay uncovered.}\label{fig:cross}
\end{figure}
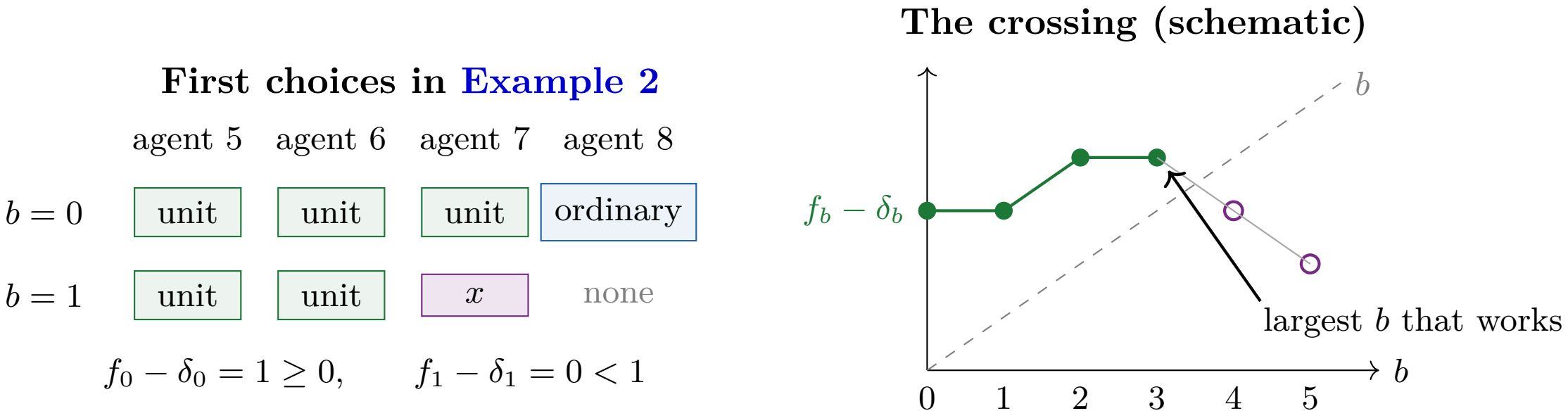

Let $f_b$ count the late chores in $D$. Let $\delta_b$ be the minimum number of these that a matching can cover subject to the two requirements above and the partner rules in \cref{sec:joint}. To obtain $b$ singletons, we need to leave exactly $b$ late chores of $D$ uncovered. A necessary condition is
\begin{equation}\label{eq:cross}
 f_b-\delta_b\ \ge\ b .
\end{equation}
In \cref{sec:hard} we wrote $z_b=f_b-\delta_b$. \Cref{alg:joint} takes the largest $b$ satisfying \eqref{eq:cross}. Why can we leave exactly $b$ chores uncovered? If this trial leaves too many, we transfer a matching from the next trial. The last trial uses $\Phi$ directly. See \cref{fig:cross} and Steps~4 and~5 of the proof of \cref{prop:hard}.

\begin{algorithm}[t]
\caption{Joint matching}\label{alg:joint}
\begin{algorithmic}[1]
\Require The restricted worker graph, $\Phi$, $D$, $S$, and the prefixes for the trials $b=0,\dots,a$ (\cref{lem:prefix}).
\Ensure An \EFone\ allocation in which every agent pays at most $1$.
\State \textbf{For} $b=0,\dots,a$: run the first choices of trial $b$. Compute $f_b$ and a matching of nonreserve choosers to late partners that covers all choosers outside $H_0$ and all late chores of $S$, and as few late chores of $D$ as possible. Let $\delta_b$ be this number.
\State Let $b$ be the largest index with $f_b-\delta_b\ge b$. Adjust the matching so that it covers exactly $f_b-b$ late chores of $D$.
\State Give the $b$ uncovered late chores of $D$ as singletons to the $b$ nonchoosers.
\State Greedily give each unmatched chooser, except for reserves, a late anchor that fits.
\State Match all remaining late chores to workers and reserves in the worker graph.
\end{algorithmic}
\end{algorithm}

\begin{example}\label{ex:trial}
We illustrate the trials in isolation, with $n=8$, $d=5$ and costs in units of $1/24$. Thus the cost limit in these units is $24$. There are eight \emph{ordinary} anchors, one special anchor $x$, and three \emph{units}. Their costs are $(10,15,1)$ for agents $1$ to $6$, $(3,2,1)$ for agent $7$, and $(2,4,1)$ for agent $8$. Take $H_0=\{1,\dots,6\}$, with agents $1$ to $4$ as workers and no reserves. Put $C=\{x\}$. Every agent of $H_0$ has $U_i=10$ in these units. Since $15+10>24$, $D=\{x\}$ and $a=1$. In trial $0$ all prefixes are empty and all three units are available. In trial $1$ one unit already lies in the prefix of worker $1$.

\Cref{fig:cross} (left) shows the first choices of agents $5$ to $8$. In trial $1$, agent $7$ takes $x$ first, so $f_1=0$. In trial $0$, both outsiders could take ordinary anchors as partners, giving $f_0=1$ and $\delta_0=0$. We need to leave exactly zero singletons. We pair agent $7$ with $x$, agent $8$ with a second ordinary anchor, and agents $5$ and $6$ with one ordinary anchor each. The four ordinary anchors that remain go to the workers. The agents pay $10,10,10,10,11,11,3,4$, and the allocation is \EFone.
\end{example}

\subsection{The Structure of the Chores Set Aside}\label{sec:decomp}

For $B\subseteq C$, write $\Phi(B)$ for the agents matched to chores of $B$. To find $D$, start from the $a$ unmatched chores. Follow auxiliary edges from chores to agents and edges of $\Phi$ from agents to chores. Every reached agent must be matched, since otherwise the path to her augments $\Phi$. Her partner is then reached as well. Thus all neighbors of $D$ belong to $\Phi(D)$, and
\begin{equation}\label{eq:Dprice}
 c_i(g)>1-U_i\qquad\text{for all $g\in D$ and all $i\in H_0$ that are unmatched or matched into $S$.}
\end{equation}

\begin{lemma}\label{lem:reach}
$W+\frac{|D|}n\le\frac34$.
\end{lemma}
\begin{proof}
Let $g=|D|/n$, and let $i$ be a candidate of maximum demand. By \eqref{eq:Dprice} all chores of $D$ cost $i$ more than $1-U_i$. By \eqref{eq:hard}, $g\le\frac14$ and $\omega_i\le\frac23(1-g)$. By \eqref{eq:weakrow}, $\tau_i<\frac1{16}$, so \eqref{eq:o3} gives $f\le\frac23(1-g)$. Now \eqref{eq:w} and $e\ge1$ give $W\le\frac23(1-g)$, and $\frac23(1-g)+g\le\frac34$.
\end{proof}

\subsection{Selecting Exactly \texorpdfstring{$w$}{w} Workers}\label{sec:restrict}

Fewer candidates mean fewer edges, so we must delete candidates with care. As in \cref{sec:setup}, a set of chores in the worker graph is \emph{proper} if it omits a candidate, and neighbors among reserves count. We first bound the number of rejected chores. Recall that $C$ contains $\alpha n$ soft and $\gamma n$ hard chores.

\begin{lemma}[Rejection counts]\label{lem:rejcount}
Let $w\ge\floor{\frac n2}$ and $\hat W=\max\{W,\frac12\}$. Let $\mu n$ be the maximum number of chores of $M\setminus C$ that a candidate rejects.
\begin{enumerate}[label=\textup{(\alph*)}]
\item We have $3\mu<2W$. If $2\mu>W$, then even
\begin{equation}\label{eq:mu}
 W-\mu\ >\ \tfrac{1-\gamma}3-\tfrac{\hat W}6+\tfrac{2\alpha}3\ \ge\ \tfrac{2(1-\gamma)}9+\tfrac{2\alpha}3\ \ge\ \tfrac W3+\tfrac{2\alpha}3 .
\end{equation}
\item A candidate who rejects at least $w+1-\frac n4$ of these chores is strong.
\end{enumerate}
\end{lemma}
\begin{proof}
We have $\hat W\le\frac23(1-\gamma)$, since $\frac12\le f\le\frac23(1-\gamma)$, and $\hat W-W\le\frac1{2n}$.

\step{A lower bound on the excess.} Let $i$ be a candidate who rejects $\xi n$ chores of $M\setminus C$. If $P_i=U_i$, then \eqref{eq:n3} gives $\xi n\le\frac n4-1\le\frac w2$. Let $P_i>U_i$. Put $\tau=\tau_i$, $u=U_i-\theta$ and $\rho=\frac58-P_i$, and let $\lambda$ be as in \eqref{eq:margin}. Then $\lambda\le\rho<\frac14-u$. The $\xi n$ chores have excess more than $\rho$, the soft chores at least $\lambda$, and the hard chores more than $\frac14-u\ge\frac18$. As in the proof of \eqref{eq:soft}, $(\alpha+\xi)\lambda\le\tau-\frac\gamma8\le\frac23(1-\gamma)\lambda$, and so $\alpha+\xi+2\gamma<1$. So at least $\gamma n$ further chores have excess at least $u$, and
\begin{equation}\label{eq:rmtau}
 \tau\ge\tfrac\gamma4+\alpha\lambda+\xi\rho .
\end{equation}
Insert this into \eqref{eq:P}, written as $W\rho=W(\frac58-2X_i)+(X_i-\frac14)-X_i\gamma+\tau+(\theta-X_i)\frac en$. We obtain
\begin{equation}\label{eq:rm}
\begin{aligned}
 (W-\xi)\rho&\ge(X_i-\tfrac14)(1-\gamma)-W(2X_i-\tfrac58)+(\theta-X_i)\tfrac en+\alpha\lambda\\
 &\ge\tfrac{1-\gamma}{12}-\tfrac{\hat W}{24}+\alpha\lambda\ \ge\ \tfrac{1-\gamma}{18}+\alpha\lambda .
\end{aligned}
\end{equation}
For the second line, replace $W$ by $\hat W$. If $X_i\ge\frac5{16}$ this only decreases the expression. If $X_i<\frac5{16}$ it increases it by at most $\frac1n(\frac5{16}-X_i)\le(\theta-X_i)\frac en$. Then the coefficient $1-\gamma-2\hat W$ of $X_i$ is at most $0$, and we use $X_i\le\frac13$. The last step uses $\hat W\le\frac23(1-\gamma)$.

\step{Part (a).} If $2\mu\le W$, the claim is clear. Let $2\mu>W$ and let $i$ attain $\xi=\mu$. Then $P_i>U_i$, and $\tau-\frac\gamma4\ge\mu\rho>(W-\mu)\rho\ge\frac{1-\gamma}{18}$. So $\lambda>\frac1{12}+\frac1{12}=\frac16$. With $0<\rho<\frac14$, the second line of \eqref{eq:rm} gives the first inequality in \eqref{eq:mu}. The others follow from $\hat W\le\frac23(1-\gamma)$. In particular $3\mu<2W$.

\step{Part (b).} Here $\xi>\hat W-\frac14\ge\frac14$, so $P_i>U_i$, and $0<W-\xi<\frac14$. By \eqref{eq:rmtau} and \eqref{eq:rm},
\[
 \tau\ \ge\ \tfrac\gamma4+\xi\rho\ \ge\ \tfrac\gamma4+4\left(\hat W-\tfrac14\right)\left(\tfrac{1-\gamma}{12}-\tfrac{\hat W}{24}\right).
\]
For $\frac12\le\hat W\le\frac23$ and $0\le\gamma\le\frac14$ the right side increases in both variables. At $(\hat W,\gamma)=(\frac12,0)$ it equals $\frac1{16}$.
\end{proof}

\begin{lemma}[Restriction]\label{lem:restrict}
In polynomial time we can choose a set $\mathcal W\subseteq\mathcal H$ of exactly $w$ workers and keep all reserves, such that proper Hall still holds in the worker graph and $w+|C|+rn\le n$. During the process only chores of $R_0\setminus C$ are added to $C$, each together with a matching edge to a deleted candidate. The set $R$, the bounds $P_i$, the number $a$ and the set $D$ do not change. The extended matching $\Phi$ is maximum and avoids $\mathcal W$ and the reserves.
\end{lemma}

While more than $w$ candidates remain, compute the inclusion-maximal tight sets and apply one of the following rules.
\begin{itemize}
\item \emph{One-side rule.} If there is at most one maximal tight set, delete a candidate outside its neighborhood, taking the neighborhood to be empty if there is no tight set. Prefer strong candidates.
\item \emph{Two-side rule.} If there are two maximal tight sets $S_1,S_2$, match each of them perfectly to its neighborhood. Call a candidate \emph{exclusive} to side $j$ if she is adjacent to $S_j$ but not to the other set. Find an exclusive candidate $i$ who is matched on her side to an anchor $g\in R_0\setminus C$. Delete $i$, move $g$ to $C$, and add $\{g,i\}$ to $\Phi$.
\end{itemize}

\begin{proof}
\step{Idea.} Deleting a candidate is harmful only if she is adjacent to a tight set. Every candidate rejects few chores, so there are at most two maximal tight sets. If there is at most one, we delete a candidate outside its neighborhood. If there are two, we delete a candidate together with the chore that she is matched to. Then both sets stay tight. The steps below check that the resulting numbers still fit.

If $|\mathcal H|=w$, nothing has to be done. Otherwise $w\ge\floor{fn}\ge\floor{\frac n2}$ by \cref{lem:survive}. Let $C_0$ be the set $C$ at the beginning, and let $\alpha$, $\gamma$ and $\mu$ refer to $C_0$ and the initial worker graph, as in \cref{lem:rejcount}. Put $\hat W=\max\{W,\frac12\}$.

\step{Step 1: the one-side rule.} Let $\hat h$ be the current number of candidates, and let $\hat h>w$. A tight set omits a candidate, who rejects all of it. So it has at most $\mu n$ chores and at most $\mu n$ neighbors. If the union of two tight sets is proper, it is tight by submodularity. So two distinct maximal tight sets omit disjoint groups of candidates. Each group has at least $\hat h-\mu n>\hat h/3$ members, and there are at most two maximal tight sets. If there is at most one, some candidate lies outside its neighborhood. Deleting her preserves proper Hall, as in \cref{lem:match}(d). If this rule ever deletes a weak candidate, at most $\mu n$ strong candidates remain. Indeed, any remaining strong candidate must be adjacent to a maximal tight set.

\step{Step 2: the two-side rule is correct.} Let $S_1,S_2$ be the maximal tight sets. Their union is not proper, so their neighborhoods cover all candidates. In particular $2\mu n\ge\hat h>w$, and \eqref{eq:mu} applies. Suppose the rule deletes $i$ and moves $g\in S_j$. The edge $\{g,i\}$ is allowed in $\Phi$ since $P_i\ge U_i$. The new matching is maximum, since one chore and one edge were added. A tight set adjacent to $i$ is contained in $S_j$, because the other maximal tight set omits $i$. The chosen matching maps it onto its neighborhood, so it contains $g$. Hence no tight set of remaining chores loses a neighbor, and proper Hall persists.

The other side does not contain $g$, since $i$ is exclusive. The set $S_j\setminus\{g\}$ has neighborhood $\Gamma(S_j)\setminus\{i\}$. Together the two neighborhoods still cover all $\hat h-1$ candidates. Each has size at most $\mu n<w\le\hat h-1$, so both sides are nonempty, proper and tight. If more deletions are needed, extend the sides to maximal tight sets. No proper set contains both, so they stay different, and we keep their names. A remaining agent or reserve who was adjacent to a side stays adjacent to it. For the side that lost $g$ this holds because her matching edge remains. So no candidate becomes exclusive later, and all further deletions use the two-side rule.

Let $p_jn$ be the number of deletions on side $j$, and $p=p_1+p_2$. A candidate who is now exclusive to the other side rejected $S_j$ and all chores removed from side $j$. So
\begin{equation}\label{eq:side}
 \tfrac{|S_j|}n+p_j\le\mu\qquad(j=1,2).
\end{equation}

\step{Step 3: the size constraint.} Under the one-side rule $|C|$ is unchanged. Under the two-side rule let $r_1n$ be the number of reserves adjacent to at least one side, and $r_2=r-r_1$. The neighborhoods cover at least $w$ candidates and $r_1n$ reserves. By \eqref{eq:side}, $W+r_1+p\le2\mu$. With \eqref{eq:mu},
\begin{equation}\label{eq:Dstar}
 W+\alpha+\gamma+p+r_1\ \le\ 2\mu+\alpha+\gamma\ <\ \tfrac89(1-\gamma)+\gamma\ \le\ 1 .
\end{equation}
If $r_2=0$ this proves $w+|C|+rn\le n$. Let $r_2>0$. The $r_2n$ reserves who are adjacent to neither side find three disjoint sets of original anchors more expensive than $\frac58$: the set $C_0\cap R_0$, the $pn$ anchors moved by the two-side rule, and the original anchors on the larger side. The second claim holds since adjacency to a side is permanent. The larger side has at least $\frac{W+r_1}2n$ chores. At most $\frac n4-e$ of them are in $K$, by \eqref{eq:n3} for an omitted candidate, who finds them and all of $R$ more expensive than $\theta$. As $|C_0\cap R_0|=(\alpha+\gamma)n-(e-e_0)$, the three sets have more than $\left(\alpha+\gamma+p+\frac{W+r_1}2-\frac14\right)n$ chores. Let $\sigma$ be the left side of \eqref{eq:Dstar}. \Cref{lem:reserve} gives
\begin{equation}\label{eq:r2}
 r_2\le\tfrac89\left(T+\tfrac14+\tfrac{W+r_1}2-\sigma\right)\le\tfrac89(1-\sigma).
\end{equation}
So $\sigma+r_2\le1$, as required.

\step{Step 4: a suitable pair exists.} Suppose $\hat h>w$, there are two maximal tight sets, and no exclusive candidate is matched to an anchor of $R_0\setminus C$. Then all exclusive candidates are matched to chores of $K$, and on each side there are at most $\frac n4-e$ of them. So each side is adjacent to at least $\hat h-\frac n4+e\ge w+1-\frac n4$ candidates and has at least as many chores. An exclusive candidate rejects the whole other side, so she is strong by \cref{lem:rejcount}(b). There are at least $2(\hat h-\mu n)>\mu n$ exclusive candidates. By Step~1, the one-side rule has never deleted a weak candidate.

Initially there were $(y-\alpha-r)n$ candidates, and fewer than $\frac n2$ of them were strong. The two-side rule deleted at most $pn$ weak ones. So at least $(y-\alpha-r-\frac12-p)n$ weak candidates remain. They are not exclusive, so they are adjacent to both sides. Counting neighbors on both sides gives
\[
 W+r_1+\left(y-\alpha-r-\tfrac12-p\right)\le\tfrac{|S_1|+|S_2|}n\le2\mu-p ,
\]
so $y-\frac12\le2\mu-W+\alpha+r_2$. If $r_2=0$, \eqref{eq:mu} bounds the right side by $\frac W3\le\frac29$. If $r_2>0$, \eqref{eq:mu} and \eqref{eq:r2} bound it by
\[
 W-\tfrac23(1-\gamma)+\tfrac{\hat W}3+\tfrac89\left(T+\tfrac14-\gamma-\tfrac W2\right)
 \le\tfrac89\hat W+\tfrac89T-\tfrac49\le\tfrac4{27}+\tfrac8{27}T\le\tfrac29 ,
\]
since $\hat W\le\frac23(1-T)$. Both contradict $y>0.746$.

\step{Step 5: the set $D$ and the running time.} A deleted candidate $i$ is not adjacent to $D$ in the auxiliary graph, by \eqref{eq:Dprice}. So no alternating path from an unmatched chore reaches the new edge $\{g,i\}$, and $D$ does not change. To find all maximal tight sets, apply the last paragraph of the proof of \cref{lem:match} to each candidate, counting reserves as possible neighbors. Discard empty sets and proper subsets of other sets found. Every step deletes a candidate.
\end{proof}

\subsection{Prefixes for All Trials}\label{sec:prefixes}

The trials of \cref{alg:joint} need prefixes that leave different numbers of chores unassigned. We obtain all of them in one run.

For $b=0,\dots,a$ let $t_b=n-w-e-b$. Since $W+\gamma<\frac34$ by \cref{sec:reject}, $t_b>\frac n4-e\ge0$. If $|K|<t_0$, pad $K$ with zero-cost chores to size $t_0$. They are accepted by all workers and do not affect the bounds below. Start with empty prefixes. Repeatedly let every worker point to a cheapest worker prefix, rotate a cycle, and let one worker on it add her cheapest remaining chore of $K$. Whenever exactly $t_b$ chores of $K$ remain, including at initialization, record the prefixes and the set $K_b$ of remaining chores. Stop at $t_a$. So $K\supseteq K_0\supset K_1\supset\dots\supset K_a$ and $|K_b|=t_b$.

\begin{lemma}[Prefix bounds]\label{lem:prefix}
Fix a worker $i$ and a moment at which at least $t_a$ chores of $K$ remain. In the costs of $i$, let $\bar b$ be the minimum cost of a worker prefix, $\bar x$ the minimum cost of a remaining chore of $K$, and $\varrho_i$ the cost of her own prefix. Then
\[
 \bar b\le\theta,\qquad \bar x\le X_i\le\tfrac13,\qquad \varrho_i\le\min\{\bar b+\bar x,\,P_i\}.
\]
\end{lemma}
\begin{proof}
\step{The bound on $\bar x$.} First, $\bar x\le X_0$. By \eqref{eq:n2} at most $2d-n-e\le\frac n4-e<t_a$ chores of $K$ cost more than $\frac13$, since all $n+e$ anchors do. If $X_0=\frac5{16}$, then $W+\gamma\le\frac58$ and $t_a\ge\frac38n-e>\frac32(\frac n4-e)$. Each anchor contributes $3$ to the third sum in \eqref{eq:n2}, so at most $\frac32(2d-n-e)$ chores of $K$ cost more than $\frac5{16}$. Again some remaining chore costs at most $X_0$.

Let $\bar x\ge\frac14$. All remaining chores and all $e-e_0$ chores of $C\setminus R_0$ cost at least $\bar x$. They lie outside $R_0$, and none is padding. There are at least $(1-W-\gamma)n-e_0$ of them. \Cref{lem:excess}(c) gives
\[
 (1-W-\gamma)\left(\bar x-\tfrac14+v_i\right)+\tfrac{e_0}n\left(\theta-\bar x+\tfrac14-v_i\right)\le\tfrac{v_i}2 .
\]
The second term is nonnegative, since $\bar x\le\frac13<\theta$ and $v_i\le\frac14$. This is $\bar x\le X_i$.

\step{The bound on $\bar b$.} By \eqref{eq:demand} and \eqref{eq:w}, $\trunc{i}{\theta}{K}\le w\theta$. If every prefix cost more than $\theta$, each would have truncated cost at least $\theta$, with equality only if it contains a chore of cost strictly above $\theta$. By \eqref{eq:n3} there are at most $2d-n-e\le\frac n4-e<w$ such chores in $K$, a contradiction.

\step{The bound on $\varrho_i$.} Consider a pick. Just before it, the prefixes have truncated cost at least $w\bar b$, and at least $n-w-e-\gamma n$ chores remain, of truncated cost at least $\bar x$ each. Since $2w+e+\gamma n\ge n$, \eqref{eq:demand} gives
\begin{align*}
 w(\bar b+\bar x)&\le\tfrac n4-\theta e-n\tau_i+(2w+e+\gamma n-n)X_i\\
 &=2X_iw-(X_i-\tfrac14)n+X_i\gamma n-n\tau_i-(\theta-X_i)e\ \le\ wP_i .
\end{align*}
If $i$ picks, her new prefix costs $\bar b+\bar x$. Otherwise her own cost does not increase. Since $\bar b$ and $\bar x$ never decrease, the bound follows by induction.
\end{proof}

\subsection{Joint Matching}\label{sec:joint}

We now prove that \cref{alg:joint} works. Let $o=n-|H_0|$ be the number of \emph{outsiders}, and let $Y=n-w$ be the number of nonworkers. Here and below, \emph{reserves} means the agents of $Z$ still unmatched by $\Phi$. The \emph{initial reserves} also include those subsequently matched by $\Phi$.

\paragraph{First choices.} Use the same order of nonworkers in every trial, with fixed tie-breaking within each group.
\begin{enumerate}[label=(\arabic*)]
\item initial reserves matched into $D$ by $\Phi$,
\item all other initial reserves,
\item all other agents matched by $\Phi$,
\item the remaining nonworkers in $H_0$,
\item the outsiders.
\end{enumerate}
In trial $b$ the first $Y-b$ nonworkers are the \emph{choosers}. One after another they take a cheapest available chore of $R\cup K_b$. Initially $n+e+t_b=n+Y-b$ chores are available, and after the first choices exactly $n$ \emph{late} chores remain. The last $b$ nonworkers are \emph{nonchoosers}.

\paragraph{Partners.} In line~1 of \cref{alg:joint} we match choosers, except the reserves, to late chores. A chore may be a partner only if it fits with the first choice at total cost at most $1$. It must be an anchor, unless the chooser is an outsider whose first choice is an anchor. So every pair contains an anchor. A \emph{feasible} matching covers all outsiders among the choosers and all late chores of $S$. Recall that $f_b$ is the number of late chores in $D$, and $\delta_b$ is the minimum number of them covered by a feasible matching.

\begin{proof}[Proof of \cref{prop:hard}]
\step{Idea.} By \cref{lem:survive,lem:restrict} we have $w$ workers with proper Hall in the worker graph. We verify each line of \cref{alg:joint}. Steps~1 and~2 show that first choices are cheap and that most late chores are anchors. Steps~3 to~5 find a suitable trial and its matching. This is the crossing argument. Steps~6 to~8 assign the other late chores and verify \EFone.

\step{Step 1: first choices are cheap.} Every chooser sees more than $n$ chores, so by \eqref{eq:n2} she pays at most $\frac12$. The first three groups have $|\Phi|+rn=|C|-a+rn\le Y-a$ members by \cref{lem:restrict}. So they choose in every trial. We claim that each of them pays at most $U_i$. For group (3) this is the definition of $U_i$.

For groups (1) and (2) we have $U_i=\theta$. Group (1) has at most $|D|-a$ members, since $a$ chores of $D$ are unmatched. The last of them sees at least $n+Y-|D|+1$ chores. By \cref{lem:reach} this is more than $n+\frac n4\ge N_i(\theta)$. So some available chore costs at most $\theta$. An agent of group (2) finds all chores of $D$ more expensive than $1-\theta$, by \eqref{eq:Dprice}. So $N_i(\theta)\le\frac54n-|D|$ by \eqref{eq:n3}. By \cref{lem:reserve} there are at most $\frac23Tn$ initial reserves. The last agent of the group sees at least $n+Y-b-\frac23Tn+1$ chores. This exceeds $\frac54n-|D|$, because $b\le|D|$ and $W+\frac23T\le\frac23$.

In particular, no agent in $Z\cup\Phi(S)$ chooses from $D$ first. For each such agent, \eqref{eq:Dprice} gives $c_i(g)>1-U_i\ge U_i$ for all $g\in D$.

\step{Step 2: few nonanchors are involved.} Let $L$ be the number of late chores in $K_b$, and let $z$ be the number of outsiders whose first choice is in $K_b$. Then
\begin{equation}\label{eq:late}
 L+z\ \le\ \max\{\tfrac n4,o\}-e_0 .
\end{equation}
Suppose some agent of $H_0$ chooses a chore of $R_0$. The $L+z$ chores were available at her turn, since the outsiders choose last. So they cost her more than $\theta$, like the $n+e_0$ chores of $R_0$. By \eqref{eq:n3}, $L+z\le2d-n-e_0$. If no agent of $H_0$ chooses from $R_0$, then at most $|R\setminus R_0|=e-e_0$ of them choose an anchor. At least $Y-b-o$ agents of $H_0$ choose, so at least $Y-b-o-(e-e_0)$ of them choose from $K_b$. Subtract this from $|K_b|=Y-e-b$.

Also note $o<0.254\,n$ and $n-d\ge\frac38n>\max\{\frac n4,o\}$.

\step{Step 3: feasible matchings.} An outsider pays at most $\frac12$ for her first choice, so all but at most $d$ of the late chores fit. First serve the $z$ outsiders who need an anchor. At least $n-L-d\ge z$ late anchors fit for each of them. Then serve the other outsiders among the choosers. At least $n-d>o$ late chores fit for each. So the outsiders can be covered. On the other hand, $\Phi$ covers all late chores of $S$, since their matched agents paid at most $U_i$.

We use two facts about bipartite matchings.
\begin{itemize}
\item \emph{Combination.} If one matching covers a set $X$ on the left and another one covers a set $X'$ on the right, some matching covers both. Keep the common edges. For each component of the symmetric difference, choose one of the two matchings. On a path with both endpoints on the left keep the first one, and on a path with both endpoints on the right keep the second one. On a path with endpoints on different sides one of the two matchings covers all its vertices. On a cycle both do.
\item \emph{Interval property.} Fix a set $D'$ on the right. Among all feasible matchings, the numbers of covered vertices in $D'$ form an interval of integers. Consider two feasible matchings. Every mandatory vertex is covered by both, so none is an endpoint of a path in their symmetric difference. Switching one component at a time keeps the matching feasible and changes the number by at most one.
\end{itemize}
So feasible matchings exist. To compute $\delta_b$, use the unit-capacity matching network. Require one unit at each mandatory vertex and charge one unit per covered late chore of $D$. A return arc from sink to source allows the size to vary. A minimum-cost integral circulation gives the desired matching.

\step{Step 4: the crossing.} Trial $0$ satisfies \eqref{eq:cross}. Let $b$ be the largest index with $f_b-\delta_b\ge b$. By the interval property it suffices to find a feasible matching that covers at least $f_b-b$ late chores of $D$.

If $b=a$, restrict $\Phi$ to the late chores. It covers all late chores of $S$ and at least $f_b-a$ of $D$. Combine it with a matching that covers the outside choosers. This settles $b=a$.

If $\delta_b=f_b-b$, there is nothing to show. So let $b<a$ and $\delta_b<f_b-b$. By the choice of $b$,
\begin{equation}\label{eq:next}
 f_{b+1}-\delta_{b+1}\le b .
\end{equation}
Consider a feasible matching $\Psi$ of trial $b+1$ that covers only $\delta_{b+1}$ late chores of $D$. Remove all edges between agents of $H_0$ and chores outside $S$. This keeps the matching feasible, so by minimality no removed edge meets $D$. We claim that \emph{every chore of $D$ covered by $\Psi$ is matched to an outsider whose first choice is not an anchor}.

Suppose an outsider $i$ with an anchor as first choice is matched into $D$. Then all $b+1$ nonchoosers of trial $b+1$ are outsiders as well, so $o\ge b+2$. At least $n-d-(o-b-2)>b+2$ of the late chores that fit for $i$ are not used by other outsiders. At most $b$ of them are uncovered chores of $D$, by \eqref{eq:next}. The covered chores of $D$ are all used by outsiders, and only one of them is used by $i$. So $i$ can switch to a chore outside $D$ that no outsider uses. If an agent of $H_0$ uses it, we remove that edge, and the chore stays covered. The new matching is feasible and covers fewer chores of $D$, a contradiction.

\step{Step 5: transfer to trial $b$.} Compare the first choices of trials $b$ and $b+1$. Trial $b$ has one more available chore, and one more chooser at the end. By fixed tie-breaking, at each common turn the chooser either makes the same choice as in trial $b+1$ or takes the extra chore. In the second case her old choice becomes the extra chore. So she pays at most as much as in trial $b+1$. After the additional chooser has moved, the two sets of late chores differ in at most one chore each way.

Keep the edges of $\Psi$ into $D$ whose chores are still late. They still fit. If a chore $g\in D$ is late in trial $b$ but not in trial $b+1$, it was the first choice of some agent $i$ in trial $b+1$, because the initial extra chore is in $K$. Match $g$ to $i$. Both of her chores cost at most $\frac12$. She was not matched into $D$ by $\Psi$, since her first choice was the anchor $g$. By Step~1, $i\notin Z\cup\Phi(S)$. Finally add the edges of $\Phi$ on all late chores of $S$. Their agents belong to $H_0$, while all kept edges of $\Psi$ use outsiders.

Suppose $\iota$ late chores of $D$ disappeared and $\iota'$ appeared. The new matching covers all late chores of $S$ and at least
\[
 \delta_{b+1}-\iota+\iota'\ \ge\ f_{b+1}-b-\iota+\iota'=f_b-b
\]
late chores of $D$. Combine it with a matching that covers the outsiders of trial $b$. This completes line~2 of the algorithm.

\step{Step 6: lines 3 and 4.} The $b$ uncovered late chores of $D$ become singletons of the nonchoosers. Every unmatched chooser who is not a reserve now belongs to $H_0$. Fix such a chooser $i$, and let $p$ be the cost of her first choice. If $p\le\theta$, at most $N_i(\frac58)\le2d-n-e_0$ anchors do not fit. If $p>\theta$, at least $n+1$ chores cost her at least $p$, and at most $2d-n-1$ chores cost more than $1-p$. In both cases this is less than $\frac n4$. Before her turn at least $w+rn+1$ late chores are unassigned, and at least $w+rn-L+1$ of them are anchors. Since $fn=\max\{n/2,n/4+o\}$, \eqref{eq:sv1} and \eqref{eq:late} give
\begin{equation}\label{eq:manyanchors}
 w+rn-L\ \ge\ \floor{\max\{\tfrac n2,\tfrac n4+o\}}-\max\{\tfrac n4,o\}+e_0\ >\ \tfrac n4 .
\end{equation}
So the greedy step succeeds.

\step{Step 7: line 5.} There remain $w+rn$ late chores for the $w$ workers and $rn$ reserves. None of them is in $C$. By \cref{lem:prefix}, $\varrho_i\le P_i$ for each worker $i$, so every edge of the worker graph fits. By \cref{lem:restrict}, Hall's inequality holds for every set that omits a worker. Consider a set $S'$ that reaches all workers. We may assume $|S'|>w$. It contains at least $w-L+1$ chores of $R_0\setminus C$. We show that every reserve accepts one of them. So $S'$ reaches everybody.

If $w\ge\floor{fn}$, then $w-L>\frac n4$ as in \eqref{eq:manyanchors}, and a reserve rejects at most $2d-n-e_0<\frac n4$ chores of $R_0$. If $w<\floor{fn}$, let $\chi=|C\cap R_0|/n$ for the set $C$ of \cref{lem:survive}. In this case no candidate was deleted. A reserve has $\tau_i<\frac T4$. The $\chi n$ chores of $C\cap R_0$ and every rejected chore of $R_0\setminus C$ each have excess greater than $\frac14$ for her. Hence she rejects fewer than $(T-\chi)n$ chores of $R_0\setminus C$. By \cref{lem:survive}, $w=|\mathcal H|\ge(y-r-\chi-\ell)n$ and $T+\ell<\frac13$. Hence
\[
 W-\tfrac Ln\ \ge\ y-r-\chi-\ell-0.254\ >\ 0.349-\ell-\chi\ >\ T-\chi .
\]
So the matching exists. A reserve paid at most $\theta$ for her first choice and accepts chores of cost at most $\frac58$. So she pays at most $1$.

\step{Step 8: \EFone.} A chooser removes her partner or last chore and keeps her first choice. Every bundle contains a late chore, which was available at her turn. So every bundle costs her at least as much as her first choice. A singleton owner removes her only chore. A worker $i$ removes her last chore and pays $\varrho_i\le\min\{\bar b+\bar x,P_i\}$. We compare with the possible bundles.
\begin{itemize}
\item Another worker's bundle costs at least $\bar b+\bar x$, since its last chore is in $K_b$ or is an anchor, and anchors cost more than $\theta>\bar x$.
\item A singleton is in $D$ and costs more than $1-U_i\ge P_i$ by \eqref{eq:Dprice}.
\item A pair of two anchors costs more than $2\theta>\frac58\ge P_i$.
\item A pair of an anchor and a nonanchor costs at least $\theta+\bar x\ge\bar b+\bar x$.
\end{itemize}
Every pair contains an anchor, so the list is complete. Removing the zero-cost padding preserves \EFone. If the removed witness was a padding chore, the agent had no envy to begin with. We run at most $a+1\le n+1$ trials. All steps take polynomial time.
\end{proof}

\subsection{Proof of \texorpdfstring{\cref{thm:add}}{Theorem 1}}

\begin{proof}[Proof of \cref{thm:add}]
If some agent has zero total cost, give her all chores. If $m\le n$, give each agent at most one chore. Otherwise normalize by \cref{lem:scale,lem:scale2} and run \cref{alg:grow}. A successful run gives the desired allocation by \cref{lem:grow}. If the run stalls in case \textup{(i)}, apply \cref{lem:short} with $R=R_0$ and $w=w_0$, using the bounds on $w_0$ in \cref{lem:stall}. In case \textup{(ii)}, apply \cref{prop:hard}. Rescaling preserves \EFone, and each agent $i$ pays at most $\lambda_i\le\ms{i}{d}$ in the original costs. The algorithm uses polynomially many graph searches, matchings and flows on rational data of polynomial bit length.
\end{proof}

\section{Omitted Proofs for Bivalued Costs}\label{app:biv}

We use the notation of \cref{sec:biv}, with $d=\floor{4n/5}$ and $K=\ceil{m/n}$. An agent $i$ \emph{respects her share} if her cost is at most $\mu_i=\ms{i}{d}$. For later use, let $x=n-d$. Then
\[
 d\le4x \quad\text{and}\quad n\le5x.
\]

\subsection{Normalization and Shares}\label{app:perturb}

If $c_i(M)=0$ for some $i$, give her all chores. This allocation is \EFX\ and respects every share. Otherwise, for each agent with costs $0$ and $b_i>0$, replace $0$ by $b_i/(m+1)$. Every bundle cost increases by less than $b_i$. The same holds for each share, as witnessed by an optimal partition for the original costs. Originally, any violation of a share constraint or of a comparison after a fixed deletion had a gap of at least $b_i$. It therefore persists. Thus, any allocation satisfying our guarantees after the perturbation also satisfies them beforehand.

Scale each agent's low cost to $1$ and denote her high cost by $p_i>1$. If her costs are constant, call every chore low and set $p_i=2$.

To compute $\ms{i}{d}$, let $D(j,h,\ell)$ be the minimum possible maximum cost of a $j$-partition of $h$ high and $\ell$ low chores. Set $D(1,h,\ell)=hp_i+\ell$. For $j>1$, enumerating the contents of the last part gives
\[
 D(j,h,\ell)=\min_{\substack{0\le r\le h\\0\le s\le\ell}}
 \max\{rp_i+s,D(j-1,h-r,\ell-s)\}.
\]
The $O(dm^2)$ entries take $O(dm^4)$ arithmetic operations. The minimizing choices recover an optimal partition. All costs are of the form $rp_i+s$ with $0\le r,s\le m$, so they have polynomial bit length.

\subsection{High Counts and Short Pairs}\label{app:quota}

\begin{proof}[Proof of \cref{lem:quota}]
Write $p=p_i$, $q=q_i$, $H=H_i$. If $q=K$, then $H\le m\le nK$. Let $q<K$. By maximality of $q$, every part of an optimal $d$-partition costs less than
\[
 \beta=K+(q+1)(p-1).
\]
If $K\ge5$, then $m\ge n(K-1)+1>\frac45nK\ge dK$. If $H\ge(q+1)d$, the total cost would be $m+(p-1)H>dK+(p-1)(q+1)d=d\beta$, a contradiction. For $q\ge4$ we have $K\ge5$ and $(q+1)d\le\frac45(q+1)n\le nq$.

For $K\in\{3,4\}$, a part with $j$ high chores has fewer than $\beta-jp$ low ones. \Cref{tab:quota} gives the resulting bounds. Under $H\ge(q+1)d$, each upper bound on $m$ contradicts $m>2n\ge\frac52d$ for $K=3$ or $m>3n\ge\frac{15}4d$ for $K=4$.

It remains to justify the direct bounds when $p<2$ and $q=0$. If $K=3$, a part has at most three chores, and a part of three chores has no high one. At most $3d-m$ parts have fewer than three chores. So $H\le2(3d-m)<d$, since $5d\le4n<2m$. If $K=4$, a part has at most four chores, and a part of four chores has no high one. So $H\le3(4d-m)<d$, since $11d<9n<3m$.
\end{proof}

\begin{table}[t]
\centering\small
\caption{Bounds for $K\in\{3,4\}$ and $q=q_i<K$. An entry $j{:}\,\ell$ allows at most $\ell$ low chores in a part with $j$ high chores. The final column gives a contradiction under $H\ge(q+1)d$ or a direct bound on $H$.}\label{tab:quota}
\begin{tabular}{@{}cccll@{}}
\toprule
$K$ & $q$ & cost & contents & consequence\\\midrule
$3$ & $2$ & $<3p$ & at most two high & impossible\\
$3$ & $1$ & $<2p+1$ & at most two high, and $2{:}\,0$ & all parts are pairs, $m=2d$\\
$3$ & $0$, $p\ge2$ & $<p+2$ & at most one high, and $1{:}\,1$ & $m\le2d$\\
$3$ & $0$, $p<2$ & $<p+2$ & see text & $H\le2(3d-m)<d$\\\midrule
$4$ & $3$ & $<4p$ & at most three high & impossible\\
$4$ & $2$ & $<3p+1$ & at most three high, and $3{:}\,0$ & $m=3d$\\
$4$ & $1$, $p\ge2$ & $<2p+2$ & at most two high, and $2{:}\,1$ & $m\le3d$\\
$4$ & $1$, $p<2$ & $<2p+2$ & $0{:}\,5,\ 1{:}\,3,\ 2{:}\,1,\ 3{:}\,0$ & size $\le5-\frac23j$, so $m\le\frac{11}3d$\\
$4$ & $0$, $p\ge3$ & $<p+3$ & at most one high, and $1{:}\,2$ & $m\le3d$\\
$4$ & $0$, $2\le p<3$ & $<p+3$ & $0{:}\,5,\ 1{:}\,2,\ 2{:}\,0$ & size $\le5-\frac32j$, so $m\le\frac72d$\\
$4$ & $0$, $p<2$ & $<p+3$ & see text & $H\le3(4d-m)<d$\\
\bottomrule
\end{tabular}
\end{table}

\paragraph{Short pairs.}\label{app:shortpairs} If $m\ge3d-x$, let $Z=\emptyset$. If $m<3d-x$, then $K=3$. In this case let $Z$ be a set of agents with $q_i=0$, $p_i<2$ and $\mu_i\ge2p_i$. Take as many of them as possible, but at most $3n-m$. An agent in $Z$ can afford any two chores. In the balanced allocation she gets exactly two chores and has effective quota $\hat q_i=2$. All chores are eligible for her. All other agents have $\hat q_i=q_i$ and get $K-1$ or $K$ chores. The \emph{eligibility graph} joins every chore to the agents for whom it is eligible.

\subsection{Deficient Cuts}\label{app:cut}

We model a balanced allocation as a flow. Add $nK-m-|Z|$ \emph{dummy} chores. (If $Z\ne\emptyset$, then $K=3$ and $|Z|\le3n-m$.) Each agent outside $Z$ gets exactly $K$ items, including at most one dummy, and at most $\hat q_i$ high chores. Each agent in $Z$ gets exactly two real chores.

Give each item a unit arc from the source and a unit arc to the appropriate category of each agent. The three categories send flow to agent $i$ with capacities $m$ for low chores, $\hat q_i$ for high chores, and $1$ for dummies ($0$ if $i\in Z$). Each agent has an arc to the sink of capacity $K$ outside $Z$ and $2$ in $Z$. A full integral flow gives precisely the desired allocation.

Replace the arc from the high category to each agent $i$ by $\hat q_i$ parallel unit arcs. Charge $m^2+1+(2j-1)$ for arc $j$ and zero elsewhere. Using the cheapest arcs first gives total cost $(m^2+1)\sum_i h_i+\sum_i h_i^2$. Since $\sum_i h_i^2\le m^2$, a minimum-cost flow implements \cref{def:balopt}. For fixed real bundle sizes, omit the dummies and use the prescribed sizes as sink capacities.

\begin{lemma}[Deficient cut]\label{lem:cut}
If no balanced allocation respects the quotas, we can find in polynomial time a set $U\ne\emptyset$ of chores and a number $z<n-|Z|$ of dummies with the following property. Let $\epsilon=\min\{1,z\}$, let $l_i,\eta_i$ be the numbers of low and high chores of agent $i$ in $U$, and define
\[
 \varrho_i=\min\{K,\ l_i+\min\{\hat q_i,\eta_i\}+\epsilon\}\ (i\notin Z),\qquad \varrho_i=2\ (i\in Z).
\]
Then $\sum_i\varrho_i=|U|+z-1$. Some agent $i\notin Z$ is \emph{unsaturated}, that is, $\varrho_i<K$. Every unsaturated agent finds all chores of $U$ high and satisfies $|U|>\hat q_i$ and $\varrho_i=\hat q_i+\epsilon$.
\end{lemma}
\begin{proof}
Let $X$ consist of a set $U$ of real chores and $z$ dummies. Write $\varrho_i(X)$ for the maximum number of items of $X$ that $i$ can receive. This is the displayed minimum outside $Z$ and $\min\{2,|U|\}$ inside $Z$. In a cut whose source side contains precisely the items in $X$, each item outside $X$ contributes one. The minimum further contribution at agent $i$ is $\varrho_i(X)$. Indeed, one can cut her sink arc or cut separately at each category, paying the smaller of its capacity and its number of incident items in $X$.

By max-flow min-cut, a full assignment exists exactly when $\sum_i\varrho_i(X)\ge|X|$ for every $X$. To obtain a minimal obstruction, start with all items. Delete an item whenever a flow test shows that the remaining items still cannot all be assigned. At termination the surviving set $X$ violates the inequality, and no proper subset does. For every $g\in X$,
\[
 |X|-1\le\sum_i\varrho_i(X\setminus\{g\})\le\sum_i\varrho_i(X)\le|X|-1 .
\]
So equality holds, and removing one item changes no $\varrho_i$.

There are fewer dummies than agents outside $Z$, since $m>2n$ and $m>n(K-1)$. So dummies alone do not violate the condition, and $U\ne\emptyset$. For $i\in Z$ we get $\varrho_i(X)=2$, since otherwise removing a chore of $U$ would lower it. The total capacity is at least $|X|$, so not all agents outside $Z$ are saturated. Let $i$ be unsaturated. If $U$ contained a low chore of $i$, or if $|U|\le\hat q_i$, removing a chore would lower $\varrho_i$. The claims follow.
\end{proof}

\subsection{Proof of Lemma \ref{lem:paths} (Exchange Paths)}\label{app:paths}

\begin{proof}
\emph{The target $j$.} Let $h_{ij}$ be the number of chores in $A_j$ that are high for $i$. If $h_i=0$, her cost after at most one deletion is at most $|A_j|$. So $h_i\ge1$, and the violation reads
\[
 |A_i|-1+(p_i-1)(h_i-1)>|A_j|+(p_i-1)h_{ij}.
\]
Since $|A_i|-1\le|A_j|$, we get $h_i\ge h_{ij}+2$. Moreover $|A_j|\ge|A_i|-1\ge h_i-1>h_{ij}$, so $A_j$ contains a chore that is low for $i$. Consider swapping any such chore for a high chore of $i$. This would lower $h_i$ by one. If $h_j$ did not increase, the swap would respect both quotas and contradict optimality. Thus the chore given up by $j$ is low for $j$. This shows $j\to i$, and also that every chore of $A_j$ that is low for $i$ is low for $j$. Hence $h_j\le h_{ij}\le h_i-2$.

\emph{Part (a).} A chore that is low for its owner $v\notin S$ is high for every $w\in S$, since otherwise $v\to w$ and $v\in S$. Now suppose that some agent $a$ holds a chore $g$ that is high for $a$ and low for some $w\in S$. Give $g$ to $w$ and move one low chore along each arc of a simple path from $w$ to $i$. If the path meets $a$, stop there. Then $a$ has traded a high chore for a low one, and all other counts are unchanged. If the path does not meet $a$, let $i$ give one of her high chores to $a$. Then $h_i$ drops by one and $h_a$ does not grow. Sizes and quotas are respected in both cases, and $\sum h_i$ has decreased, a contradiction.

\emph{Part (b).} Let $w\in S$ with $h_w\le h_i-2$ and suppose $h_w<\hat q_w$. Move a high chore from $i$ to $w$ and one low chore along each arc of a path from $w$ to $i$, as in \cref{fig:paths}. By (a) the high chore is high for $w$ as well. So $\sum h_i$ is unchanged, and $\sum h_i^2$ changes by $(h_w+1)^2-h_w^2+(h_i-1)^2-h_i^2=-2(h_i-h_w-1)<0$, a contradiction.
\end{proof}

\subsection{Proof of Lemma \ref{lem:level} (Level)}\label{app:level}

\begin{proof}
Compute an optimal balanced allocation. If it exists and is \EFone, it respects all shares and we are done.

\step{Case 1. No balanced allocation respects the quotas.} Take $U$, $z$, $\epsilon$ from \cref{lem:cut}. Let $a$ be the smallest quota of an unsaturated agent, $N^-$ the set of unsaturated agents with quota $a$, and $N^+$ all other agents. Since $a+\epsilon<K$, saturated agents outside $Z$ have $\varrho_i=K\ge a+\epsilon+1$. Unsaturated agents of larger quota have $\varrho_i\ge a+\epsilon+1$ as well.

If $Z\ne\emptyset$, then $K=3$, and we claim $a\le1$. Suppose $a=2$. Then $\epsilon=0$, so $z=0$ and every $\varrho_i\ge2$. Hence $|U|\ge2n+1$. But an unsaturated agent with $q_i=2<K$ has $\mu_i<3p_i$, so $|U|\le H_i\le2d<2n$, a contradiction. So $\varrho_i=2\ge(a+\epsilon+1)-\epsilon$ for $i\in Z$. Therefore
\[
 |U|+z-1=\sum_i\varrho_i\ \ge\ n(a+\epsilon)+|N^+|-\epsilon|Z| .
\]
Since $z\le\epsilon(n-|Z|)$, we get $|U|\ge an+|N^+|+1$.

\step{Case 2. An optimal balanced allocation $A$ violates \EFone.} Let $i$ be an agent who violates it, and let $S$ be as in \cref{lem:paths}. Put $a=\min_{j\in S}h_j\le h_i-2\le K-2$. Let $U$ contain all chores held outside $S$ and all chores that are held in $S$ and are high for their owner. By \cref{lem:paths}(a), all of $U$ is high for all agents in $S$. Let $N^-=\{j\in S:\hat q_j=a\}$ and $N^+=N\setminus N^-$. The set $N^-$ is nonempty, since by \cref{lem:paths}(b) an agent who attains the minimum has quota $a$. We count the contributions to $U$. An agent outside $S$ contributes at least $K-1\ge a+1$ chores. An agent $j\in S\setminus N^-$ has $h_j\ge a+1$. Agent $i$ is in $N^+$ and contributes $h_i\ge a+2$. So $|U|\ge an+|N^+|+1$.

\step{Conclusion.} In both cases $|U|\ge an+|N^+|+1$, and agents in $N^-$ have effective quota $a$ and find all of $U$ high. If $a=0$, they find no chore of $U$ eligible. So $\Gamma(U)\subseteq N^+$ and $|\Gamma(U)|<|U|$, a proper deficiency, which was excluded. So $a\ge1$. Let $i\in N^-$. Then $H_i\ge|U|>an\ge d$. If $i\in Z$, then $q_i=0$ and \cref{lem:quota} gives $H_i<d$, a contradiction. So $\hat q_i=q_i=a$. Also $a<K$ in both cases. \Cref{lem:quota} excludes $a\ge4$, since $H_i>an$, and it gives $|U|\le H_i<(a+1)d$.
\end{proof}

For later use we note that $K=3$ implies $a=1$. Indeed $a=2$ would give $H_i\le2d<2n$ as in Case~1.

\subsection{Bases}\label{app:bases}

\begin{lemma}[Bases]\label{lem:bases}
Assume there is no proper deficiency in the eligibility graph. Given a level as in \cref{lem:level}, we can compute in polynomial time a level $(a,U,N^+,N^-)$, possibly with smaller $a$ or $|N^+|$, and a partial allocation of chores from $U$ with the following properties. Agents in $N^+$ receive $a+1$ chores and agents in $N^-$ receive $a$ chores. The partial allocation is \EFone, and each agent $i\in N^+$ respects her share and her effective quota. If an agent in $N^+$ receives a chore that is high for her, then all chores assigned to $N^-$ are high for her. Moreover, $\mu_i\ge(a+1)p_i$ for all $i\in N^-$.
\end{lemma}
\begin{proof}
\step{Idea.} An agent in $N^+$ with a small quota needs some low chores. We request them by a matching. If the matching fails, or if the resulting optimal allocation violates \EFone, we find a level with a smaller $a$, or with the same $a$ and a smaller $N^+$.

Let $i\in N^-$. She has more than $an\ge ad$ high chores. So some part of an optimal $d$-partition contains at least $a+1$ of them, and $\mu_i\ge(a+1)p_i$. In every allocation from $U$ with the prescribed sizes she sees only high chores and has the smallest number of them. So her comparisons satisfy \EFone.

\step{A reduction rule.} Suppose that a nonempty set $N'$ of agents has the same effective quota $a'<K$, that all agents in $N'$ find a set $U'$ of chores high, and that
\begin{equation}\label{eq:reduce}
 |U'|>a'n+|N\setminus N'| .
\end{equation}
Then $a'\ge1$, since otherwise $U'$ is a proper deficiency. As in the proof of \cref{lem:level}, no agent of $N'$ is in $Z$, $a'\le3$, and $|U'|<(a'+1)d$. So $(a',U',N\setminus N',N')$ is a level. We will apply the rule with $(a',|N\setminus N'|)$ lexicographically smaller than $(a,|N^+|)$.

\step{Requests for low chores.} An agent $i\in N^+$ must not receive more than $\hat q_i$ high chores. So she requests $\pos{a+1-\hat q_i}$ distinct low chores from $U$. We try to satisfy all requests by a matching between request slots and chores. Suppose this fails. By Hall's theorem there is a nonempty set $I\subseteq N^+$ of agents with positive requests such that the set $L_I$ of chores of $U$ that are low for some agent in $I$ satisfies $|L_I|<\sum_{j\in I}(a+1-\hat q_j)$. Let $U'=U\setminus L_I$ and $a'=\min_{j\in I}\hat q_j\le a$. All agents in $N^-\cup I$ find $U'$ high. By \eqref{eq:level},
\begin{align*}
 |U'|&>an+|N^+|-\sum_{j\in I}(a+1-\hat q_j)\\
 &=a'n+|N^+\setminus I|+(a-a')(n-|I|)+\sum_{j\in I}(\hat q_j-a').
\end{align*}
Let $N'$ be the set of agents in $N^-\cup I$ with effective quota $a'$. If $a'=a$, then $N'=N^-\cup I$ and \eqref{eq:reduce} holds with a smaller set $N\setminus N'$. If $a'<a$, then $N\setminus N'$ consists of $N^+\setminus I$, $N^-$, and the agents of $I$ with quota above $a'$. The last two terms in the display are at least $|N^-|$ and $|I\setminus N'|$, respectively. Thus \eqref{eq:reduce} holds.

\step{Testing \EFone.} If all requests are satisfied, extend the matching to the prescribed sizes with arbitrary chores of $U$. This is possible because $an+|N^+|<|U|$. Then compute an optimal allocation of the selected chores with these sizes and quotas (\cref{def:balopt}), where agents in $N^-$ have quota $a$. All shares of $N^+$ are respected, since $a+1\le K$. If $Z\ne\emptyset$, then $a=1$, and agents in $Z$ can afford any two chores.

Suppose an agent of $N^+$ holds a chore that is high for her, and some chore held by $N^-$ is low for her. The agent in $N^-$ regards both chores as high. Swapping them would therefore preserve all quotas and decrease $\sum_i h_i$, a contradiction.

Suppose $i\in N^+$ violates \EFone, and let $S$ be as in \cref{lem:paths}. An agent of $N^-$ holds no low chore, so $S\subseteq N^+$. Let $a'=\min_{j\in S}h_j\le h_i-2\le a-1$, and let $N'$ be the set of agents in $S$ with effective quota $a'$. Let $U'$ contain all selected chores held outside $S$ and all chores in $S$ that are high for their owner. As before, $N'$ is nonempty and finds $U'$ high. Agents outside $S$ hold at least $a\ge a'+1$ chores. Agents in $S\setminus N'$ have $h_j\ge a'+1$, and $h_i\ge a'+2$. So \eqref{eq:reduce} holds, and $a'<a$.

Since $a\le3$ and $|N^+|<n$, there are at most $3n$ rounds.
\end{proof}

\subsection{Schedules and Picking in Rounds}\label{app:sched}

In the next two subsections, some agents, called \emph{owners}, already hold nonempty bases. We first use a common cost function to decide how many extra chores, or \emph{supplements}, each owner takes. The owners then choose the chores themselves.

\begin{figure}[t]
\centering
\begin{tikzpicture}[font=\footnotesize,x=.78cm,y=.5cm]
\foreach \i in {0,1,2}{\draw[fill=costly,draw=white,line width=.8pt] (\i,0) rectangle ++(.8,2.5);\node[white] at (\i+.4,1.25) {$p$};}
\foreach \i in {4,...,9}{\foreach \j in {0,1,2}{\draw[fill=cheap,draw=white,line width=.8pt] (\i,\j) rectangle ++(.8,1);}}
\foreach \i in {1,2}{\draw[fill=good!60,draw=white,line width=.8pt] (\i,2.5) rectangle ++(.8,1);}
\draw[gray!70] (-.4,0)--(10.3,0);
\node[below,align=center] at (1.4,-.1) {$t$ bins of owners};
\node[below,align=center] at (7,-.1) {$\nu$ bins of the other agents};
\draw[->] (-1.1,3)--(.9,3);\node[left,align=right] at (-1.1,3) {supplements\\$u_i\in\{0,1\}$};
\draw[->] (11.1,1.5)--(9.95,1.5);\node[right] at (11.1,1.5) {loads $L_j=3$};
\end{tikzpicture}
\caption{A least-load schedule with $p=2.5$. Units go to least-loaded bins, one at a time.}\label{fig:schedule}
\end{figure}
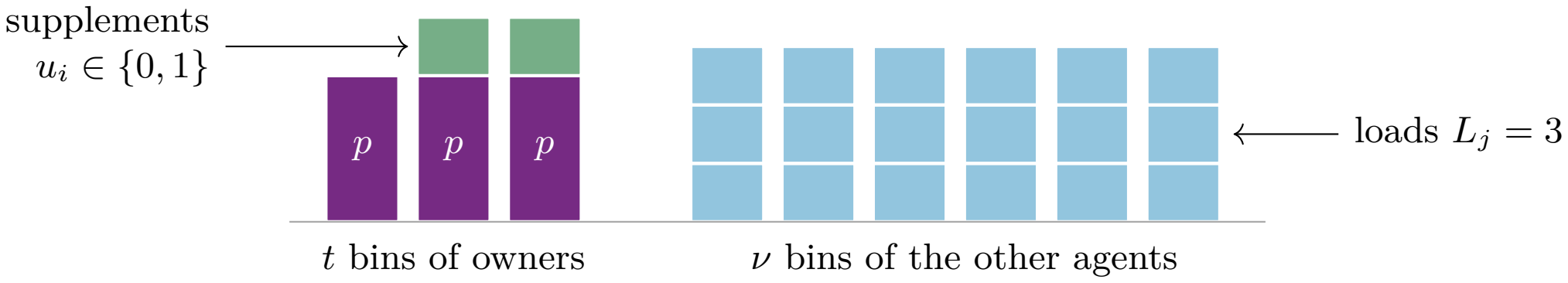

\paragraph{Schedule.} Start $t$ owner bins at load $p>1$ and $\nu\ge1$ other bins at load $0$ (\cref{fig:schedule}). Add units one at a time, each to a least-loaded bin, and break ties in favor of the bins that started empty. Let $u_i$ be the numbers of units in the first $t$ bins, let $L_j$ be the final loads of the other bins, and let $L=\min_jL_j$.

\paragraph{Picking in rounds.} Suppose the $t$ owners are ordered so that nobody prefers the base of an earlier owner to her own. We establish such an order in each application. Assign the numbers $u_i$ to the owners in increasing order. The owners pick cheapest remaining chores in rounds, always in this order. If the numbers $u_i$ differ, the first round contains only the owners with one extra pick.

\begin{lemma}[Schedules]\label{lem:sched}
\begin{enumerate}[label=\textup{(\alph*)}]
\item The numbers $u_i$ differ by at most one, and so do the loads $L_j$. For all $i,j$ we have $L_j-1\le p+u_i$. If $u_i>0$, then $L\ge u_i+1$.
\item Every pick costs an owner at most as much as any chore that remains after all rounds.
\item Suppose that the bases are \EFone\ among the owners. Then the owners still satisfy \EFone\ among each other after all rounds.
\end{enumerate}
\end{lemma}
\begin{proof}
(a) Bins with the same initial load stay within one unit of each other. If $L_j>0$, its last unit went to a least-loaded bin, so $L_j-1\le p+u_i$. The inequality is immediate for $L_j=0$. Suppose $u_i>0$. Just before the last unit went to $i$, every initially empty bin had load strictly above $p+u_i-1$ by the tie rule. Thus $L>p+u_i-1>u_i$, and integrality gives $L\ge u_i+1$.

(b) An owner picks a cheapest chore, and the remaining chores are available at that time.

(c) Consider an owner $i$ and a \emph{later} owner $j$. After removing the costliest chore of her base, $i$ pays at most the cost of the base of $j$. Each of her picks costs her at most as much as the pick of $j$ in the same round. Now let $j$ be an \emph{earlier} owner. If $u_i=0$, nothing has changed for $i$. Otherwise $i$ removes her last pick. She does not prefer the base of $j$ to her own. Each other pick of $i$ costs her at most as much as the pick of $j$ in the next round, which is a full round.
\end{proof}

\subsection{Ineligible Chores}\label{app:freeze}

\begin{lemma}[Freezing]\label{lem:freeze}
Let $n\ge3$ and $m>2n$. If the eligibility graph has a proper deficiency, we can compute in polynomial time an \EFone\ allocation that respects all shares $\mu_i$.
\end{lemma}

\Cref{alg:freeze} assigns one chore to each agent in a group and removes her. We call these agents \emph{frozen}. They are the owners in the sense of \cref{app:sched}.

\begin{algorithm}[t]
\caption{Freezing}\label{alg:freeze}
\begin{algorithmic}[1]
\Require A bivalued instance whose eligibility graph has a proper deficiency.
\Ensure An \EFone\ allocation that respects all shares $\mu_i$.
\While{there is a proper deficiency among the remaining chores and agents}
\State Take an inclusion-minimal one, $S$. Let $v\notin\Gamma(S)$ maximize $\mu_v-p_v$.
\State Match $S$ to $\Gamma(S)\cup\{v\}$, using eligible edges except at $v$, with as few high chores as possible. Freeze these agents. Remove them and $S$.
\EndWhile
\State Order the frozen agents by step, and within a step so that nobody prefers an earlier agent's chore to her own. Let $t$ be their number and $\nu=n-t$. Let $p$ be the smallest $p_i$ of a remaining agent.
\State Run the schedule with $m-t$ units. The frozen agents pick their supplements in rounds.
\State Split the remaining chores into \emph{batches} of $\nu$ chores and possibly a smaller one. Match each batch to distinct remaining agents along eligible edges.
\end{algorithmic}
\end{algorithm}

\begin{proof}
\step{Idea.} A frozen agent holds a chore that is high for all remaining agents. We balance the numbers of further chores in the cost function of the remaining agent with the smallest $p_i$. \Cref{lem:sched} transfers this to the actual costs.

\step{Step 1. The frozen agents.} By \cref{lem:match}(a), any chore of $S$ can be left for $v$. A minimum-cost matching with cost one for a high chore and zero otherwise implements line~3. All agents with positive effective quota find every chore eligible, so they freeze in the first iteration. Every remaining agent finds all frozen chores high. The same holds for the selected agent $v$, for all chores frozen earlier and all of $S$. In particular, the last selected $v$ finds all $t$ frozen chores high. Since $q_v=0$, \cref{lem:quota} gives $t\le H_v\le d-1$ and $\nu\ge x+1$. All agents who remain at the end were alternatives to $v$ in every iteration.

Within one iteration draw an arc from $i$ to $j$ if $i$ prefers the chore of $j$ to her own. Then her own chore is high for her and that of $j$ is low. There is no arc from $v$. A directed cycle would avoid $v$ and permit a rotation to low chores, contradicting minimality. A topological order therefore gives the order in line~5. Every agent finds all chores frozen in earlier iterations high. Thus, writing $e_i$ for the frozen chore of $i$, we have
\begin{equation}\label{eq:frozenorder}
 c_i(e_i)\le c_i(e_j)\qquad\text{whenever $i$ follows $j$ in the frozen order.}
\end{equation}

\step{Step 2. Few frozen agents for $K=3$.} We claim
\begin{equation}\label{eq:few}
 K=3\text{ and }p_j<2\text{ for some remaining agent }j\quad\Longrightarrow\quad t\le2x .
\end{equation}
If $m\ge3d-x$, the proof of \cref{lem:quota} gives $t\le H_j\le2(3d-m)\le2x$. Let $m<3d-x$. Then $3n-m>4x\ge d>t\ge|Z|$, so the bound on the size of $Z$ was not binding. Since $j\notin Z$, we have $\mu_j<2p_j<4$. So a part of her optimal $d$-partition has at most three chores, no two high ones, and at most one low chore next to a high one. Hence $t\le H_j\le3d-m<3d-2n\le2x$.

\step{Step 3. The schedule fits.} Let $\mu^*$ be the 1-out-of-$d$ share of a cost function with $t$ high chores of cost $p$ and $m-t$ chores of cost $1$. Comparing sorted costs gives $\mu_j\ge\mu^*$ for every remaining agent $j$. We claim that no bin of the schedule exceeds $\mu^*$. Let $\beta=\floor{\mu^*}$. Some part has at least $\ceil{m/d}\ge3$ chores, so $\beta\ge3$. In an optimal partition, a part with $h$ high chores has room for at most $\beta-h\floor p$ units. Thus $m-t\le d\beta-t\floor p$. In the schedule, an owner bin can take $\floor{\mu^*-p}\ge\beta-\floor p-1$ units. The total capacity is at least $n\beta-t(\floor p+1)$. So it suffices that $x\beta\ge t$. For $\beta\ge4$ use $4x\ge d>t$. Let $\beta=3$. Then $m\le3d$ and $K=3$. For $p<2$ use \eqref{eq:few}. For $p\ge2$, a part of cost less than $4$ with a high chore has at most two chores, only one of them high. So $t\le3d-m<3d-2n\le2x$. Finally, as long as a unit fits somewhere, it fits into a least-loaded bin.

\step{Step 4. Properties of the schedule.} We have
\begin{equation}\label{eq:sched}
 L\ge2,\qquad u_i+1\le\min\{K,L\}.
\end{equation}
Let $u_i>0$. Then $L\ge u_i+1\ge2$ by \cref{lem:sched}(a), and the other frozen agents have at least $u_i-1$ supplements. Hence $m\ge tu_i+\nu(u_i+1)>nu_i$, so $K\ge u_i+1$. If there are no supplements, $m-t>2\nu$ gives $L\ge2$.

\emph{Agents in $Z$.} If $Z\ne\emptyset$, then $u_i\le1$ for all $i$. Otherwise all empty bins have load at least $3$ and all frozen bins at least one supplement, so $m\ge3n-t>3n-4x=3d-x$, a contradiction.

\emph{A bound on $L$.} If some supplement is placed, then
\begin{equation}\label{eq:schedloss}
 xL\ge t-1 .
\end{equation}
For $L\ge4$ this holds since $t<d\le4x$.

Let $L=2$. The tie rule gives $p<2$. Every frozen bin has at most one supplement and the other loads are at most $3$. So $m<3n$ and $K=3$, and \eqref{eq:few} gives $t\le2x$.

Let $L=3$ and $p<2$. Frozen bins have at most two supplements and the other loads are at most $4$, so $K\le4$. For $K=3$ use \eqref{eq:few}. For $K=4$ the proof of \cref{lem:quota} gives $t\le3(4d-m)<3(4d-3n)\le3x$.

Let $L=3$ and $p\ge2$. The tie rule gives $p<3$ and $u_i\le1$. Suppose $t>3x$. Then $m\le2t+4\nu=4n-2t<4n-6x<3n$, so $K=3$. Consider the remaining agent with $p_j=p$. Her quota is zero, so $\mu_j<p+2<5$. A part has at most four chores, and a part with a high chore has at most two chores, only one of them high. So $m\le4d-2t$ and $t<2d-n\le3x$, a contradiction.

\step{Step 5. Realizing the schedule.} When the loop ends, proper Hall holds. It also holds for the subset of chores that remain after the supplements. By \cref{lem:match}(e) every batch can be matched. Remaining agents have quota zero, so all their chores cost $1$. The numbers of chores differ by at most one, so they agree with the loads $L_j$ up to renaming.

\step{Step 6. \EFone.} A remaining agent $j$ removes one chore and pays $L_j-1$. The other remaining bundles have at least $L_j-1$ chores, and the bundle of a frozen agent $i$ costs her at least $p_j+u_i\ge L_j-1$. A frozen agent $i$ removes $e_i$ in comparisons with a remaining agent. By \cref{lem:sched}(b), her $u_i\le L$ picks cost at most as much as the other bundle. Among frozen agents use \cref{lem:sched}(c).

\step{Step 7. Shares.} Remaining agents pay $L_j\le\mu^*\le\mu_j$. An agent in $Z$ has at most two chores. Let $i\notin Z$ be frozen, and suppose first that all her supplements cost $1$. If $e_i$ is low, she pays $u_i+1\le K\le\mu_i$. If $e_i$ is high and was eligible, then $q_i\ge1$ and she pays $p_i+u_i\le p_i+K-1\le\mu_i$. If $e_i$ was not eligible, $i$ was the selected agent $v$ in some iteration. By the choice of $v$ and Step~3, $\mu_i-p_i\ge\mu_j-p\ge\mu^*-p\ge u_i$, where $j$ is the remaining agent with $p_j=p$.

Now suppose $i$ picked a high chore as a supplement. All chores that the remaining agents received were available then. Thus they are high for $i$, and each remaining agent's bundle costs her at least $Lp_i$. Her own cost $C_i$ is at most $(u_i+1)p_i\le Lp_i$. By \EFone, each other frozen bundle costs her at least $C_i-p_i$. Since $t<d$,
\[
 c_i(M)-dC_i\ \ge\ \nu Lp_i-(d-t)C_i-(t-1)p_i\ \ge\ (xL-(t-1))p_i\ \ge\ 0
\]
by \eqref{eq:schedloss}. So $C_i\le c_i(M)/d\le\mu_i$.
\end{proof}

\subsection{Level One}\label{app:one}

Why give more chores to agents who already hold pairs? Leaving their bundles unchanged may prevent the others from taking all remaining chores.

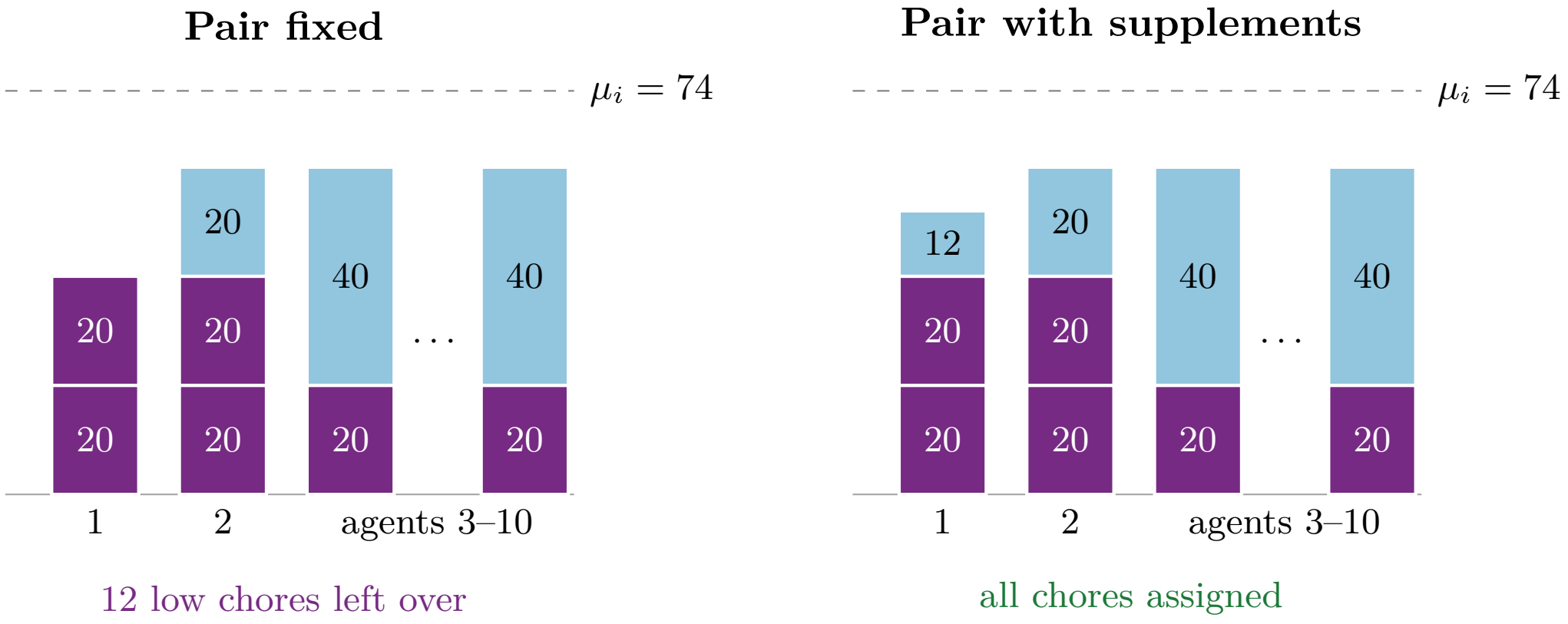
\begin{figure}[t]
\centering
\begin{tikzpicture}[font=\footnotesize,x=1cm,y=.047cm]
\newcommand{\hi}[2]{\draw[fill=costly,draw=white,line width=.8pt] (#1,#2) rectangle ++(.75,20);\node[white] at (#1+.375,#2+10) {$20$};}
\newcommand{\lo}[3]{\draw[fill=cheap,draw=white,line width=.8pt] (#1,#2) rectangle ++(.75,#3);\node at (#1+.375,#2+#3/2) {$#3$};}
\foreach \s/\t in {0/{Pair fixed},7.3/{Pair with supplements}}{
\begin{scope}[xshift=\s cm]
\draw[gray!70] (-.3,0)--(4.6,0);\draw[dashed,gray] (-.3,74)--(4.6,74) node[right,black] {$\mu_i=74$};
\node[font=\small\bfseries] at (2.1,86) {\t};
\hi{.1}{0}\hi{.1}{20}\hi{1.2}{0}\hi{1.2}{20}\hi{2.3}{0}\hi{3.8}{0}
\lo{1.2}{40}{20}\lo{2.3}{20}{40}\lo{3.8}{20}{40}
\node at (3.42,28) {$\cdots$};
\node[below] at (.475,0) {$1$};\node[below] at (1.575,0) {$2$};\node[below] at (3.42,0) {agents $3$--$10$};
\end{scope}}
\node[costly] at (2.1,-19) {$12$ low chores left over};
\begin{scope}[xshift=7.3cm]\lo{.1}{40}{12}\node[good] at (2.1,-19) {all chores assigned};\end{scope}
\end{tikzpicture}
\caption{The bundles in \cref{ex:more} as seen by agents $2$--$10$. Each dark block is one high chore. Light blocks show the total cost of low chores.}\label{fig:fill}
\end{figure}

\begin{example}\label{ex:more}
Let $n=10$, so $d=8$. All agents agree on the $12$ high chores and the $352$ low chores. A high chore costs agent~$1$ eight units and everyone else $20$ units. A low chore costs one unit. Each agent can attain her average cost per part by putting two high chores in each of four parts and one in each of the other four, then filling with low chores. Thus $\mu_1=56$ and $\mu_i=74$ for $i\ne1$. Since $K=37$, the quotas are $2$ and $1$, respectively.

The $12$ high chores exceed the sum of the quotas by one. They give a level with $a=1$ and $N^+=\{1\}$. Give agent~$1$ two high chores and each other agent one. If agent~$1$ keeps just her pair, each other agent must pay at most $40+20=60$ by \EFone. Yet the remaining bundles have total cost $10\cdot20+352=552>9\cdot60$ in their common view.

Instead, give agent~$1$ twelve low chores. Give one other agent the last high chore and $20$ low chores, and the remaining eight agents $40$ low chores each (\cref{fig:fill}). Agent~$1$ pays $28$ and envies no one. The others pay $60$ each, and removing one high chore leaves cost $40$, below their cost of agent~$1$'s bundle.
\end{example}

\begin{lemma}[Pairs and singletons]\label{lem:one}
Let $n\ge3$ and $m>2n$. Suppose that the agents of a proper subset $N^+$ of $N$ hold two chores each and all agents of $N^-=N\setminus N^+$ hold one chore each, such that this partial allocation is \EFone\ and the following hold.
\begin{enumerate}[label=\textup{(\roman*)}]
\item Every agent in $N^+$ respects her share and her effective quota. If she holds a chore that is high for her, she finds all chores held by $N^-$ high.
\item Every agent $i\in N^-$ has $q_i=1$, finds all assigned chores high, and satisfies $n<H_i<2d$.
\end{enumerate}
Then we can complete the allocation in polynomial time so that it is \EFone\ and respects all shares $\mu_i$.
\end{lemma}

\Cref{alg:one} first creates more pairs. The agents with pairs are the owners in the sense of \cref{app:sched}.

\begin{algorithm}[t]
\caption{Completion at level one}\label{alg:one}
\begin{algorithmic}[1]
\Require The bases of \cref{lem:one}.
\Ensure An \EFone\ allocation that respects all shares $\mu_i$.
\State Join each remaining chore to the singleton owners who find it low. \textbf{While} there is a proper deficiency, take an inclusion-minimal one, $S$, and let $v\notin\Gamma(S)$ maximize $\mu_v-2p_v$. Match $S$ to $\Gamma(S)\cup\{v\}$ so that only $v$ gets a high chore. Remove these chores and their new pair owners from the graph.
\State Let $t$ be the number of pairs, $\nu=n-t$, and $p$ the smallest $p_i$ of a singleton owner. If $K=3$, go to line~5.
\State Rotate pairs within $N^+$ along cycles of strict envy as long as there are any. Order $N^+$ so that nobody envies an earlier pair. Append the new pair owners by iteration, with $v$ last in each iteration.
\State Run the schedule with $m-n-t$ units. The pair owners pick their supplements in rounds.
\State Split the remaining chores into batches of $\nu$ chores and possibly a smaller one. Match each batch to distinct singleton owners along low edges.
\end{algorithmic}
\end{algorithm}

\begin{proof}
\step{Idea.} We proceed as in \cref{lem:freeze}, with pairs in place of frozen chores. Every pair costs a singleton owner two high chores.

\step{Step 1. New pairs.} Line~1 is well defined by \cref{lem:match}(a). Each surviving singleton owner finds both chores of every pair high. At any iteration, the selected agent $v$ finds the original bases, all earlier second chores, and all of $S$ high. If the number of pairs after that iteration is $t'$, then $n+t'\le H_v<2d$. Hence some singleton owner always remains. This also holds if there are no iterations, since $N^+\ne N$. For every final singleton owner $i$ we have
\begin{equation}\label{eq:tone}
 n+t\le H_i<2d,\qquad t<2d-n\le\tfrac35n,\qquad\nu>0 .
\end{equation}
A new pair costs its owner at most $2p_i\le\mu_i$, since $H_i>n>d$. She can remove her new chore and pay $p_i$, and every bundle contains a base chore that is high for her. Other bundles only grow. So the allocation is still \EFone.

\step{Step 2. The order of the pairs.} Each rotation in line~3 gives every agent on the cycle a pair with fewer high chores in her view. Her share and quota remain satisfied. Her cost after deleting the costlier chore cannot increase, and she still compares against the same collection of bundles. Thus \EFone\ persists. Anyone holding a high chore after the rotation also held one before, so (i) persists. Once the envy graph on $N^+$ is acyclic, order it topologically. Later pair owners do not envy earlier pairs. Indeed they find both chores of every pair of earlier iterations high. Within an iteration all second chores are high for $v$, and the other new owners hold one high and one low chore, while every pair contains a high base chore.

\step{Step 3. The case $K=3$.} Each batch can be matched by \cref{lem:match}(e). Fix a singleton owner $i$ and write $p'=p_i$ and $\varphi=\floor{p'}$. Since $H_i>d$ and $q_i=1$, we have $\max\{2p',p'+2\}\le\mu_i<2p'+1$. A part of cost at most $\mu_i$ with $j$ high chores has $j\le2$ and at most $(2-j)(\varphi+1)$ low chores. Keep $n+t$ high chores and lower the cost of all others to $1$. The same bound applies in each part of the original optimal partition. Summing and using \eqref{eq:tone} gives
\[
 m-n-t\ \le\ (2d-n-t)(\varphi+1)\ \le\ \tfrac35\nu(\varphi+1)\ \le\ \nu\max\{\varphi,2\}.
\]
So $i$ gets at most $\max\{\varphi,2\}$ low chores, and she pays at most $\max\{2p',p'+2\}\le\mu_i$. For \EFone\ she removes her base. She then pays at most $\max\{\varphi,2\}\le2p'$, and every pair costs her at least $2p'$. Among singleton owners the numbers of low chores differ by at most one, and every bundle contains a high base. The pair owners receive nothing more, so their comparisons persist.

\step{Step 4. The schedule fits for $K\ge4$.} Fix a singleton owner $j$, write $p'=p_j\ge p$, and $\mu=\mu_j$. We show that no load exceeds $\mu-p'$. Since $\mu\ge2p'$, this holds initially. A bin starting at $p$ can take at least $\floor{\mu-2p'}$ units. Whenever a unit fits somewhere, it fits in a least-loaded bin. Thus it suffices that
\begin{equation}\label{eq:room}
 t\floor{\mu-2p'}+\nu\floor{\mu-p'}\ \ge\ m-n-t .
\end{equation}
At least $n+t$ chores are high for $j$, so $d\mu\ge(n+t)p'+m-n-t$. If $\mu\ge5$, then $x\mu\ge n$, and the left side of \eqref{eq:room} is at least $n\mu-(n+t)p'-n\ge d\mu-(n+t)p'\ge m-n-t$. Let $\mu<5$. Since $\mu\ge K+p'-1$, we get $K=4$, $p'<2$, $\floor{\mu-p'}\ge3$ and $\floor{\mu-2p'}\ge1$. If $\floor{\mu-2p'}\ge2$, use $2t+3\nu=3n-t\ge m-n-t$. Otherwise $\mu<2p'+2$ and
\[
 m\le d\mu-(n+t)(p'-1)<\tfrac{13+3p'}5 n-(p'-1)t\le4n-t,
\]
where the last step uses $(2-p')t\le\tfrac35(2-p')n$. So $m-n-t\le3n-2t=t+3\nu$.

\step{Step 5. Properties of the schedule.} If $u_i>0$, then $L\ge u_i+1$ by \cref{lem:sched}(a). Each other pair owner takes at least $u_i-1$ supplements. Hence $m\ge t(u_i+1)+\nu(u_i+2)>n(u_i+1)$, so $u_i+2\le K$. The latter bound also holds if $u_i=0$. By \cref{lem:match}(e) we can match each batch. The resulting numbers of low chores per singleton owner agree with the loads $L_j$ up to renaming.

\step{Step 6. Singleton owners.} Agent $j$ pays $p_j+L_j\le\mu_j$ by Step~4. If $L_j\ge1$, she removes a low chore. Against a pair owner $i$ she pays $p_j+L_j-1\le2p_j+u_i$. Against other singleton owners use that the $L_j$ differ by at most one. If $L_j=0$ she removes her base.

\step{Step 7. \EFone\ for pair owners.} Among pair owners use \cref{lem:sched}(c). In comparisons with a singleton owner, a pair owner $i$ removes the costlier chore of her pair. The other one costs at most as much as the base of the singleton owner, by \EFone\ before the supplements. By \cref{lem:sched}(b), her $u_i\le L$ picks cost at most as much as the low chores there.

\step{Step 8. Shares of pair owners.} Suppose all supplements of $i$ cost $1$. If $i\in N^+$, or if her new chore was low, she has at most $K$ chores and at most $q_i$ high ones. (Here $Z=\emptyset$ because $K\ge4$.) If $i$ was the selected agent $v$ in some iteration, let $j$ be the singleton owner with $p_j=p$. Since $j$ was also a candidate when $i$ was selected, the choice of $v$ and Step~4 give $\mu_i-2p_i\ge\mu_j-2p\ge u_i$.

Now suppose $i$ picked a high chore as a supplement. Then all chores in the batches are high for her. Write $p'=p_i$ and let $C_i$ be her total cost. Every other pair owner's bundle costs her at least $C_i-p'$ by \EFone. Note that $u_i\ge1$, so $L\ge2$, and that $t<2d-n\le3x$ and $t<d$.

If her pair contains a high chore, she finds all bases of singleton owners high, by (i) or by construction. So each of their bundles costs her at least $(L+1)p'$, and $C_i\le(u_i+2)p'\le(L+1)p'$. Hence
\[
 c_i(M)-dC_i\ge\nu(L+1)p'-(d-t)C_i-(t-1)p'\ge\left(x(L+1)-t+1\right)p'\ge0 .
\]
Otherwise $C_i\le2+(L-1)p'$, and each bundle of a singleton owner costs her at least $1+Lp'$. So
\[
 c_i(M)-dC_i\ \ge\ (xL+d-2t+1)p'+n-2d+t .
\]
The coefficient of $p'$ is at least $2x+d-2(2d-n)=4x-d\ge0$. So the right side is smallest at $p'=1$, where it equals $x(L+1)-t+1\ge0$. In both cases $C_i\le c_i(M)/d\le\mu_i$.

There are at most $n$ iterations of line~1 and at most $2n$ rotations, since each rotation lowers the number of high chores.
\end{proof}

\subsection{Levels Two and Three}\label{app:mixed}

At levels $a\in\{2,3\}$, we keep the bases of $N^+$ fixed. An agent $i\in N^-$ pays $ap_i$ for her base. Her share allows $\mu_i-ap_i$ more units. After removing one high chore, she can add up to $2p_i$ units without envying a base of $N^+$. For any integer $a\ge1$, write
\[
 \kappa_i=\floor{\min\{\mu_i-ap_i,\,2p_i\}}
\]
for the resulting bound on the number of additional low chores. For the bases of \cref{lem:bases}, $\kappa_i\ge1$.

\begin{lemma}[Capacity]\label{lem:slots}
Let $a\ge1$ be an integer with $d\le\frac{a+2}{a+3}n$. Let $an<H_i<(a+1)d$ and $(a+1)p_i\le\mu_i<K+(a+1)(p_i-1)$. Then
\begin{equation}\label{eq:slots}
 m-H_i\ \le\ \left((a+1)n-H_i\right)\kappa_i .
\end{equation}
\end{lemma}

For $a\in\{2,3\}$ the first condition holds, since $\frac{a+2}{a+3}\ge\frac45$. The others follow from \eqref{eq:level}, \cref{lem:quota,lem:bases} and $q_i=a<K$. For $a=1$ the first condition would be $d\le\frac34n$. This is why level one needs a different argument.

\begin{proof}
\step{Idea.} In an optimal $d$-partition, a part with many high chores has few low ones. We bound the number of low chores in a part by a linear function of the number $j$ of its high chores. Summing over all parts bounds the total number $m-H_i$ of low chores.

Drop the index $i$. Write $H=an+s$ and $\varphi=\floor p$. The total cost gives
\begin{equation}\label{eq:slottotal}
 n(K-1)<m\le d\mu-(p-1)H .
\end{equation}
We look at the parts of an optimal $d$-partition.

\step{Case 1. $\mu<(a+2)p$.} Then $\kappa=\floor{\mu-ap}$, and a part has at most $a+1$ high chores. If it has $j\le a$ of them, then $\mu-jp\le(a+1-j)(\mu-ap)$, so it has at most $(a+1-j)(\kappa+1)-1$ low chores. If $j=a+1$, the number $\ell$ of low chores satisfies $2\ell\le2(\mu-(a+1)p)<\mu-ap$, hence $2\ell\le\kappa$. The line through the bounds at $j=0$ and $j=a+1$ dominates all intermediate bounds, as it raises the endpoint of the first line from $-1$ to $\kappa/2$. Summing it over all parts gives
\[
 m-H\ \le\ \left((a+1)d-H\right)\left(\kappa+\tfrac a{a+1}\right)+\tfrac{H\kappa}{2(a+1)} .
\]
We compare this with $((a+1)n-H)\kappa$. Both sides are affine in $H$, so we check $H=(a+1)d$ and $H=an$. At $H=(a+1)d$ we need $\frac d2\le(a+1)(n-d)$, which holds since $n-d\ge\frac d{a+2}$. At $H=an$ use $(a+1)d-an\le\frac{2n}{a+3}$ and $\kappa\ge1$. It suffices that
\[
 \tfrac2{a+3}\left(1+\tfrac a{a+1}\right)+\tfrac a{2(a+1)}\le1 ,
\]
which is equivalent to $(a-1)(a-2)\ge0$.

\step{Case 2. $\mu\ge(a+2)p$.} Then $\kappa=\floor{2p}$. By \eqref{eq:slottotal} and $\mu<K+(a+1)(p-1)$ we have $(n-d)K<n+((a+1)d-an)(p-1)$. The bound on $K$ increases with $d$, so $K<a+1+2p$ and $\mu<(a+3)p$. A part with $j\le a+2$ high chores has fewer than $K-a-1+(a+1-j)p$ low chores. Let $\beta=\frac12$ if $p-\varphi<\frac12$, and $\beta=\frac{a+1}{a+2}$ otherwise. For $j'=-1$ the ceiling $\ceil{j'(p-\varphi)}$ is zero. For integers $0\le j'\le a+1$ it is at most $\ceil{j'/2}\le(j'+1)/2$ in the first case and at most $j'\le\beta(j'+1)$ in the second. In either case, taking $j'=a+1-j$ shows that such a part has at most
\[
 K-a-2+(a+1-j)\varphi+\beta(a+2-j)
\]
low chores. Summing over all parts and adding the high chores gives
\[
 m\ \le\ \tfrac{a+2}{a+3}\,n\left(K-a-2+(a+1)\varphi+(a+2)\beta\right)-(\varphi+\beta-1)(an+s).
\]
Combine this with $n(K-1)<m$, solve for $K$, and insert the result. This gives
\begin{align*}
 K&<-1+2\varphi+(a+4)\beta-(a+3)(\varphi+\beta-1)\tfrac sn,\\
 m-H&<\left(2\varphi+(a+4)\beta-a-2\right)n-\left((a+3)(\varphi+\beta)-a-2\right)s .
\end{align*}
The coefficient of $n$ is $2\varphi-\frac a2\le\kappa$ or $2\varphi+\frac a{a+2}\le\kappa$, respectively, because $\kappa=2\varphi$ or $\kappa=2\varphi+1$. The factor subtracted per unit of $s$ is at least $\kappa$, since $\varphi\ge1$. So $m-H\le\kappa(n-s)$.
\end{proof}

\paragraph{The completion procedure.} The bundles of $N^+$ stay fixed. Start with $N^-$ as the set of remaining agents, and join each remaining chore to the remaining agents who find it low. As long as there is a proper deficiency, take an inclusion-minimal one, $S$. Choose $v\notin\Gamma(S)$ and give her any chore of $S$. Match the rest of $S$ to $\Gamma(S)$ along low edges. Remove these agents and $S$. When the loop ends, let $k$ be the number of remaining agents. Split the chores left into batches of $k$ chores, allowing a smaller last batch. Match each batch along low edges.

\begin{lemma}\label{lem:mixed}
For $a\in\{2,3\}$ the completion procedure is well defined, runs in polynomial time, and yields an \EFone\ allocation that respects all shares $\mu_i$.
\end{lemma}
\begin{proof}
\step{The procedure is well defined.} Removals are possible by \cref{lem:match}(a), and batches by \cref{lem:match}(e). An agent who remains finds all removed chores high. Let $\hat u_i=H_i-an-|N^+|$. After $t$ agents were removed, every remaining agent $i$ satisfies $t\le\hat u_i$, since all $an+|N^+|$ base chores are high for her as well. As $H_i<(a+1)d$, we have $\hat u_i<n-|N^+|=|N^-|$. The same count applies to the additional agent in each removal. So at least one agent always remains.

\step{Shares.} A removed agent pays at most $(a+1)p_i\le\mu_i$. A remaining agent $i$ gets only low chores in the batches. After all removals, $m-an-|N^+|-t$ chores are left. By \cref{lem:slots} and $\kappa_i\ge1$,
\[
 m-an-|N^+|-t=(m-H_i)+(\hat u_i-t)\le(|N^-|-\hat u_i)\kappa_i+(\hat u_i-t)\le(|N^-|-t)\kappa_i .
\]
So $i$ gets at most $\kappa_i$ of them, and $ap_i+\kappa_i\le\mu_i$.

\step{\EFone.} The bundles of $N^+$ do not change, and other bundles only grow. A removed agent removes her last chore and pays $ap_i$. This is at most the cost of any bundle, since every bundle contains at least $a$ chores of $U$. A remaining agent $i$ removes one high chore and pays at most $(a-1)p_i+\kappa_i\le(a+1)p_i$. Every bundle of $N^+$ and of a removed agent contains at least $a+1$ chores that are high for her. Other remaining agents have $a$ high base chores and at most one fewer additional chore than $i$. The deleted chore costs $p_i>1$, which covers this difference.
\end{proof}

\section{\texorpdfstring{\EFX}{EFX} and Exact \texorpdfstring{\MMS}{MMS} for Few Bivalued Chores}\label{app:small}

This appendix treats the instances with at most $2n$ chores, which \cref{alg:biv} handles separately. Here both guarantees can be strengthened.

\begin{theorem}\label{thm:small}
For personalized bivalued costs with $m\le2n$ chores, or with $n=2$ agents, an allocation that is both \EFX\ and \MMS\ exists and can be computed in polynomial time.
\end{theorem}

For $m\le2n$, \citet[Algorithm~1]{kms} obtain \EFX\ for general additive costs. We use the swaps from their matching proof to track who receives each bundle (\cref{alg:small}). With two costs, a weight argument shows that every insertion also respects the recipient's exact \MMS.

\begin{algorithm}[t]
\caption{Few bivalued chores}\label{alg:small}
\begin{algorithmic}[1]
\Require Bivalued costs, normalized as in \cref{app:perturb}, with $m\le2n$.
\Ensure An \EFX\ and \MMS\ allocation.
\State If $m\le n$, assign distinct singletons and \textbf{return}.
\State In turn, $m-n$ distinct agents each \emph{reserve} a cheapest remaining chore.
\State Assign the other $n$ chores to the $n$ agents, one chore each.
\State Visit the reserving agents in reverse order. Each swaps her bundle for a cheapest current bundle (possibly her own) and adds her reserved chore to it.
\end{algorithmic}
\end{algorithm}

\begin{proof}
By \cref{app:perturb} we may assume costs $1$ and $p_i>1$. If $m=0$, give everyone the empty set. For $1\le m\le n$, singletons satisfy \EFX\ and cost at most the largest single chore, a lower bound on \MMS.

\step{Two agents.} Agent $1$ computes an optimal two-part partition by \cref{app:perturb}. Agent $2$ takes the part she prefers. Agent $2$ does not envy, and she pays at most $c_2(M)/2\le\ms22$. Agent $1$ pays at most $\ms12$. If removing some chore from her costlier part left more than the cost of the other part, moving this chore would lower the maximum. So agent $1$ satisfies \EFX\ whichever part she gets.

\step{\EFX\ for $n<m\le2n$.} We maintain \EFX\ during line~4. It holds for singletons. Consider the turn of agent $i$ with reserved chore $r$. She still holds a singleton, because an agent who was displaced by a swap received one. Every chore that is currently assigned was available when she reserved $r$, so it costs her at least $c_i(r)$. Let $z$ be the cost of a cheapest current bundle in her view. She pays $z+c_i(r)$ after her turn. Removing any chore leaves her at most $z$, which is at most the cost of any other bundle. The displaced agent gets a singleton. All other agents see the same bundles as before, one of which has grown.

\step{\MMS.} We show $z+c_i(r)\le\ms in$. All current bundles are nonempty and she holds a singleton, so $1\le z\le p_i$. If $c_i(r)=p_i$, the $n$ or more assigned chores and $r$ are all high for her. By the pigeonhole principle $\ms in\ge2p_i\ge z+p_i$.

Let $c_i(r)=1$. Give every high chore weight $1$ and every low chore weight $1/\ceil z$. Each current bundle contains a high chore or at least $\ceil z$ low ones, so it has weight at least $1$. So the total weight, including $r$, exceeds $n$. On the other hand, a set of cost less than $z+1$ has weight at most $1$. A high chore in it must be alone, since $p_i+1\ge z+1$, and a set of low chores has at most $\ceil z$ elements. Hence no $n$-partition has all costs below $z+1$, and $\ms in\ge z+1$. Any displaced agent receives a singleton, so the share guarantee persists through all swaps.
\end{proof}

The next example shows why the quotas of \cref{sec:quota} do not extend this result to $m>2n$.

\begin{example}\label{ex:quotafail}
Let $n=3$, and let all agents have three high chores of cost $\frac32$ and four low chores of cost $1$. The bundles of cost $\frac52$ (one high, one low), $3$ (two high) and $3$ (three low) form an \EFX\ allocation. Its maximum cost $3$ is optimal since the average is $17/6$ and all costs are multiples of $1/2$. Thus $\ms i3=3$. Here $K=3$. A bundle of three chores with one high chore costs $\frac72$. So for $d=n$ the quota of every agent is zero, although each agent has $n$ high chores. The inequality $H_i<(q_i+1)d$ of \cref{lem:quota} fails.
\end{example}

\section{Omitted Proofs for the Lower Bound}\label{app:comparison}

We first extract a cost bound from the construction of \citet{hs}. We then prove the lower bound and show that it survives a perturbation to positive rational costs with a common strict order.

\subsection{The Starting Instance}

\begin{lemma}\label{lem:start}
There is a constant $\alpha>0$ such that, for all sufficiently large $s$, the following holds. Put $q=s-\floor{\alpha\log s}$. There is an instance with $s$ agents and positive costs on a set $M$ of chores. The chores can be listed in nonincreasing order of cost for every agent simultaneously, and
\begin{enumerate}[label=\textup{(\alph*)}]
\item Each agent can partition $M$ into $q$ parts of cost at most $1$ each.
\item No allocation of $M$ to the $s$ agents gives every agent cost at most $1$.
\item With $w(g)=\max_i c_i(g)$, we have $w(g)\le3c_j(g)$ for every chore $g$ and every agent $j$.
\end{enumerate}
\end{lemma}

We need a common cost scale across agents. The impossibility statement alone does not provide one. We use the costs in its proof.

\begin{proof}[Proof of \cref{lem:start}]
Consider the construction for the asymptotic part of \citet[Theorem~3, Section~3.1]{hs}. The intended partitions, including the added unit-cost singletons, have $q$ parts of cost at most $1$. The counting argument there rules out an allocation of maximum cost at most $1$. This gives (a) and (b) before sorting. To check (c), denote their parameters by $\delta\in(0,1/1000]$ and $M_0\ge3$, writing $M_0$ for their integer $M$. The construction uses three kinds of chores.
\begin{itemize}
\item A \emph{small} chore costs $\delta/M_0$ up to a correction of absolute value less than $\delta/(2M_0)$. So its costs for two agents differ by a factor of at most $3$.
\item A \emph{large} chore starts at $\frac13$. The first correction has magnitude at most $1/100$. The charge for the prescribed small chores has magnitude at most $\delta$, and all remaining corrections together have magnitude below $\delta/(2M_0)$. Thus every large chore costs between $\frac14$ and $\frac12$.
\item The padding chores cost $1$ for everyone.
\end{itemize}
This gives (c) for the original instance.

Sort each agent's costs in nonincreasing order and use ranks as chores~\citep{hl,hs}. This preserves (a). It also preserves (c), since a coordinatewise inequality between two lists persists at every order statistic. To see (b), suppose an allocation of ranks gives everyone cost at most $1$. Process ranks from last to first. Let the owner of rank $r$ take a cheapest remaining original chore. There are $r$ chores left, and at most $r-1$ cost her more than her $r$th largest cost. Each agent thus pays at most her cost for the ranks, contradicting (b) before sorting.
\end{proof}

\subsection{Proof of the Lower Bound}\label{app:lower}

Use the notation of \cref{sec:loss}. In particular, $k=\floor{(\alpha/20)\log n}\ge3$, $s=n+16k-2$, and the instance has $n-2$ ordinary agents and two new agents $h,y$.

The number $L$ is the least $w$-cost of the remaining chores over all choices of the excluded agent $j$ and of the sets of the other ordinary agents. We have $L>8k$ and $w(g_0)\le1$, so $3<T<L$. All agents can rank $z$ first, $p$ second, and then the old chores in their common order.

\begin{proof}[Proof of the lower bound in \cref{thm:one}]
\emph{Shares.} Fix $n-k\le d\le n$. The chore $z$ lower bounds each agent's share by her cost of $z$. For the reverse inequality, make $z$ and $p$ singletons. Each ordinary agent $i$ uses her \emph{own} partition of $M$ from \cref{lem:start}(a). For $h$ and $y$ use any original agent's partition. Each part of that partition has $w$-cost at most $3$ by \cref{lem:start}(c). Thus no part exceeds the relevant agent's cost of $z$. Since $\floor{\alpha\log s}\ge20k$,
\[
 q+2\le s-20k+2=n-4k\le d.
\]
Add empty parts as needed. Hence $\ms{i}{d}(M\cup\{z,p\})=c_i(z)$ for every $i$.

\emph{Exact \MMS.} Keep the minimizing sets of the ordinary agents other than $j$. Give $z$ to $j$, give $\{p,g_0\}$ to $y$, and give $Q\setminus\{g_0\}$ to $h$. Agent $y$ pays $1+w(g_0)\le2$, and agent $h$ pays $L-w(g_0)=T$. So this is an \MMS\ allocation.

\emph{Agent $y$ cannot take $z$.} Let $A$ be any \dMMS{(n-k)} allocation. All costs are positive, so the owner of $z$ has no other chore. Suppose this is $y$. There are two cases.
\begin{itemize}
\item An ordinary agent takes $p$. She pays $1$ for it and has no other chore. The other ordinary agents hold sets of cost at most $1$, so by the choice of $L$ the set $A_h$ has $w$-cost at least $L>T$. Agent $h$ exceeds her share.
\item Agent $h$ takes $p$. Exclude any ordinary agent $i$. Her old chores have $w$-cost at most $3c_i(A_i)\le3$. The leftover set consists of $A_h\cap M$ and $A_i$, so $L\le w(A_h\cap M)+3=c_h(A_h)\le T$, a contradiction.
\end{itemize}

\emph{Agent $h$ envies $y$.} Since $y$ does not hold $z$, we have $c_h(A_y)\le w(A_y\cap M)+3\le6$. The ordinary agents hold old chores of cost at most $1$ each. By \cref{lem:absorb} the old chores of $h$ and $y$ together have $w$-cost more than $8k$. So $w(A_h\cap M)>8k-3$. Dropping $k$ chores reduces this by at most $k$. For every $X\subseteq A_h$ with $|X|\le k$ we get
\begin{equation}\label{eq:strongviolation}
 c_h(A_h\setminus X)>7k-3\ge 6k\ge k\cdot c_h(A_y).
\end{equation}
In particular \eqref{eq:onecomp} fails. So no \dMMS{(n-k)} allocation satisfies the prescribed comparison, and the same holds for every larger $d$. The loss is more than $k=\Omega(\log n)$.

\emph{Strict order.} The failure in \eqref{eq:strongviolation} is robust. A small perturbation makes the common order strict and the costs rational (\cref{prop:robust}).
\end{proof}

\subsection{Positive Rational Costs and a Strict Order}

\begin{proposition}\label{prop:robust}
Let $h\ne y$ be fixed. There is a constant $\beta>0$ such that, for every sufficiently large $n$ and $k=\floor{\beta\log n}$, some instance with positive rational costs and a common strict order of the chores admits an exact \MMS\ allocation, while every \dMMS{(n-k)} allocation $A$ satisfies
\[
 c_h(A_h\setminus X)>k\cdot c_h(A_y)\qquad\text{for all $X\subseteq A_h$ with $|X|\le k$.}
\]
\end{proposition}
\begin{proof}
We first preserve the strict lower bound. For each allocation $A$ of the enlarged instance define
\[
 F_A=\max\left\{\max_i\bigl(c_i(A_i)-\ms{i}{n-k}\bigr),\
 \min_{\substack{X\subseteq A_h\\ |X|\le k}}
 \bigl(c_h(A_h\setminus X)-k\,c_h(A_y)\bigr)\right\}.
\]
Here the shares refer to all chores, including $z,p$. The preceding proof gives $F_A>0$ for every $A$. Each share is a finite minimum of finite maxima of linear functions. Thus $F_A$ is continuous. Since there are finitely many allocations, all these inequalities persist in a common neighborhood of the cost profile.

We must also preserve an exact \MMS\ allocation. Within this neighborhood, slightly increase every agent's cost of $z$. The witness partitions still show that each exact share equals the new cost of $z$. In the allocation constructed above, every agent except the owner of $z$ now has strict slack. Choose positive rational costs sufficiently close to this new profile, breaking ties according to the common order. All strict inequalities persist. The owner of $z$ holds only that chore and therefore still meets her share.
\end{proof}

\section{The Unified Cost Domain}\label{app:unified}

In this appendix we study a domain that contains both personalized bivalued and restricted additive costs. There are numbers $a_i,b_g\ge0$ and $\lambda_i>0$ such that
\begin{equation}\label{eq:unified}
 c_i(g)\in\{a_i,\ \lambda_i b_g\}\qquad\text{for all agents $i$ and chores $g$.}
\end{equation}
With $a_i=0$ and $\lambda_i=1$ this is the restricted additive model of \citet{lwz}. With $b_g=1$ it contains personalized bivalued costs. Exact \MMS\ allocations exist in both special cases~\citep{lwz,zhang}. We show that exact \MMS\ can fail even for $a_i=\lambda_i=1$ and for costs that are almost equal. A chore is \emph{disputed} if its cost is not the same for all agents.

\begin{theorem}\label{thm:unified}
For every $n\ge3$ and $\varepsilon>0$ there is an instance with $n$ agents and rational costs
\[
 c_i(g)\in\{1,b_g\},\qquad 1<b_g\le1+\varepsilon,
\]
that has no \MMS\ allocation. The chores admit a common nondecreasing order of cost. For $n\ge4$, two types of agents suffice. They agree on all but three chores. Every allocation with equal bundle sizes is \EFX\ and \dMMS{(n-1)} in these instances.
\end{theorem}

\subsection{An Example with Four Agents}\label{sec:four}

We illustrate the obstruction with four agents. This example uses large cost differences. We will remove them in \cref{sec:all}. Each off-diagonal entry of $P$ below is the common cost of a distinct chore. The matrix $W$ records the leading deviations from $1000$ in units of $20$. There are also three disputed chores. Each costs $1$ to both agents of type~1 and $5$ to both agents of type~2.
\[
 P=\begin{pmatrix}
 -&841&982&1176\\
 1162&-&901&936\\
 1021&1102&-&876\\
 820&1060&1120&-
 \end{pmatrix}
 \qquad
 W=\begin{pmatrix}
 -&-8&-1&9\\
 8&-&-5&-3\\
 1&5&-&-6\\
 -9&3&6&-
 \end{pmatrix}
\]

\begin{proposition}\label{prop:four}
In this instance the \MMS\ value is $3000$ for type~1 and $3003$ for type~2, and no \MMS\ allocation exists.
\end{proposition}
\begin{proof}
The rows of $P$ sum to $2999,2999,2999,3000$. Type~1 adds one disputed chore to each of the first three rows and gets four parts of cost $3000$. The columns sum to $3003,3003,3003,2988$. Type~2 adds all disputed chores to the last column and gets four parts of cost $3003$. Both partitions attain the average, so they are optimal.

Suppose an \MMS\ allocation exists. Every common chore costs at least $820$, so every agent has at most three of them, and hence exactly three. Each entry of $P$ equals $1000+20W_{ij}+r_{ij}$ with $-4\le r_{ij}\le2$. If the three entries of $W$ of a bundle have a positive sum, the bundle costs at least $3000+20-12>3003$. All entries of $W$ sum to zero. So every bundle has $W$-sum zero.

The entries of $W$ are $\pm1,\pm3,\pm5,\pm6,\pm8,\pm9$, each once. The triples with sum zero come from $1+5=6$, $1+8=9$, $3+5=8$ and $3+6=9$, up to sign. These eight triples are the four rows and the four columns. A row and a column with different indices intersect. So four disjoint triples are all rows or all columns.

For the rows, an agent of type~2 cannot take any disputed chore, and an agent of type~1 can take at most one. So one of the three disputed chores is left over. For the columns, three of them cost more than $3000$, but only two agents are of type~2.
\end{proof}

\subsection{All Population Sizes and Almost Equal Costs}\label{sec:all}

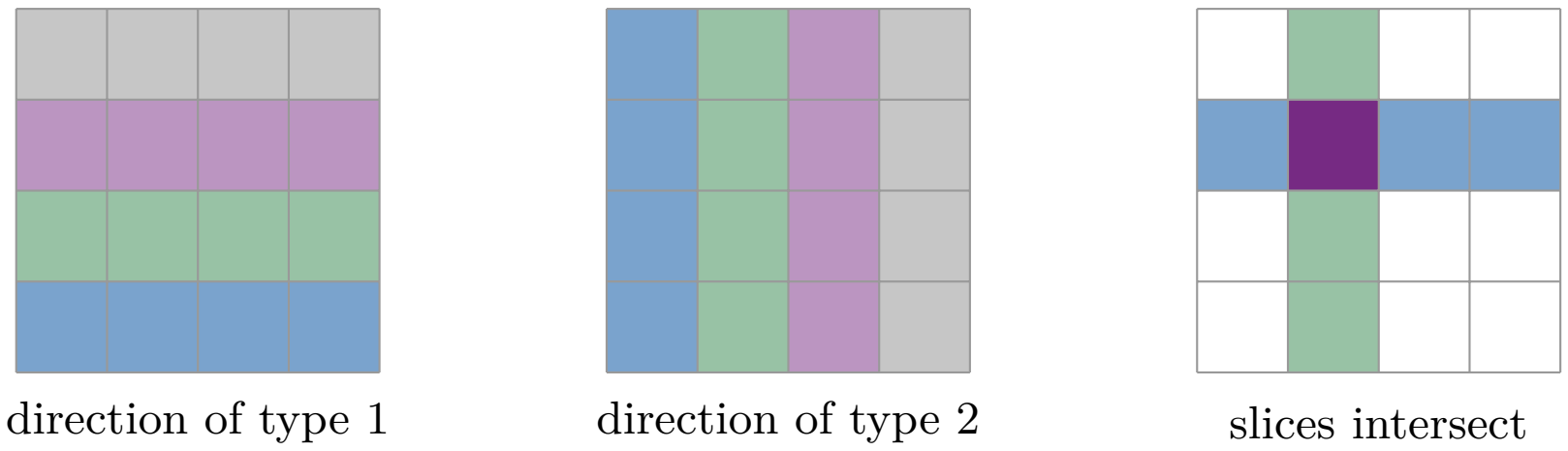
\begin{figure}[t]
\centering
\begin{tikzpicture}[x=.62cm,y=.62cm,font=\footnotesize]
\foreach \s/\t in {0/{direction of type 1},6.5/{direction of type 2},13/{slices intersect}}{
\begin{scope}[xshift=\s*.62cm]\node at (2,-.55) {\t};\end{scope}}
\foreach \i/\c in {0/line!60,1/good!45,2/costly!50,3/gray!45}{
 \fill[\c] (0,\i) rectangle ++(4,1);
 \begin{scope}[xshift=6.5*.62cm]\fill[\c] (\i,0) rectangle ++(1,4);\end{scope}}
\begin{scope}[xshift=13*.62cm]\fill[line!60] (0,2) rectangle ++(4,1);\fill[good!45] (1,0) rectangle ++(1,4);\fill[costly] (1,2) rectangle ++(1,1);\end{scope}
\foreach \s in {0,6.5,13}{\begin{scope}[xshift=\s*.62cm]\draw[gray!80] (0,0) grid[step=1] (4,4);\end{scope}}
\end{tikzpicture}
\caption{Each row or column is a slice of the common chores. A row and a column share a cell, so a partition into slices must use only rows or only columns.}\label{fig:grid}
\end{figure}

We place the common chores in the cells of a grid. In any \MMS\ allocation, the common chores in each bundle must form a slice, and all slices must be parallel (\cref{fig:grid}). Each type of agent has an optimal direction. A few extra chores make every direction infeasible for the given mix of types. The idea of incompatible optimal partitions is due to \citet{fst}.

\begin{lemma}[Slice weights]\label{lem:slices}
Let $n,p\ge2$, and place one or more distinct chores in each cell of $[n]^p$. Let the slice $S_{t,j}$ consist of all chores in cells with $t$th coordinate $j$. Write $\wt(U)=\sum_{g\in U}\wt(g)$ for the weight of a set. There are positive rational weights $\wt(g)$ such that a set $U$ of chores has $\wt(U)=1$ if and only if $U$ is a slice.
\end{lemma}
\begin{proof}
Consider the linear equations $\wt(S_{t,j})=1$ for all $t,j$. They have a positive rational solution, where the chores of each cell share weight $1/n^{p-1}$ equally. Let $U$ be a set such that \emph{every} solution satisfies $\wt(U)=1$. We show that $U$ is a slice. The indicator vector of $U$ is orthogonal to every solution of the homogeneous system, since adding such a solution cannot change $\wt(U)$. It therefore lies in the row space, the span of the slice indicators. So its value on a chore in cell $(j_1,\dots,j_p)$ is $\sum_t\phi_t(j_t)$ for some functions $\phi_t$. If $\phi_t$ is not constant, two of its values differ by at least $1$, because the sum takes only the values $0$ and $1$ when the other coordinates are fixed. The ranges of different functions add up, since every cell occurs. So at most one $\phi_t$ is not constant, and $U$ is empty, or everything, or a union of parallel slices. As $\wt(U)=1$, it is one slice.

For every other set $U$ the equation $\wt(U)=1$ excludes only a proper affine subspace of the solution space, or it has no solution there. Finitely many such subspaces do not cover the positive solutions. Since rational solutions are dense, some positive rational solution avoids all of them.
\end{proof}

\paragraph{The construction.} There are $p$ types of agents. Besides the common chores, which form the \emph{core}, there are $s$ \emph{additional} chores. For each type $t$ we prescribe integers $k_{t,1},\dots,k_{t,n}\ge0$ with sum $s$. The intended partition of type $t$ adds $k_{t,j}$ additional chores to the slice $S_{t,j}$. Let $K=n^{p-1}+s$.

We want each slice $S_{t,j}$ to contain $K-k_{t,j}$ core chores. Start with one chore per cell. For each $t$ write a list that contains the label $j$ exactly $s-k_{t,j}$ times. All lists have length $(n-1)s$. For each position, add one chore to the cell given by the $p$ labels at this position. The core has $nK-s$ chores, so there are $nK$ chores in total.

Choose integers $0\le r_t\le s$ for each type $t$. Let $\tau>0$ be small. Each additional chore has the regular price $1+n\tau$. Type $t$ gets a discount to price $1$ on exactly $s-r_t$ additional chores. The sets of discounted chores are nested. In the intended partition of type $t$, let $\eta_{t,j}\le k_{t,j}$ be the number of additional chores at the regular price that are added to $S_{t,j}$. So $\sum_j\eta_{t,j}=r_t$. We balance the partitions by corrections $\zeta_g$ of the core prices. Write $\zeta(S)=\sum_{g\in S}\zeta_g$. We require
\begin{equation}\label{eq:correct}
 \zeta(S_{t,j})=r_t-n\eta_{t,j}\qquad\text{for all }t,j .
\end{equation}
To obtain them, choose one chore in each cell $(j_1,\dots,j_p)$ and give it the correction $n^{1-p}\sum_t(r_t-n\eta_{t,j_t})$. All other corrections are zero. In a slice of direction $t$, the term of $t$ has the required sum, and every other term sums to zero.

\begin{lemma}[Forcing a direction]\label{lem:direction}
For suitable arbitrarily small rational $\delta,\tau>0$, let every core chore $g$ cost $b_g=1+\delta\wt(g)+\tau\zeta_g$ for all agents. Then every core chore costs more than $1+n\tau$, and all costs lie in $[1,1+\varepsilon]$. An agent of type $t$ has \MMS\ value $K+\delta+\tau r_t$. In every \MMS\ allocation each agent receives exactly $K$ chores, and the core parts of the bundles are the $n$ slices of one direction.
\end{lemma}
\begin{proof}
For this proof, set $\eta=\min\{\varepsilon,\frac1{2K}\}$ and $B=\sum_g|\zeta_g|$. Here $g$ ranges over the core. Let $\gamma>0$ be the minimum of $\wt(U)-1$ over all sets $U$ of core chores with $\wt(U)>1$. Choose a rational $\delta<\eta/2$ and then a rational $\tau$ with
\[
 \tau(B+s+n+1)<\min\{\delta\gamma,\ \delta\min_g\wt(g),\ \eta/2\}.
\]
All weights are at most $1$. So the claims about the size of the costs hold.

In the intended partition of type $t$ every part costs
\[
 (K-k_{t,j})+\delta+\tau(r_t-n\eta_{t,j})+k_{t,j}+n\tau\eta_{t,j}=K+\delta+\tau r_t .
\]
This is the average, so it is the \MMS\ value. It is at most $K(1+\eta)<K+1$. So every agent has at most $K$ chores in an \MMS\ allocation, and hence exactly $K$. If the core part $U$ of a bundle had $\wt(U)>1$, the bundle would cost at least $K+\delta(1+\gamma)-\tau B>K+\delta+\tau s$, which exceeds all shares. So all $n$ core parts have weight at most $1$. The total weight of the core is $n$, so all have weight exactly $1$. By \cref{lem:slices} they are slices. Two slices of different directions intersect. So all slices have the same direction.
\end{proof}

\begin{proof}[Proof of \cref{thm:unified}]
For each construction below use the weights and parameters of \cref{lem:direction}. Write $\Theta=K+\delta$. Consider an \MMS\ allocation. By \cref{lem:direction} it uses the slices of one direction $t$, and the agent with slice $S_{t,j}$ also receives $k_{t,j}$ additional chores. If $\eta'$ of them have the regular price for her, she pays $\Theta+\tau(r_t-n\eta_{t,j}+n\eta')$.

\step{At least four agents.} Take two agents of type~1 and $n-2$ of type~2, and $s=3$ additional chores. Type~1 has a discount on all of them, and type~2 on none. The parameters are
\[
 \renewcommand{\arraystretch}{1.2}
 \begin{array}{c|ccc}
 \text{type }t & (k_{t,j})_j &(\eta_{t,j})_j&r_t\\ \hline
 1 &(1,1,1,0,\dots,0)&(0,\dots,0)&0\\
 2 &(0,\dots,0,3)&(0,\dots,0,3)&3
 \end{array}
\]
The shares are $\Theta$ and $\Theta+3\tau$. In direction~1 each of the first three slices comes with one additional chore. An agent of type~2 would pay $\Theta+n\tau>\Theta+3\tau$. So three agents of type~1 are needed. In direction~2 the first $n-1$ slices cost $\Theta+3\tau$, so $n-1$ agents of type~2 are needed. Both are impossible.

\step{Three agents.} Take one agent of each of three types and $s=10$ additional chores. Type~1 has no discount, type~2 has a discount on two chores, and type~3 on all ten.
\[
 \renewcommand{\arraystretch}{1.2}
 \begin{array}{c|ccc}
 \text{type }t & (k_{t,j})_j &(\eta_{t,j})_j &r_t\\ \hline
 1 &(0,0,10)&(0,0,10)&10\\
 2 &(1,1,8)&(0,0,8)&8\\
 3 &(5,5,0)&(0,0,0)&0
 \end{array}
\]
The shares are $\Theta+10\tau$, $\Theta+8\tau$ and $\Theta$. In each direction $t$ only the agent of type $t$ can take one of the first two slices. In direction~1 these slices cost $\Theta+10\tau$. In direction~2 each comes with one additional chore. Then type~1 would pay $\Theta+11\tau$, and type~3 would pay $\Theta+8\tau$. In direction~3 each comes with five additional chores. Then type~1 would pay $\Theta+15\tau$, and type~2 at least $\Theta+9\tau$. So one of the two slices cannot be assigned.

\step{Equal bundle sizes.} Put $\eta=\min\{\varepsilon,1/(2K)\}$ as in the proof of \cref{lem:direction}. A bundle of $K$ chores costs at most $K(1+\eta)\le K+\frac12$. Every partition into $n-1$ parts has a part with at least $K+1$ chores. So the allocation is \dMMS{(n-1)}. After removing one chore an agent pays at most $(K-1)(1+\eta)<K$, and every bundle costs at least $K$. So the allocation is \EFX.

List the additional chores first, in decreasing order of the number of types receiving a discount, then the core chores in nondecreasing order of price. The discount sets are nested and every core price exceeds $1+n\tau$. Thus the list is nondecreasing in cost for every type.
\end{proof}

\subsection{When Exact Shares Survive}\label{sec:boundary}

For $n\ge4$, the number three in \cref{thm:unified} is best possible when each agent assigns a single cost to all disputed chores. We use the following fact about a single cost function. Among all partitions into $n$ parts, take one whose vector of costs, sorted in decreasing order, is lexicographically minimal. If all costs are positive, this partition attains the \MMS\ value, and it is \EFX\ for this cost function, whoever gets which part. Indeed, suppose that part $X$ costs more than part $X'$ even without some chore $g\in X$. Then moving $g$ to $X'$ gives two parts that both cost less than $X$, a contradiction.

\begin{proposition}\label{prop:minority}
If all agents except possibly one have the same additive cost function, an \EFX\ and \MMS\ allocation exists. In particular, this holds for any two agents.
\end{proposition}
\begin{proof}
Let all costs be positive. Take the partition above for the common cost function. The exceptional agent takes a part that is cheapest for her. She does not envy, and she pays at most the average. The other agents receive the remaining parts. For zero costs see the end of this section.
\end{proof}

\begin{theorem}\label{thm:two}
Suppose that all agents agree on the costs of all chores except for a set of $s\le2$ chores, and that agent $i$ has the same cost $p_i$ for each of these $s$ chores. Then an \EFX\ and \MMS\ allocation exists. For every $n\ge4$ this fails for $s=3$.
\end{theorem}
\begin{proof}
The last claim follows from \cref{thm:unified}. Let $s\le2$, let all costs be positive, and order the agents so that $p_1\le\dots\le p_n$. Then the shares $\mu_i=\ms in$ are nondecreasing. Let $\mathcal B_i$ be the partition described above for the cost function of agent $i$.

\step{Case 1. Some part of $\mathcal B_1$ contains all disputed chores.} Give this part to agent $1$ and the others to the other agents arbitrarily. Every other agent pays at most $\mu_1\le\mu_i$. Her own bundle has the same cost as for agent $1$, and all other bundles cost her at least as much as they cost agent $1$. So the allocation is \EFX.

\step{Case 2. $s=2$ and $\mathcal B_1$ separates the disputed chores.} The partition $\mathcal B_1$ shows $\mu_2\le\mu_1+(p_2-p_1)$. Use $\mathcal B_2$. If one part contains both disputed chores, give it to agent $1$. Otherwise two parts contain one each. Give the one that is cheaper for agent $1$ to her and the other one to agent $2$. Distribute the remaining parts arbitrarily.

Agent $1$ has a disputed chore. So she pays at least $p_2-p_1$ less than agent $2$ would pay for the same bundle, and hence at most $\mu_1$. Agent $2$ pays at most $\mu_2$. The other agents pay the same as agent $2$ would pay, and at most $\mu_2\le\mu_i$.

Agent $2$ satisfies \EFX\ by the choice of $\mathcal B_2$. For agents $i\ge3$ the argument of Case~1 applies with agent $2$ in place of agent $1$. For agent $1$ the cost of her own bundle after any removal is at most the cost for agent $2$. So she satisfies \EFX\ against all parts without disputed chores. If there is another part with a disputed chore, she weakly prefers her own.
\end{proof}

\paragraph{Zero costs.} In both results add $1/k$ to all costs, for $k=1,2,\dots$ The hypotheses still hold. Some allocation occurs for infinitely many $k$. The \EFX\ inequalities are closed, and shares are continuous in the costs. So this allocation has both properties for the original costs.

\end{document}